# Reducing Negative Sentiment on Social Media Increases Well-being

Jonas P. Schöne [1, 2, 3, #], Christy Wang [4, #], Tiziano Piccardi [5, #],
Brian Knutson [2,3], and Jeanne L. Tsai [2, 3]

[1] School of Psychology, University of Southampton, Southampton, UK, SO17 1BJ

[2] Stanford University, Institute for Human-Centered Artificial Intelligence; Stanford, 94305

[3] Stanford University, Department of Psychology; Stanford, 94305, USA

[4] Washington University in St. Louis, Department of Psychological and Brain Sciences; St. Louis, 63105, USA

[5] Johns Hopkins University, Department of Computer Science; Baltimore, 21218, USA

[#]These authors contributed equally to this work and share first authorship.

*Draft (260914): Under review*

**Corresponding Authors:** Jonas P. Schoene, jonaspaul.schoene@gmail.com; Jeanne Tsai, jeanne.tsai@stanford.edu; Brian Knutson, knutson@stanford.edu

# ABSTRACT

While mounting evidence suggests that social media exposure might influence well-being, underlying mechanisms remain unclear. Here, we tested whether decreasing exposure to high-arousal negative affective content (HAN; including anger, fear, outrage) might increase user well-being. To do so, we developed a browser-based extension that detected and removed HAN content from social media feeds in real-time and then tested its impact on users’ well-being and mental health symptoms in three four-week field experiments (9,795 observations, $N = 406$; occurring before, during, and after the 2024 US presidential election). Participants in the treatment groups received the HAN filter during one week of the study, and all participants completed end-of-day reports of life satisfaction, affective experience, and symptoms of anxiety and depression after scrolling their social media feeds. Across all experiments, filtering out HAN content increased daily life satisfaction. Additionally, filtering out HAN content during the election enhanced affective experience as well as reduced depressive and anxiety symptoms. These findings held across individual differences in political affiliation, gender, age and baseline well-being. Filtering out HAN content had minimal effects on engagement, suggesting that improving well-being on social media need not come at a cost of engagement. Together, these findings provide the first causal evidence that selectively reducing exposure to intense negative social media content can improve user well-being and mental health, particularly during emotionally intense periods.

# Significance Statement

Concerns that social media can harm well-being have prompted sweeping policies, yet empirical evidence remains mixed and underlying mechanisms unknown. To test for a causal role of sentiment, we built a browser extension that decreased the amount of high-arousal negative content (HAN; including anger, fear, and outrage) in participants’ social media feeds. In three month-long field experiments conducted before, during, and after the 2024 U.S. presidential election, filtering HAN content increased daily life satisfaction. During the election, it also improved affective experience and reduced depressive and anxiety symptoms. These findings provide the first causal evidence that reducing exposure to intensely negative content (rather than complete abstention), can improve well-being, raising the potential for more targeted and user-controlled media design.

Scientists, clinicians, educators, and commentators have voiced concern about the potential for social media to decrease user well-being and mental health (e.g., life satisfaction, affective experience, depressive symptoms, anxiety symptoms) (Haidt, 2024), currently leading some policymakers to restrict young people’s access to social media (Parliament of Australia, 2024). Empirical evidence for an influence of social media on well-being and mental health, however, has accumulated unevenly across different populations and methods (Kross et al., 2021). In adolescents, large correlational studies have reported small and inconsistent effects (Committee on the Impact of Social Media on Adolescent Health et al., 2024), whereas in adults, causal intervention studies comparing complete social media abstention to continued use find net improvements in well-being and mental health with abstention (Allcott et al., 2020; Asimovic et al., 2021),. Most abstention studies, however, have manipulated total access to social media platforms, and therefore, cannot identify the social media features responsible for declines in well-being and mental health. As a result, it is still unclear when and how social media exposure might influence well-being and mental health.

One obvious yet understudied feature of social media involves its content in general, and its affective content in particular. While abstention can reduce social media users’ exposure to negative and toxic content, abstention might also eliminate exposure to positive content associated with feelings of belonging, connection, and support (Kross et al., 2021). Thus, rather than completely abstaining from social media, people might benefit from reduced exposure to specific types of social media content. Unfortunately, experimental manipulations of specific types of social media content have been difficult to conduct without platform collaboration (Allen & Tucker, 2025; Brady et al., 2026), which might involve conflicts of interest.

## The effects of High Arousal Negative (HAN) content in social media on well-being and mental health

Although affective content characterized by High-Arousal Negative (HAN) emotions (e.g., anger and anxiety) can stimulate engagement (Brady et al., 2026), it might also have a negative impact on user well-being and mental health (Hsu et al., 2021; Robertson et al., 2024; Schöne et al., 2025). Indeed, “rage bait,” associated with HAN content, has been described as “online content *deliberately* created to provoke anger and outrage to increase traffic and engagement.” (Heaton, 2025) Social media feeds provide diverse affective content, including content that varies in valence (positive to negative) as well as arousal (high to low) (Hsu et al., 2021; Schöne et al., 2023). Of these different types of affective content, HAN content has specifically been associated with undesirable outcomes including misinformation virality (Vosoughi et al., 2018) and political polarization (Van Bavel et al., 2021). Interestingly, although U.S. users are less likely to post HAN content compared to other types of positive or negative content, they are more likely to be influenced by it when it appears in their social media feeds (Hsu et al., 2021), by spreading it to others (Brady et al., 2017; Schöne et al., 2021, 2023), and clicking on headlines that contain it (Robertson et al., 2023). Thus, HAN content can increase engagement, even despite users’ apparent baseline preferences (Hsu et al., 2021; Rathje, Robertson, et al., 2024). If platform algorithms solely seek to maximize engagement, they may boost HAN content (Brady et al., 2026; Haugen, 2023) at the expense of other user outcomes. Indeed, although journalists have recognized that sensational content can attract attention in U.S. news media since the nineteenth century (“if it bleeds, it leads”) (United States Department of State, 2025), the current virality of HAN posts by news agencies on social media is particularly pronounced in more biased news sources (Knutson et al., 2024).

Independent of engagement, can HAN social media content have other impacts on users, including their well-being and mental health? On the one hand, HAN content may “hijack” users’ attention away from their preferred affective content. For instance, experimentally increasing users’ exposure to negative content as they browse the internet can decrease their mood (Kelly & Sharot, 2024). Additional research suggests that users might remotely “catch” others’ emotions posted on social media, regardless of the original source of those emotions (Goldenberg & Gross, 2020) (for discussion see (Parkinson, 2020), and chronic experience of negative emotion can predict episodes of depression and anxiety (Krueger et al., 1996; Watson et al., 1988). This association may be particularly salient during emotionally intense periods. For instance, HAN content might amplify stress and thereby decrease users’ assessments of their life satisfaction and other aspects of well-being. Thus, reducing exposure to HAN content on social media might improve user well-being and mental health, and this may be particularly true during emotionally intense times. Others have argued, however, that exposure to HAN content on social media has a negligible impact on user well-being and mental health, since it is buffered by the diversity of affective experience in daily life. For instance, although unfollowing specific toxic users can reduce political polarization, it appears not to consistently improve affective experience, presumably due to a mitigating impact of other factors in daily life (Rathje, Pretus, et al., 2024). Thus, during emotionally intense periods, greater variability in other life domains might overshadow the impact of affective content on social media.

Here, we used recent advances in browser extension technology to conduct the first causal test of the influence of exposure to HAN content in social media feeds on well-being and mental health (Allen & Tucker, 2025). Specifically, we built a browser extension that identified and then removed (or “filtered”) HAN content (but not other types of negative or positive sentiment) from users’ social media feeds (on Twitter/X; see SI Appendix Section(S) 6.4, Table S18 for examples of affective content). This extension operated independently of the platform company by running client-side in the user’s browser and so required no access to the platform’s internal algorithms or APIs. The extension scored each post on the social media platform (i.e., currently X.com, formerly Twitter) in real time using a validated sentiment coding tool (SentiStrength: Thelwall et al., 2012) and filtered out posts containing HAN content for users in the treatment conditions when the filter was on. Using this tool, we could causally test within individuals whether removing HAN content from users’ feeds for one week could enhance different daily measures of well-being and mental health (i.e., life satisfaction, affective experience, depressive symptoms, and anxiety symptoms).

This browser-based field experiment incorporated several other critical design features. First, to examine generalizability of the findings over time, and whether externally stressful circumstances would influence the effects of exposure to HAN content on well-being and mental health, we conducted three independent studies spanning different time periods (9,795 total observations, $N=406$; Study 2-3 preregistered). Specifically, the first experiment occurred before (Study 1, $N = 97$), the second experiment occurred during (Study 2, $N = 92$), and the third experiment occurred after (Study 3, $N = 217$) the 2024 U.S. presidential election. Studies 1 and 3 were intended to approximate social media use during more typical weeks, while Study 2 was intended to approximate social media use under emotionally intense circumstances. This design allowed us to test whether filtering HAN content during emotionally intense periods would yield larger or smaller improvements in well-being and mental health. Conducting three field experiments at different time points also helped to address concerns about the generalizability of field experiments on social media over time (Munger, 2019, 2023).

To capture end-of-day well-being and mental health states immediately following social media exposure, we administered measures every evening, after participants had browsed at least 100 posts in their feed, for four weeks. To avoid potential confounds related to time, the specific week of filter application (i.e., the second or third week) was varied in participants randomly assigned to treatment with the filter. This staggered design helped to address potential confounds related to the co-occurrence of the filter treatment with specific external events, as well as more general temporal effects of participating in a study over four weeks. Finally, to track potential off-target effects, we assessed the influence of reducing HAN content on various engagement metrics (e.g., time spent, posts viewed, likes, and shares) and measures of political engagement and news knowledge in the final study (as in other research including Allcott et al., 2020; Asimovic et al., 2021).

# RESULTS

During recruitment, all participants consented to enroll in the 4-week study and then installed the browser plug-in. Participants were instructed to use the platform on their desktop computers and were asked not to access it on their phone, since the extension worked on the desktop only. At 7:00 pm, participants received daily reminder prompts to log into X to view posts and complete the daily survey (see Methods, SI Appendix Section 0.4 – 0.5, Figure S1 for more details).

Participants were randomly assigned to one of three conditions (see Fig. 1). In all studies, for participants in the two treatment conditions, the browser plug-in was not activated during the first and fourth weeks (“filter-off”) but was activated (“filter-on”) during either the second (filter treatment group 1) or the third (filter treatment group 2) week. Both treatment groups received the same filter, and the staggered design provided a within-design control: each treatment group serves as the filter-off comparison during the week in which the other group's filter was active. In Studies 2 and 3, we additionally included a full control condition in which the plug-in was never activated for any week, providing an independent between-subjects baseline against which both treatment groups could be compared. We passively monitored participants' feeds and daily self-reports of well-being and mental health for four weeks across all conditions and studies. Weekly surveys were additionally collected in Studies 2 and 3. We also monitored every post that participants viewed in their feeds.

**Fig. 1:** Flow for Studies 1 - 3

**Step 1. Participants complete baseline survey and install plugin**

**Step 2. Participants are randomly assigned to one of three conditions (Control, Filter-$t_1$, Filter-$t_2$)**

| Conditions | Week 1 | Week 2 | Week 3 | Week 4 |
| --- | --- | --- | --- | --- |
| Control | Filter Off | Filter Off | Filter Off | Filter Off |
| Filter-$t_1$ | Filter Off | Filter On | Filter Off | Filter Off |
| Filter-$t_2$ | Filter Off | Filter Off | Filter On | Filter Off |

**Step 3. Over 4 weeks, participants complete:**

○ 28 daily assessments

△ 4 weekly assessments

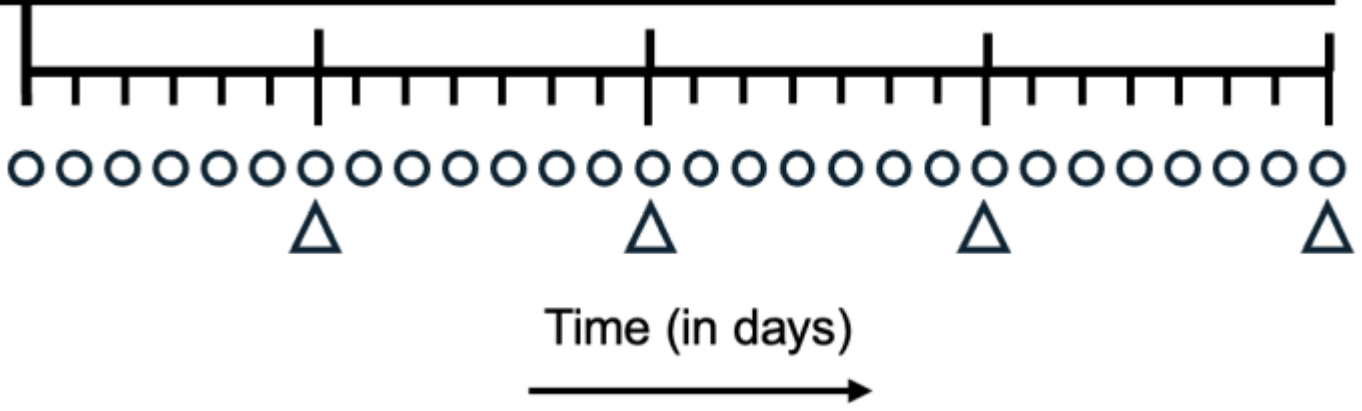

***Notes.*** *Each step represents a phase of the study, beginning with the intake survey and then random assignment to a condition. Across all conditions, no filtering was implemented during the first or fourth weeks. For Filter-$t_1$ (treatment group 1), HAN content was filtered during the second week; for Filter-$t_2$ (treatment group 2), HAN content was filtered during the third week. In Studies 2 – 3, we added a Control Group that received no filtering. Participants completed assessments of well-being and mental health at the end of each day after scrolling their feeds for 28 days. In Studies 2 and 3, participants additionally completed weekly assessments each Sunday; Study 1 did not include a control group or weekly assessments.*

The baseline survey assessed demographics, personality variables (TIPI: Gosling et al., 2003), and baseline levels of life satisfaction (SWLS: Diener et al., 1985), affective experience (AVI: Tsai et al., 2006), anxiety symptoms (SAS: Zung, 1971), and depressive symptoms (CES-D: Radloff, 1977). Participants in all conditions were prompted each evening to scroll through their feed before completing the daily survey, with the survey link becoming available after 100 posts had been viewed. Participants then completed abbreviated versions of the well-being and mental health measures. At the end of each week, we also collected exploratory measures that were not analyzed for this project (see SI Appendix Section 0.5). In Study 3, we added an assessment of political engagement via a hypothetical donation task (Bonica, 2019) to the weekly surveys and included a news knowledge quiz in the final survey to address whether the filter also influenced political engagement and news knowledge. Before debriefing participants in their final assessment, to detect potential demand characteristics, we asked what they thought the study was about. No participant correctly identified the hypothesis that filtering high-arousal negative content would improve well-being, indicating that the manipulation was not obvious to participants and that demand-driven responding was unlikely to account for the observed effects.

Study 1 was conducted before the 2024 presidential election. It included four staggered recruitment waves ranging from 19 to 53 participants, occurring from June 3 to July 8, 2024, and then from September 2 to October 6, 2024. The final sample included 97 U.S.-based adults (35 female, 61 male, 1 unspecified; $M$ age = 34.56, $SD$ = 10.57, range = 18–67; 61.9% Democrats, 38.1% Republicans; see Methods and SI Appendix, Section 0.3 for details, CONSORT-style flow chart documenting screening, randomization, and retention for all three studies is provided in SI Appendix, Section S4.6, Figure S17). Study 2 was conducted during the 2024 U.S. presidential election (https://osf.io/7je5s/), spanning four staggered recruitment waves between October 21 and November 24, 2024, with the election occurring on November 5, 2024. A total of 92 U.S.-based adults completed the four-week protocol (37 female, 54 male, 1 unspecified; $M$ age = 34.84, $SD$ = 11.80, range = 19–74; 69.6% Democrats, 30.4% Republicans). Study 3 was conducted after the 2024 U.S. presidential election (https://osf.io/2eucm/), spanning eight staggered recruitment waves from January 5 to March 30, 2025, with each wave including 15 to 94 participants. The final sample included 217 U.S.-based adults (78 female, 137 male, 2 unspecified; $M$ age = 36.42, $SD$ = 11.46, range = 18–71; 52.5% Democrats, 46.1% Republicans, 1.4% Independents).

## Can filtering HAN content improve well-being and mental health?

**Models.** In each study, to test the pre-registered hypothesized effect of the HAN filter on well-being and mental health (see SI Appendix Section 2.1 for detailed model description and equation), we conducted a multilevel regression with HAN filter status (on vs. off) as a dummy-coded predictor (reference level: filter-off), with each outcome (life satisfaction, affective experience, depressive symptoms, anxiety symptoms) as the dependent variable. Although the design included three conditions, we modeled only filter status (on vs. off) because this variable captures the key variation of interest: whether the filter was on during a given day. Both treatment groups contributed observations to the filter-on and filter-off conditions, with the filter-on variable effectively averaging across both filter groups. This modeling choice allowed us to pool information and increase statistical power while retaining the within-person contrasts in the treatment groups and the between-person contrast with the control group. Because participants in both treatment groups experienced both filter-on and filter-off periods while those in the control group only experienced filter-off days, the model contains more total observations in the filter-off condition. Thus, the filter-off period combined data from: (1) control groups for Studies 2 and 3, which never received the filter; (2) treatment groups for all three studies during the week(s) before they received the filter; and (3) treatment groups for all three studies during week(s) after they received the filter. We refer to the first two types of filter-off data as “no filter,” and the third type of filter-off data as “post-filter.” We assumed that the amount of HAN content during “no filter” and “post-filter” periods was equivalent for the treatment groups. Findings confirmed this assumption in Studies 2 and 3, in which post-filter HAN content returned to the levels observed during no-filter weeks; in Study 1, post-filter HAN content was slightly elevated relative to no-filter weeks, likely reflecting the rise in politically charged content heading into the election (see SI Appendix, Sections 2.2.15 and 6.9). We additionally estimated a three-level specification that distinguished between no-filter periods and post-filter periods for the treatment groups. As reported below, life satisfaction findings were essentially identical across no-filter and post-filter periods, and therefore, the results of the two-level and three-level specifications were similar. The other outcomes, however, showed some study-specific distinctions described briefly below (full results in SI Appendix, Sections 2.2.15 and 6.9).

We included participants as random intercepts to account for the data’s nested structure, and the covariates included age, gender, personality variables, and participants’ baseline level of the respective outcome (life satisfaction, affective experience, depressive symptoms, or anxiety symptoms) to account for individual differences. We also included week as a random intercept, as this specification provided a better fit for the nested repeated-measures design (but see SI Appendix, Section 2.2.10 for robustness analyses which demonstrate that the results hold when the model is re-estimated without week as a random intercept). Political affiliation was also included as a covariate, which did not change the effects (see SI Appendix, Section 2.2.1 - 2.2.2). See SI Appendix, Section 2.2.11 and 5.6 for tests of statistical assumptions (Figures S13 - S16).

**Results.** Before the election in Study 1, participants reported significantly <u>higher</u> life satisfaction on days when the filter was on versus off ($\beta = 0.032$, 95% CI = [0.010, 0.053], $t(2323) = 2.87$, $p = .004$, $R^2 = .80$; see Fig. 2, top panel). No significant effects were observed, however, for affective experience ($\beta = -0.068$, 95% CI = [-0.17, 0.043], $t(1944) = -1.19$, $p = .24$, $R^2 = .27$), depressive symptoms ($\beta = -0.031$, 95% CI = [-0.11, 0.049], $t(2323) = -0.75$, $p = .46$, $R^2 = .26$), or anxiety symptoms ($\beta = -0.026$, 95% CI = [-0.10, 0.050], $t(2323) = -0.66$, $p = .51$, $R^2 = .19$). The three-level specification indicated that increases in life satisfaction held across no-filter and post-filter comparisons. While the three-level specification also suggested that depressive and anxiety symptoms improved during the filter-on period compared to the no-filter period, this pattern did not replicate in Studies 2 or 3, and therefore, we treat it as an exploratory finding (SI Appendix, Section 2.2.15, Tables S33 -S34).

During the election in Study 2, participants again reported significantly <u>higher</u> life satisfaction on days when the HAN filter was on versus off ($\beta = 0.055$, 95% CI = [0.017, 0.093], $t(2196) = 2.87$, $p = .004$, $R^2 = .76$; see Fig. 2, middle panel). Unlike Study 1, participants <u>also</u> reported significantly more positive (and less negative) affective experience ($\beta = 0.089$, 95% CI = [0.013, 0.16], $t(2197) = 2.32$, $p = .02$, $R^2 = .37$), reduced depressive symptoms ($\beta = -0.12$, 95% CI = [-0.19, -0.036], $t(2193) = -2.88$, $p = .004$, $R^2 = .43$), and reduced anxiety symptoms ($\beta = -0.13$, 95% CI = [-0.20, -0.048], $t(2172) = -3.19$, $p < .001$, $R^2 = .40$). These findings suggest that the effects of the HAN filter on well-being and mental health were greater during an emotionally intense time (i.e., the 2024 US presidential election), counter to an account in which the filter would only exert a minimal influence on well-being and mental health during emotionally intense times. The three-level specification again indicated that the life satisfaction findings held when filter-on was compared to both no-filter and post-filter comparisons. Benefits in affective experience, depressive symptoms, and anxiety symptoms in Study 2, however, were driven primarily by the contrast of filter-on versus post-filter comparisons. This was particularly true for Democrats, possibly because their candidate lost the election (see SI Appendix Table S37). Because HAN content levels were similar during the no filter and post-filter periods (see SI Appendix Table S32), this pattern suggests that HAN content carries more psychological weight when it concerns personally meaningful events.

After the election in Study 3, findings were largely similar to those in Study 1, demonstrating that participants reported significantly <u>higher</u> life satisfaction on days when the filter was on versus off ($\beta = 0.027$, 95% CI = [0.0033, 0.050], $t(5198) = 2.24$, $p = .025$, $R^2 = .70$; see Fig. 2, bottom panel). As in Study 1, there were no significant differences in affective experience ($\beta = -0.0077$, 95% CI = [-0.050, 0.034], $t(5197) = -0.35$, $p = .73$, $R^2 = .41$), depressive symptoms ($\beta = -0.0001$, 95% CI = [-0.052, 0.052], $t(5189) = -0.02$, $p = .98$, $R^2 = .29$), or anxiety symptoms ($\beta = -0.014$, 95% CI = [-0.067, 0.039], $t(5149) = -0.54$, $p = .58$, $R^2 = .24$). Thus, the size of the effects of the HAN filter on well-being and mental health in Study 3 remained similar to those observed in Study 1. Again, the three-level specification revealed effects of the HAN filter on life satisfaction, but not the other outcomes, compared to both no-filter and post-filter periods (SI Appendix, Section 2.2.15, Tables S33 -S34).

**Fig. 2:** Estimated effects of filtering HAN content on various well-being and mental health outcomes in Studies 1-3.

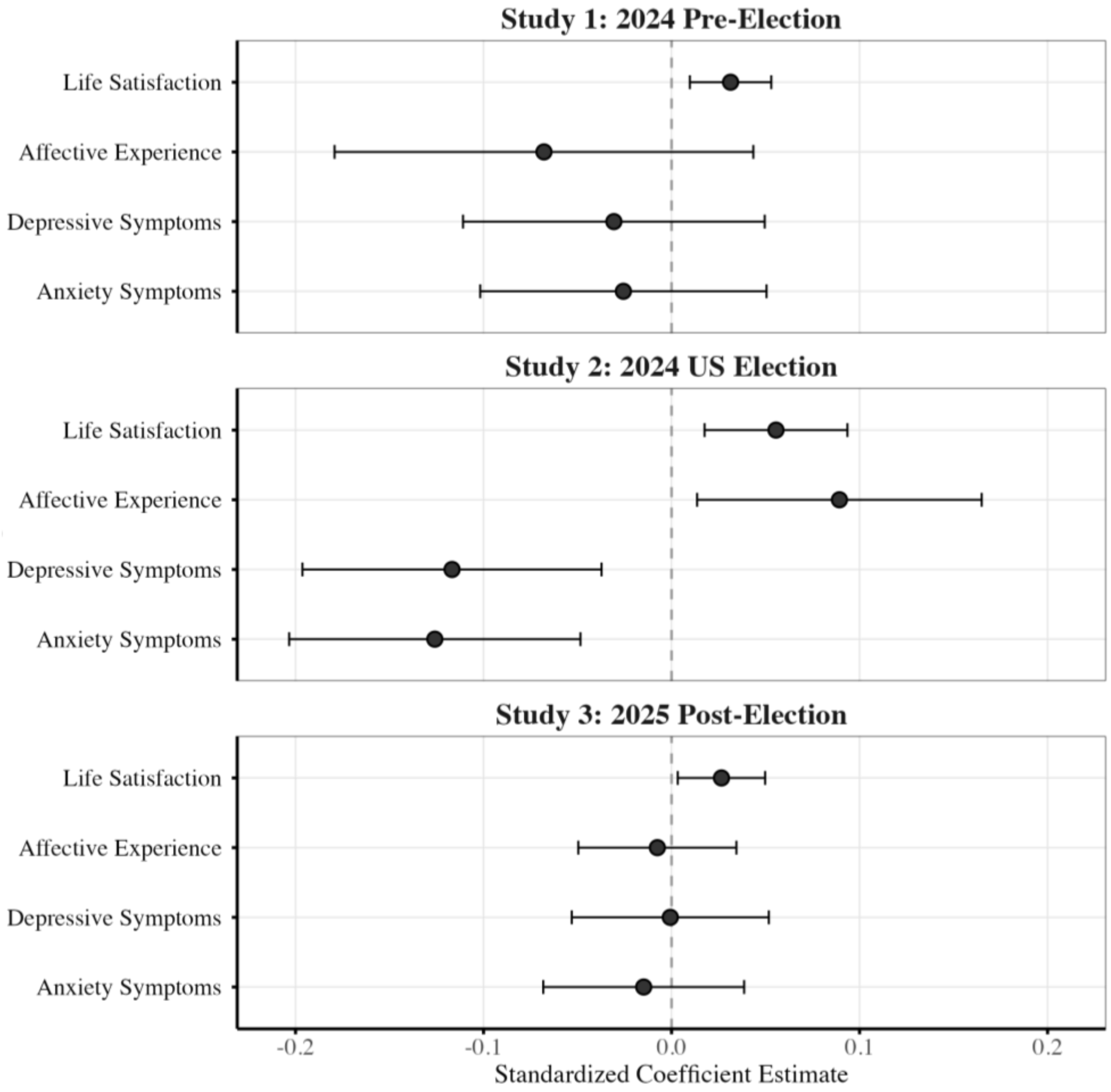

***Notes.*** *The coefficients represent the change in each well-being and mental health measure when the HAN filter was on versus off. Each point on the graph represents the standardized coefficient estimate, and the horizontal lines represent the 95% confidence intervals. The vertical dotted line at zero indicates the comparison to the non-filtered day*

To assess robustness, we pooled data across the three studies and tested potential moderators. The effect of the filter was consistent across political affiliation (Democrats vs. Republicans), gender, personality traits, and age (see SI Appendix, Section 2.2). Outcomes did not vary depending on whether the filter-on period occurred in week 2 or week 3 (see SI Appendix, Sections 2.2.5), nor did they depend on the inclusion of covariates (see SI Appendix, Sections 2.2.1). We also assessed whether the effect of the filter on life satisfaction persisted after the filter was turned off, but it did not (see SI Appendix, Section 2.2.12).

We further examined whether the benefits from the filter were associated with the hypothesized reduction in HAN content. In correlational analyses restricted to days during which participants browsed unaltered feeds (i.e., filter-off days), the association between HAN exposure and life satisfaction was not statistically detectable, likely because natural day-to-day variation in HAN exposure was too limited to reveal an effect. When the analysis was expanded to include days during which the filter actively removed HAN content, thereby introducing meaningful variation in HAN exposure, higher HAN content was significantly associated with decreased life satisfaction (see SI Appendix, Section 2.2.7). To provide further evidence that the effect of the filter was associated uniquely with changes in HAN, we repeated the correlational analyses using the daily percentage of other types of affective content (i.e., high-arousal positive [HAP], low-arousal positive [LAP], and low-arousal negative [LAN] content) as well as the percentage of political content. None of these other types of content were significantly associated with life satisfaction (see below and SI Appendix, Sections 2.2.8 – 2.2.9).

In summary, consistent with the prediction that reduced exposure to HAN content would improve well-being and mental health, filtering HAN content enhanced life satisfaction across all three studies. During the election period, the effect of the filter on life satisfaction was greater than before or after the election, and it also increased affective experience and decreased depressive and anxiety symptoms. Thus, the filter appeared to have increased impact during the emotionally intense period of the election.

## Does filtering HAN content alter platform engagement?

Filtering HAN content might reduce engagement, which might concern social media platforms (though not necessarily users). To explore this possibility, we quantified platform engagement in several ways: (1) time spent on the platform, (2) number of posts viewed, (3) number of posts liked, and (4) number of posts reposted per day. Because these measures were highly skewed, including many zero values, they were $\log(x + 1)$ transformed prior to analysis. For each outcome, we applied the same analytical approach as in the well-being and mental health analyses, leveraging both within- and between-subject comparisons using multilevel regression models with the filter condition as a dummy-coded predictor, and controlling for age, gender, political affiliation, and personality traits, as well as including random intercepts for participants and weeks.

In Study 1, time spent on the platform during filter-on and filter-off days did not differ ($\beta = 0.049$, 95% CI = [-0.032, 0.13], $t(2113) = 1.18$, $p = .24$, $R^2 = .11$, see Fig. 3, top panel). Participants viewed marginally <u>fewer</u> posts when the filter was on versus off ($\beta = -0.089$, 95% CI = [-0.18, -0.00041], $t(2227) = -1.96$, $p = .05$, $R^2 = .12$). This difference corresponded to approximately 18 fewer posts per day from a baseline of 166 posts, suggesting that participants scrolled more slowly, spending more time on each post. Neither the number of posts liked ($\beta = -0.052$, 95% CI = [-0.11, 0.0050], $t(2323) = -1.79$, $p = .07$, $R^2 = .16$), nor the number of posts shared significantly differed when the filter was on versus off ($\beta = -0.083$, 95% CI = [-0.17, 0.0051], $t(2323) = -1.85$, $p = .07$, $R^2 = .05$).

Study 2 largely replicated these findings. While filter status did not change daily time spent on the platform ($\beta = -0.033$, 95% CI = [-0.12, 0.055], $t(2100) = -0.73$, $p = .46$, $R^2 = .12$, see Fig. 3, middle panel), when the filter was on, participants viewed fewer posts ($\beta = -0.090$, 95% CI = [-0.16, -0.019], $t(2183) = -2.49$, $p = .013$, $R^2 = .15$). Once again, the number of posts liked ($\beta = -0.028$, 95% CI = [-0.085, 0.030], $t(2196) = -0.94$, $p = .35$, $R^2 = .14$) and shared showed no significant difference when the filter was on vs. off ($\beta = -0.034$, 95% CI = [-0.11, 0.039], $t(2196) = -0.91$, $p = .36$, $R^2 = .21$).

Study 3 also yielded similar results. When the filter was on, participants spent a similar amount of time on the platform ($\beta = -0.029$, 95% CI = [-0.077, 0.019], $t(4927) = -1.18$, $p = .24$, $R^2 = .03$), but viewed fewer posts ($\beta = -0.14$, 95% CI = [-0.19, -0.096], $t(5160) = -5.75$, $p < .001$, $R^2 = .04$). Again, the number of posts liked did not differ significantly when the filter was on versus off ($\beta = -0.0066$, 95% CI = [-0.045, 0.031], $t(5197) = -0.34$, $p = .74$, $R^2 = .03$). In Study 3, however, participants shared fewer posts when the filter was on versus off ($\beta = -0.078$, 95% CI = [-0.14, -0.021], $t(5197) = -2.66$, $p = .008$, $R^2 = .04$).

**Fig. 3:** Estimated effects of HAN filter on engagement metrics for Studies 1-3.

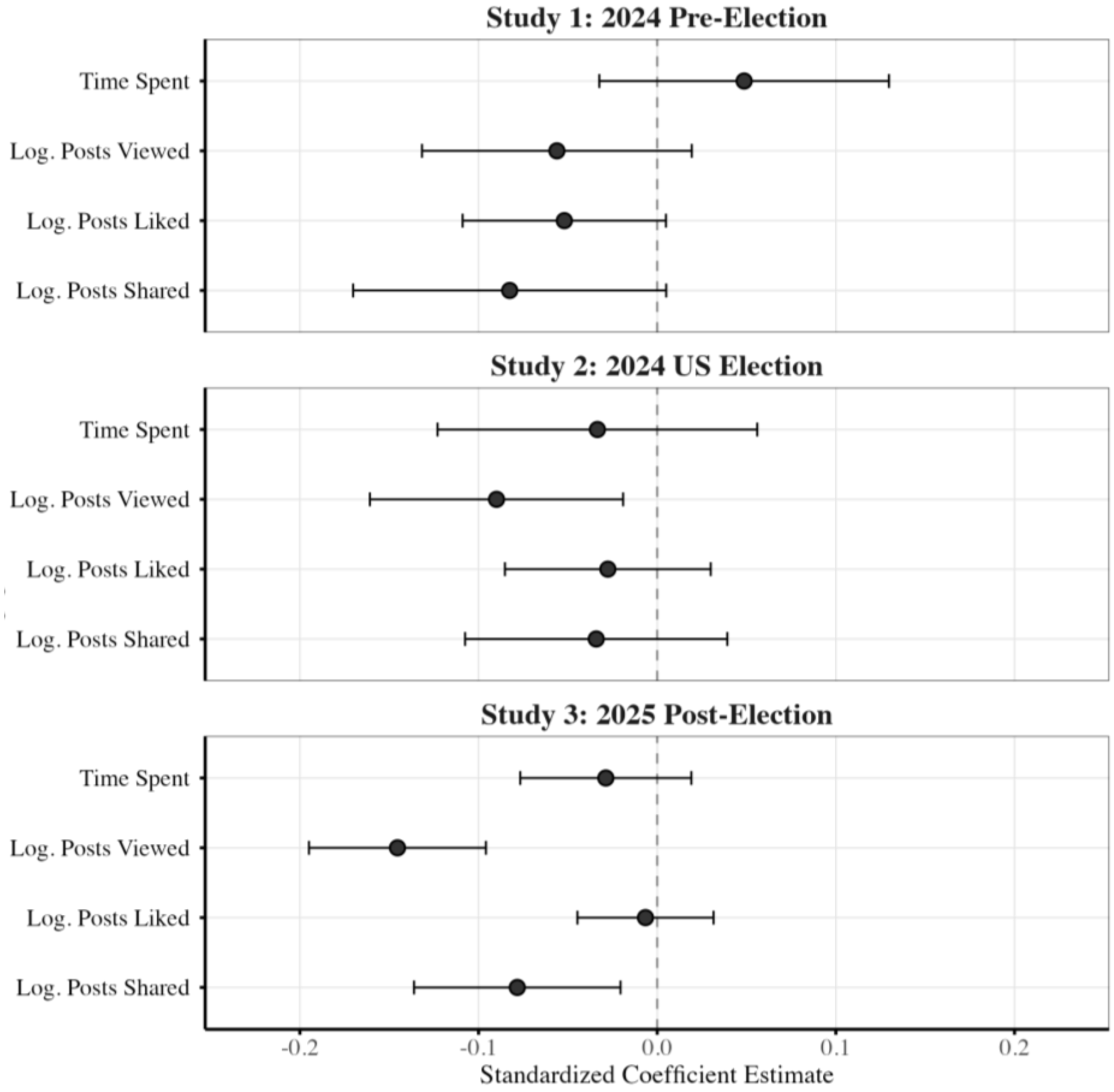

***Notes.*** *The standardized coefficients represent the change in each measure when the HAN filter was on versus off. Each point on the graph represents the coefficient estimate, and the horizontal lines represent the 95% confidence intervals. The vertical dotted line at zero indicates the comparison to the filter-off days.*

In sum, across all three studies, participants spent comparable time on the platforms but viewed marginally fewer posts on days when the filter was on, consistent with spending more time on each post. Liking and sharing of posts were not consistently reduced. To ensure that these findings did not depend on sample size, we pooled data across all studies to increase power. In the pooled analysis, liking did not change, whereas sharing decreased when the filter was on (see SI Appendix, Section 2.2.3). This pattern aligns with prior work suggesting that high-arousal negative content is more viral (Knutson et al., 2024; Schöne et al., 2021, 2023).

To assess the robustness of the filter’s effects on each of the well-being and mental health outcomes in light of decreases in posts viewed and shared, we replicated the primary analyses using pooled data from all three studies while controlling for these engagement measures (see SI Appendix, Section 2.2.4). The effect of the filter on all outcomes apart from affective experience remained robust. We also examined whether participants might have compensated for reduced HAN content exposure with increased social media use on other platforms (e.g., by spending more time on their phones). Analyses of self-reported phone use showed no evidence for platform substitution when the filter was on (see SI Appendix, Section 2.2.6).

## Does filtering HAN content alter participants’ political engagement or news knowledge?

Other concerns about the HAN filter intervention might include unintended reductions in political engagement or knowledge about current events. To examine these possibilities, we added two measures to Study 3: (1) Each week, we asked participants how much they were willing to donate from a hypothetical $20 to their preferred political party (Bonica, 2019), and (2) at the end of the fourth week, we administered a news knowledge quiz, covering news events from the four weeks the participants were in the study. We analyzed weekly donation intentions using the same multilevel model as in the well-being and mental health analyses (filter status dummy-coded; covariates for age, gender, personality, political affiliation; random intercepts for participants and weeks). The news knowledge quiz was modeled as a purely between-subjects outcome with a simple regression controlling for the same covariates as the other models.

Donation intentions did not differ significantly during weeks when the filter was on versus off ($\beta = -0.033$, 95% CI = [-0.068, 0.0020], $t(3072) = -1.85$, $p = .07$, $R^2 = .03$), suggesting little effect of the HAN filter on political engagement. Interestingly, participants scored significantly higher on news knowledge at the end of the four-week study if they had been in one of the filter treatment groups than if they had been in the control group ($\beta = 0.14$, 95% CI = [0.061, 0.22], $t(215) = 3.45$, $p < .001$, $R^2 = .08$).

Because this measure was collected only once at the end of Study 3, we interpret this result as preliminary but promising.

# DISCUSSION

Three longitudinal field experiments provided causal evidence linking exposure to high-arousal negative (HAN) affective content on social media to changes in well-being and mental health, particularly life satisfaction. Filtering HAN content from social media feeds lifted life satisfaction, an effect which generalized across party affiliation and other demographic variables. Filtering HAN content did not clearly reduce engagement, since time spent on the platform and post endorsements remained unchanged. Filtering HAN content did, however, decrease the number of posts viewed, consistent with users spending more time on fewer posts. The intervention also did not reduce measures of political engagement or news knowledge (and if anything, increased news knowledge instead).

Interestingly, the influence of filtering HAN content was stronger, rather than weaker, during emotionally intense periods like the United States presidential election. Specifically, the effect size of the influence of the filter on life satisfaction rose from $\beta = .032$ in Study 1 (before the election) and $\beta = .027$ in Study 3 (after the election) to $\beta = .055$ in Study 2 (during the election). During the election, the filter also increased positive affective experience and reduced anxiety and depressive symptoms, consistent with prior research showing that complete abstinence from social media can exert stronger effects on well-being during political events (Asimovic et al., 2021). Together, these findings suggest that while the impact of social media exposure on well-being depends on the affective content encountered, the strength of this influence may vary based on variation in temporal and emotional context. Specifically, during particularly stressful times (like a presidential election), people may be more influenced by increased HAN content.

The HAN filter’s influence on life satisfaction was moderate in size, consistent with effect sizes observed in other large-scale social media studies utilizing total abstinence interventions. For instance, the filter’s effect on life satisfaction during regular social media use outside of political events (Study 1: $\beta = 0.032$; Study 3: $\beta = 0.027$) and during an emotionally intense event (Study 2: $\beta = 0.055$) were similar to improvements resulting from complete deactivation of social media (i.e., Facebook and Instagram), which led to gains of 0.041–0.060 standard deviations for different types of well-being and mental health (Allcott et al., 2020). Effects of this size are comparable in magnitude to the daily life-satisfaction cost of an 18-minute longer commute (Stutzer & Frey, 2008), or to the life-satisfaction differential observed between households earning approximately 8 to 17% more annual income (Stevenson & Wolfers, 2013). Given that over 75% of the U.S. population spends an average of two hours per day on social media (Pew Research Center, 2024), even small effects might have meaningful cumulative implications for public health, both within a single user as an effect accumulates day after day, and across the population as it scales to millions of users. Importantly, the observed effects on well-being reflect immediate responses to recent social media exposure, since we did not observe carryover at a one-day lag. Thus, the longevity of these effects, and whether repeated filtering can accumulate into durable change, pose open questions for future research.

## Implications for users

These findings not only specify which kinds of affective content can harm users' well-being and mental health, but also may offer users more transparent control over their social media feeds, which could empower them to shape and improve their online experience (Bernstein et al., 2023). While interventions that remove or restrict topics or sources may raise concerns about censorship, this approach instead focused on sentiment or emotional tone (including swear and curse words) rather than topic content or sources (see SI Appendix, Section 1 for content analysis). In contrast to interventions that require complete cessation of social media activity, which may reduce harms but also possibly benefits related to information retention and social connection (Allcott et al., 2020; Oldemburgo de Mello et al., 2024), our approach provides a more targeted alternative that allows users to flexibly implement filtering in response to changing life events, stressors, or periods of heightened emotional intensity.

## Externalities of the HAN filter

One concern about technologies that influence social media content involves the possibility of altering news knowledge and political engagement. For instance, prior researchers have reported that logging off social media may restrict news knowledge (Allcott et al., 2020; Asimovic et al., 2021). Because political content often contains negative sentiment (particularly in the United States) (Soroka et al., 2019), filtering political content might have similar effects. Our language analysis, however, demonstrated that the filter did *not* appreciably alter political content (see Methods and SI Appendix S6.7). Further, in Study 3, the filter appeared to *increase* rather than decrease news knowledge. A plausible but speculative explanation is that HAN filtering reduced lower-quality information (Knutson et al., 2024), increasing the availability of relatively higher-quality information, and resulting in more accurate comprehension and recall. Activating the filter also appeared to have no significant effects on willingness to donate to political causes, providing evidence that modifying social media feeds need not diminish political engagement or news knowledge.

Since social media companies often aim to maximize engagement, they might focus instead on the impact of sentiment filters on user engagement. Within our daily browsing protocol, filtering HAN content did *not* reduce time spent on the platform or the number of posts liked, although it reduced the number of posts viewed and shared. Participants were, however, prompted to browse at least 100 posts each evening, setting a floor on the number of posts viewed. In studies that manipulated content exposure without such an engagement requirement, reducing toxic content lowered time on the platform in one study (Beknazar-Yuzbashev et al., 2025), but reducing exposure to extreme political content preserved overall platform enjoyment in another study (Brady et al., 2026). Together, these results suggest that engagement effects may depend on the intervention design and context, and that targeted content reductions need not drive users away. Within our design, the pattern of findings implies that filtering HAN reduced certain low-effort or reflexive forms of engagement but supported more intentional or selective processing. Prior research suggests that users often prefer less negativity and also view emotionally toxic content as socially harmful (Auxier, 2020; Rathje, Robertson, et al., 2024). Consistent with work showing that tailoring digital content to users’ psychological preferences can increase engagement (Matz et al., 2017), aligning affective content with users’ stated preferences and giving users control over such alignment may encourage more sustained engagement and platform loyalty. Thus, improving well-being and mental health and preserving engagement need not pose conflicting goals between the user and platform.

## How much negative sentiment should be filtered?

A relevant design question might focus on how much negative sentiment to filter from one’s social media feeds. In the present work, the filter removed nearly all HAN content from social media feeds, which constituted about 20% of the feed (see SI Appendix Section 6.12, Tables S46-47), but total removal may not be necessary. Importantly, the filter continued to include low-arousal negative content along with other types of affective content. In some circumstances, however, awareness of highly intense negative events might be critical even if users prefer to avoid them (Lee et al., 2024). Moreover, individuals and cultures may vary in their valuation of negative affective states (Clobert et al., 2022; Hsu et al., 2021; Sims et al., 2015), so while some might opt to filter all HAN posts, others might prefer to retain some. Effective filtering might require balancing false positives (removing content that does not warrant removal) against false negatives (failing to remove content that does). The goal of the present research was not to prescribe what people should see, but rather to demonstrate the causal impact of exposure to HAN affective content on users’ well-being and mental health, so that they can make their own informed decisions about the extent to which they prefer to encounter HAN content in their social media feeds.

## Contributions to the literature

This work makes several contributions. First, in a predominantly correlational area of research, the study utilized a field intervention to causally manipulate content in users’ social media feeds. Second, the study examines associations between HAN content and well-being across three different time periods (i.e., before, during, and after the 2024 U.S. presidential election). Third, this work focuses on *how* social media can affect mental health and well-being through exposure to specific types of content.

The findings add to a growing body of evidence addressing unintended negative consequences of social media exposure for users, including increasing political polarization (Piccardi et al., 2025; Rathje, Pretus, et al., 2024) and the spread of misinformation (Slaughter et al., 2025). At the same time, these findings suggest that improving user well-being and mental health does not require that users completely abandon social media. Instead, across three longitudinal field experiments in naturalistic environments, targeted and evidence-based design modifications can meaningfully improve well-being and mental health. These changes did not require active behavior change or explicit awareness, and preserved engagement on the platform. Tools that allow users to filter HAN content, or platform-level implementations that reduce harmful exposure may therefore offer a practical path toward safer and healthier online experiences.

## Limitations

The filtering intervention was developed specifically for desktop devices on a particular social media platform (i.e., Twitter/X), raising questions about generalization to other devices and platforms. While this research focused on desktop use, a substantial share of social media activity occurs on mobile phones, where content presentation and interaction patterns may vary. Moreover, the types of affective content that negatively influence well-being and mental health might vary across platforms. For instance, HAN content might be more prominent on the text-based Twitter/X platform, whereas on more visual platforms (e.g., Instagram, TikTok), positively valenced posts (e.g., travel, celebrations, and body images) may dominate. Such “positive” content might still have detrimental impacts, however, by triggering upward social comparison, body-image concerns, or lower self-esteem (Fardouly et al., 2015). Thus, future research should test whether and how such interventions generalize across devices, platforms, and content modalities.

Another limitation involves restricted sample demographics, since the current research focused on users in the United States. The impact of high arousal negative content on well-being and mental health may vary as a function of cultural differences (including preferences to experience certain emotional states or ideal affect (Tsai et al., 2006, p. 2)). For instance, cultures that value high-arousal positive emotions might be particularly distracted by HAN content, since it conflicts with their emphasis on positivity (Hsu et al., 2021). Future research involving larger and more diverse samples (including culture and demographics) might clarify whether the impact of HAN content on well-being and mental health varies as a function of these factors. Extending a similar design to an adolescent sample might also reveal why research has yielded weak and inconsistent associations between social media use and well-being in that group, addressing the need for studies that can "measure exposure to social media affordances" in order to "understand causal directions" in adolescents (Committee on the Impact of Social Media on Adolescent Health et al., 2024).

In summary, this research provides causal evidence that reducing exposure to high arousal negative affective (e.g., anger, fear, outrage) content on social media increases users’ life satisfaction and may further enhance other aspects of well-being and mental health during emotionally intense periods. Such filtering does not suppress political content, reduce time spent on the platform, or decrease news knowledge. Beyond design implications, these findings underscore the importance of transparency. Informing users about the effects of different types of content may empower them to make their own choices about shaping their online environments. Together, the results suggest a path forward for creating healthier digital spaces that can preserve the social and informational value of social media while minimizing negative impacts on user well-being and mental health.

# MATERIALS AND METHODS

All procedures were approved by the Stanford University Institutional Review Board (IRB #56438). The methods, hypotheses, and data analysis plan for Studies 2 and 3 were preregistered before data collection based on results from Study 1, which was not preregistered. The preregistrations specified three primary hypotheses: the first two focused on emotion norms on social media, but the third predicted that filtering high-arousal negative content improves well-being outcomes (H3). The present manuscript focuses on H3, which directly tests the filter's downstream effect on life satisfaction, affective experience, depressive symptoms, and anxiety symptoms; analyses pertaining to H1 and H2 are reported in SI Appendix, Section 3 for completeness. All study materials, anonymized data, analysis scripts, and preregistrations are available on OSF: https://osf.io/cxv48/.

## Participants

Eligibility criteria required that participants in all studies be 18 years or older, identify as either Democrat or Republican on the pre-screener, report using the relevant social media site (i.e., X.com) at least once per week on Google Chrome or Microsoft Edge browsers, and consent to share their social media activity data. Participants received $1 after completing the pre-screen survey and $60 after completing the main study.

For Study 1 (before the election), we recruited 154 participants from the United States via the CloudResearch participant platform. Since this was the first study of its kind, the sample size was not determined through a power calculation. Study 1 included four staggered recruitment waves ranging from 19 to 53 participants, occurring from June 3 to July 8, 2024, and then from September 2 to October 6, 2024. The final sample included 97 U.S.-based adults (35 female, 61 male, 1 unspecified; age: $M = 34.56$, $SD = 10.57$, range = 18–67; 61.9% Democrats, 38.1% Republicans; see SI Appendix, Section 0.3 for details). Study 1 did not include a control group; participants were assigned to treatment group 1 ($N = 74$, 76.3%, who received the HAN filter during week 2) or treatment group 2 ($N = 23$, 23.7%, who received the HAN filter during week 3). Inference therefore relied on within-person contrasts, comparing each participant's filter-on week to their filter-off weeks.

For Study 2 (during the election), based on our power analysis, the pre-registered sample size was 145, but we recruited more to account for individuals dropping out over the one-month testing period (see SI Appendix, Section 0.2). We recruited 153 participants for a month-long study via the CloudResearch participant platform, targeting U.S.-based users. The same eligibility criteria as Study 1 were applied. A total of 92 participants (37 females, 54 males, 1 other; age: $M = 34.84$, $SD = 11.80$, range = 19-74; 69.6% Democrats, 30.4% Republicans) successfully completed the four weeks of data collection. None were excluded.

For Study 3 (after the election), we recruited 573 participants from the United States via the CloudResearch and Bovitz platforms. To meet the sample size indicated by the power analysis ($N = 200$) and account for potential attrition, we intentionally exceeded the initial recruitment target. Participants were recruited in eight staggered waves, ranging in size from 15 to 94, between January 5th and March 30th, 2025. Ultimately, 251 participants successfully completed the four-week study. 34 participants were excluded from the analysis because their geolocation data indicated they were outside the United States, and platform providers flagged them as potentially fraudulent. Therefore, the total sample size analyzed included 217 participants (78 females, 137 males, 2 others; age: $M = 36.42$, $SD = 11.46$, range = 18-71, 52.5% Democrats, 46.1% Republicans, 1.4% Independent; see Table S1 for detailed breakdown).

See SI Appendix Section 4 for analyses confirming that attrition did not differ systematically across conditions.

## Procedure

Eligible participants completed the baseline survey by Sunday night before the start of the month-long study. The baseline survey captured demographics, personality (TIPI: Gosling et al., 2003)), and baseline levels of life satisfaction (SWLS: Diener et al., 1985), affective experience (AVI: Tsai et al., 2006)), anxiety symptoms (SAS: Zung, 1971), and depressive symptoms (CES-D: Radloff, 1977). At the end of the survey, participants were instructed to download the browser extension. Upon installation, participants in Study 1 were randomly assigned to one of two treatment conditions (i.e., filter treatment group 1, filter treatment group 2); participants in Studies 2 and 3 were randomly assigned to one of three conditions (i.e., filter treatment group 1, filter treatment group 2, or the control group) through a randomizer embedded in the extension.

Participants were encouraged to use the social media site as usual. Starting the next day (i.e., Monday), participants received a daily reminder email at 7 PM (local time), prompting them to open their social media browser, scroll through their feed, and complete the daily survey. A yellow banner on the browser displayed the same instructions and revealed the survey link after participants had scrolled through 100 posts in a single session. The daily survey assessed life satisfaction, anxiety symptoms, depressive symptoms, affective experience, and phone use (except for the first 57 participants in Study 1, for whom phone use was assessed at the end of their participation). Participants followed this procedure every day for four weeks. In Studies 2 and 3 (but not Study 1), participants also completed a weekly survey each Sunday with exploratory measures that were not analyzed in this project (see SI Appendix Section 0.5). In Study 3, we added an assessment of political engagement via a hypothetical donation task (Bonica, 2019), and at the end of the study, we included a news knowledge quiz.

For participants assigned to the treatment groups, the extension filtered out HAN content from their feeds during the second week for filter treatment group 1 and during the third week for filter treatment group 2. This staggered design helped to account for cohort effects, effects of study timing, and events that happened during specific weeks. Participants in the control group received their feed content throughout the entire four weeks with no filtering. This control group not only allowed for a clean comparison without the effects of filtering but also protected against demand effects since participants in the control group were blind to condition and had the same expectations as those in the treatment groups. As a second check on demand, upon completing all four weeks of the study, participants were asked what they thought had been manipulated; none correctly identified either the content category or the timing of the filtering. They then received a debriefing in their final survey and were instructed to uninstall the extension. Compensation was provided at the end of each week of the study.

In Study 1, filtering did not coincide with any single major event (see SI Appendix, Section 6.2 for overviews of events during the study durations), and the wave design ensured that events were balanced across filter-on and filter-off weeks. In Study 2, the primary difference between the two treatment conditions involved the time of content filtering relative to the election period. For treatment group 1, filtering of HAN content occurred during the week of the election, while for treatment group 2, filtering took place in the week following the election. In the SI Appendix, Section 2.2.5, we show that filter week (2 or 3) had no significant effect on the results. For Studies 2 and 3, we added a control group in which participants received their usual feed throughout the four-week period. As with Study 1, Study 3 did not coincide with any single major event, and the wave design ensured that events were balanced across filter-on and filter-off weeks.

## Materials

Participants completed three types of surveys: (1) a baseline survey at the start of the study, (2) a daily survey at the end of each day for four weeks, and (3) a weekly survey at the conclusion of each week.

*Baseline Survey.* In the baseline survey, participants first provided demographic information, including age, gender, ethnicity, educational level, political party affiliation, and socioeconomic status. We assessed participants’ personality traits using the Ten Item Personality Inventory (TIPI: Gosling et al., 2003)), in which they rated the extent to which 10 pairs of traits applied to them (e.g., “extraverted, enthusiastic”) on a scale from 1 (Disagree strongly) to 7 (Agree strongly) (see SI Appendix, Section S0.5 for all survey items).

We also collected baseline measures for all four well-being and mental health outcomes: (1) *Life satisfaction* was assessed using the 5-item Satisfaction with Life Scale (SWLS (Diener et al., 1985)), where participants rated their agreement with 5 statements (e.g., “I am satisfied with my life”, “The conditions of my life are excellent”) on a scale from 1 (Strongly disagree) to 7 (Strongly agree). An average of these items provided an overall life satisfaction score. (2) *Affective experience* was assessed using the actual affect component of the Affect Valuation Index (AVI: Tsai et al., 2006)). Participants rated how frequently they experienced 39 states (e.g., enthusiastic, dull, excited, sleepy) during a typical week, on a scale from 1 (Never) to 5 (All the time). Affective experience was calculated by subtracting the average score of the negative affect items from the average score of the positive affect items, with both subscales containing an equal number of items. (3) *Depressive symptoms* were measured using the 20-item Center for Epidemiologic Studies Depression Scale (CES-D: Radloff, 1977)), where participants rated how frequently they experienced 20 symptoms (e.g., being bothered) during the past week on a scale from 0 (Rarely or none of the time) to 3 (Most or all of the time), and their scores were averaged. (4) *Anxiety symptoms* were measured using the 20-item Zung Self-Rating Anxiety Scale (SAS: Zung, 1971)). Participants rated how often they experienced these symptoms (e.g., feeling more nervous and anxious than usual, feeling afraid for no reason) during the past week on a scale from 1 (A little of the time) to 4 (Most of the time), and their scores were averaged. These four outcomes were selected to cover a range of well-being and mental health measures that have been the focus of previous research (Kross et al., 2021). Additional details on all measures and scoring procedures are available in the SI Appendix, Section 0.5.

*Daily Survey.* We reassessed each well-being and mental health outcome using shortened versions of the measures introduced in the baseline questionnaire to track fluctuations in these measures on a day-to-day basis while minimizing participant burden. We chose the items that loaded highest on each measure. Life satisfaction was captured using three items from the SWLS. Affective experience was measured using a 12-item version of the AVI. Anxiety symptoms were assessed using 3 items of the SAS; depressive symptoms were measured with four items from the CES-D. Participants rated each item at the end of the day. Participants also reported whether and how much they used their phones to browse the social media platform (Twitter/X); for the first 57 participants in Study 1, phone use was assessed only in the final weekly survey; for the remaining participants and subsequent studies, phone use was assessed daily.

*Weekly Survey.* In Studies 2 and 3 (but not Study 1), participants completed a weekly survey each Sunday. The weekly survey included exploratory items assessing misinformation and political polarization (see SI Appendix, Section 0.5 for the full item set). In the present manuscript, we focused on two measures that were included only in Study 3. To assess weekly political engagement, participants were asked to imagine receiving $20 and to use a slider ranging from 0 to $20 to indicate how much they would be willing to donate to a political party or candidate they supported. On the final Sunday of Study 3 only, participants completed a news knowledge quiz based on the New York Times Weekly News Quiz. The quiz consisted of 20 true or false questions, with five questions covering each of the four weeks of their participation. We then calculated the number of questions each participant answered correctly.

## Data Collection Plugin

During each study, participants installed a browser extension that modified their feed on the social media platform (i.e., X.com). The extension, available on the Chrome

Web Store, worked with the web version of the social media site and was compatible with both Google Chrome and Microsoft Edge browsers. The extension became active only after participants provided consent, and it operated exclusively on the social media site’s main feeds (i.e., the algorithmic feed and the chronological "Following" feed).

Once active, the extension sent each post in the feed to a research server before it appeared on the screen. The text of each post was analyzed using SentiStrength (Thelwall et al., 2012), a lexical sentiment analysis tool that independently estimates the intensity of positive and negative affect in a given post on a 5-point scale. Posts therefore received both positivity and negativity scores. These scores were translated into four affect types: High-Arousal Positive (HAP; e.g., excitement; positivity score $\geq 3$), Low-Arousal Positive (LAP; e.g., calm; positivity score $= 2$), Low-Arousal Negative (LAN; e.g., dull; negativity score $= -2$), High-Arousal Negative (HAN; e.g., anger or fear; negativity score $\leq -3$), or Neutral (NEU; positivity score $= 1$ and negativity score $= -1$). Importantly, posts were filtered out if their negativity score was high enough to meet the HAN criterion, even if they also contained positive content. SentiStrength shows moderate performance for affect detection in short social web texts: in its unsupervised (lexicon-based; no dataset-specific training) mode, it achieved 59.2% accuracy for positive and 66.1% accuracy for negative sentiment, and its scores correlated with human ratings (rs = .54 and .49, respectively) (Thelwall et al., 2012). Posts categorized as containing HAN content were flagged and removed from the feed for participants assigned to the treatment conditions. The filtering process thus occurred in real-time with minimal delay (i.e., a maximum of 2 seconds for 30 posts), and was invisible to users.

The extension also recorded user behavior on social media, including which posts they saw, how long they viewed each post, and whether they liked or shared the content. The extension did not monitor content outside the news feed, such as when a user viewed another user's profile or sent private messages.

## Content Removed By Filter

### *Affective Content (Sentiment Category Validation).*

We verified that the filter reduced HAN affective content without altering other types of affective content (HAP; LAP; LAN; see SI Appendix, Section 6.4, Table S18 for social media post examples). To do so, we conducted a multilevel regression with HAN filter status (on vs. off) as a dummy-coded predictor (reference level: filter-off), with the percentage of HAN content as the dependent variable, and with participants as a random intercept. ==

As expected, in each study, the filter substantially reduced exposure to HAN content for the treatment groups. In Study 1, HAN exposure was reduced from 19.50% when the filter was off to 0.89% when the filter was on ($b$ = -18.61, 95% CI = [-19.31, -17.91], $t(2240.00)$ = -51.78, $p < .001$, $R^2 = .49$). This content was primarily replaced by neutral content that increased by 7.91% ($b$ = 7.91, 95% CI = [6.95, 8.88], $t(2240.00)$ = 16.06, $p < .001$, $R^2 = .44$) when the filter was on. In Study 2, HAN decreased from 19.91% when the filter was off to nearly 0% when the filter was on ($b$ = -19.91, 95% CI = [-21.04, -18.78], $t(2196)$ = -34.49, $p < .001$, $R^2 = .30$), with a corresponding 9.71% increase in Neutral content when the filter was on ($b$ = 9.71, 95% CI = [8.27, 11.16], $t(2196)$ = 13.16, $p < .001$, $R^2 = .05$). Similarly, in Study 3, HAN exposure dropped from 18.69% when the filter was off to 0.60% when the filter was on ($b$ = -18.09, 95% CI = [-18.76, -17.41], $t(5200)$ = -52.46, $p < .001$, $R^2 = .27$), accompanied by an 8.49% increase in Neutral content when the filter was on ($b$ = 8.49, 95% CI = [7.55, 9.43], $t(5200)$ = 17.73, $p < .001$, $R^2 = .03$). Residual HAN exposure in the filter-on condition occurred only when temporary technical issues required the extension to briefly revert to the original feed to avoid disrupting the user experience; as a result, a very small amount of HAN content occasionally appeared despite the filter being active.

Across all three studies, there was no significant difference in the amount of HAP content and LAP content in users’ feeds when the filter was off versus on. There was, however, a slight increase in LAN content when the filter was on, although it was less than the increase in Neutral content. Full results for all affect types are reported in the SI Appendix, Section 5.2 (Figure S3) and Section 6.12 (Tables S46-S47). When asked at the end of the study to guess what had changed in their feeds, no participant in any study correctly identified that HAN content had been filtered.

### *Linguistic and Topical Content (Open-Vocabulary Exploratory Language Analyses).*

While the filter was designed to target HAN content, it may have also removed specific topics, word categories (see analysis using LIWC 22: Boyd et al., 2022) categories in SI Appendix Section 1.1.1), or linguistic styles that tend to co-occur with high-arousal negativity (SI Appendix Sections 1.1.2 and 1.1.3). We were particularly interested in whether the filter might suppress linguistic content related to politics. Therefore, we conducted an exploratory natural language processing analysis on content encountered during days when the filter was on vs. off. Following the differential language analysis framework (Eichstaedt et al., 2021; Schwartz et al., 2017), we predicted filter status (on vs. off) based on the words and phrases present in participants’ feeds each day, using the open-source Python-based language analysis infrastructure Differential Language Analysis ToolKit (dlatk.wwbp.org: Schwartz et al., 2017). Age, gender, personality, and political affiliation were included as covariates to account for participants’ demographic characteristics. Supplementary analyses highlighted which constructs, word categories, and topics were most affected (see SI Appendix, Section 1, Figures S7 - 9).

In Study 1, participants encountered an average of 3,111 words per day (*SD* = 3,381): 2,758 on filter-on days (*SD* = 3,244) and 3,337 on filter-off days (*SD* = 3,446; see Appendix Section 2.2.4 for filter effect analysis adjusted for posts viewed and other engagement metrics). This analysis reveals two types of words that participants were less likely to see when the filter is on: (1) HAN-dictionary words (e.g., “worst,” “crying”), and (2) words that co-occur with HAN-dictionary words such as “President Biden,” “Supreme Court,” and “United Kingdom” (Fig. 4, top panel). When the filter was on, participants were more likely to see words referencing presidential candidates (e.g., “Kamala Harris,” “Donald Trump”) as well as entertainment and sports terms (e.g., “Taylor Swift,” “championship”). Topic modeling analyses (see SI Appendix, Section 1, Figure S7) further confirmed that political themes continued to appear even when the filter was on. These results suggest that the filter selectively reduced HAN content without suppressing political content.

In Study 2, participants encountered an average of 2,879 words per day (*SD* = 2,038); 2,482 words (*SD* = 1,854) on filter-on days, and 2,954 words (*SD* = 2,062) on filter-off days. When the filter was on, participants were less likely to encounter HAN-related terms (e.g., “fighting” and “hate”) as well as words such as “border” and “war” (see Fig. 4 middle). When the filter was on, participants were more likely to see references to Halloween, as well as terms related to the election and its candidates. Topic modeling analyses (see SI Appendix, Section 1, Figure S8) further confirmed that political themes continued to appear even when the filter was on.

In Study 3, participants saw 2,275 words per day on average (*SD* = 2,978): 1,804 on filter-on days (*SD* = 2,571) and 2,365 on filter-off days (*SD* = 3,041; SI Appendix, Section 2.2.4 reports engagement-adjusted estimates). Filtering reduced HAN terms (e.g., “fighting,” “hate”) and topic words (e.g., “Elon Musk,” “cancer,” “corruption,” “Democrats”) (Fig. 4, bottom). Political terms (e.g., “Barron,” “deportations,” “ICE”) remained when the filter was on. We observed similar effects of HAN filtering on content for participants identifying as Democrats and as Republicans, suggesting that the intervention was not biased toward either political orientation (see SI Appendix, Sections 2.2.1 and 2.2.2). Similar to the previous studies, political topics appeared in both the more and less frequent content when the filter was on (see SI Appendix, Section 1, Figure S9).

### *Political and Partisan Content (Transformer-Based Content Classification)*

To validate the exploratory language analyses described above, we conducted an additional analysis quantifying the share of political vs. non-political content across filter-on and filter-off days. Furthermore, to ensure that the HAN filter did not disproportionately reduce content of any political leaning (left vs. right), we further classified the political posts to predict their most probable leaning. We used a transformer-based text classifier trained on political discourse datasets to identify the orientation of each post (Burnham et al., 2024) and aggregated predictions by participant and day to estimate the share of political and partisan content. We then fitted multilevel regressions in which filter status (on vs. off, with off as the reference) predicted the daily percentage of political content and the percentages of left- and right-leaning content, with participant random intercepts to account for repeated measures.

In Study 1 (before the election), political content comprised 33.89% on filter-off days; turning the filter on reduced this share by 2.62 percentage points ($b = -2.62$, 95% CI $[-3.61, -1.63]$, $t(2206) = -5.19$, $p < .001$, $R^2 = .73$). In Study 2 (during the election), political content averaged 45.95% when the filter was off, and turning the filter on did not significantly change this ($b = 0.66$, 95% CI $[-0.89, 2.21]$, $t(1991) = 0.83$, $p = .40$, $R^2 = .71$). In Study 3 (after the election), political content averaged 39.00% when the filter was off and likewise showed no significant reduction with the filter on ($b = -0.83$, 95% CI $[-1.87, 0.21]$, $t(2071) = -1.56$, $p = .12$, $R^2 = .73$). Together, these results indicate that overall the HAN filter did not consistently reduce political content (SI Appendix Section 5.3 Figure S4). Analyses of right and left leaning content revealed that for both Democrats and Republicans, the filter removed slightly more posts that leaned toward their own party, again demonstrating that the filter was not biased against any political affiliation (SI Appendix, Section 5.3 Figures S5-S6, Section 6.7.2 Tables S29 – S30).

**Fig. 4:** Words and phrases users were less (left) or more (right) likely to see when the filter was on for Studies 1, 2, and 3

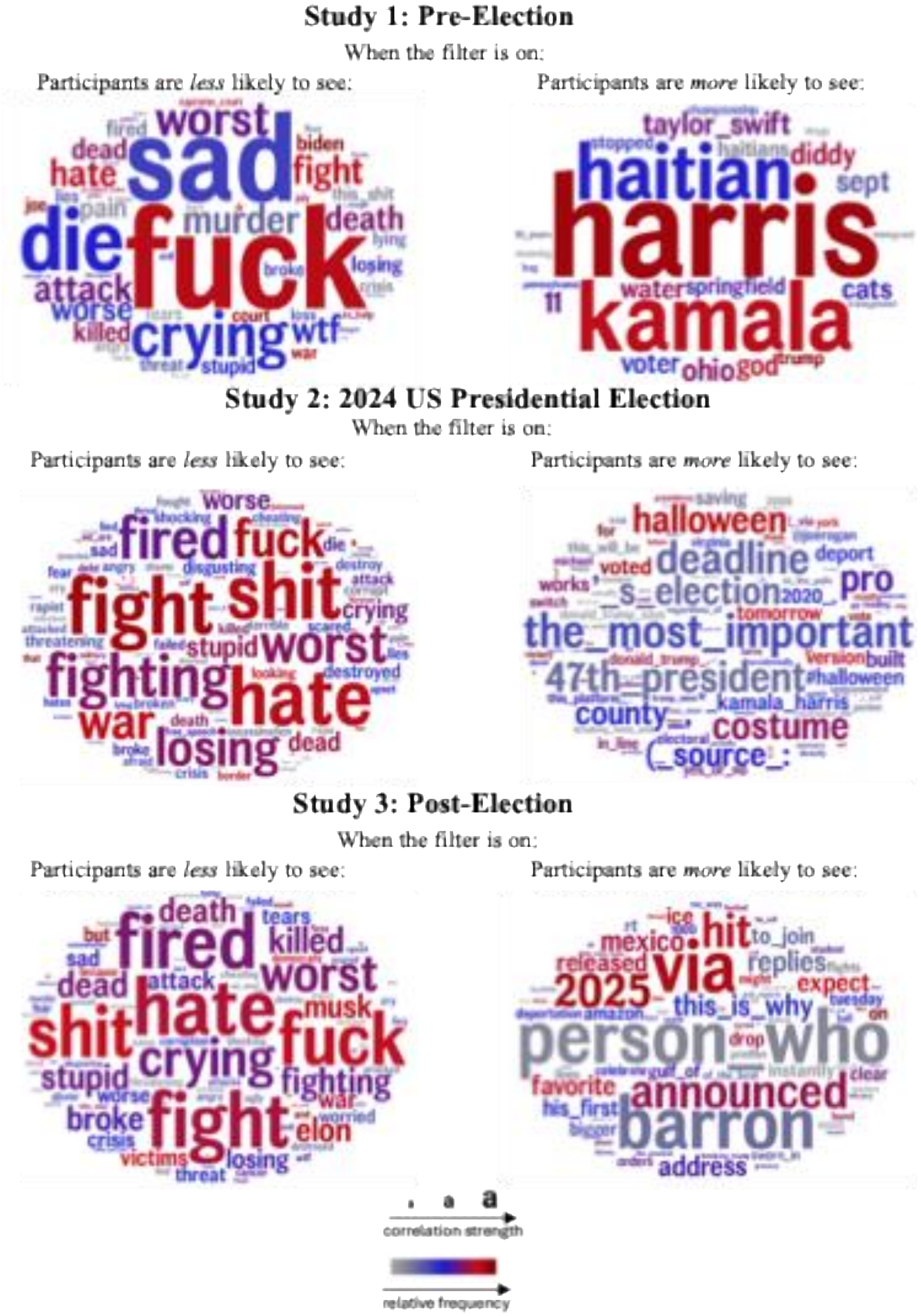

***Notes.*** *Font size indicates the strength of the association with the filter condition; color intensity reflects word frequency.*

## Statistical information

Hypotheses concerning well-being and mental health outcomes were preregistered, while analyses of engagement and content-level outcomes were exploratory. Both sets of analyses were evaluated using two-tailed inference, applying the same conservative standard across confirmatory and exploratory tests. Full model specifications are provided in SI Appendix, Section 2.1, and a CONSORT-style flow chart documenting screening, randomization, and retention for all three studies is provided in SI Appendix, Section S5.7 Figure S17. Data were analyzed in RStudio (R version 4.3.2). For all linear mixed modeling analyses, we used the lme4 package (version 1.1.3 38) and the lmerTest package (version 3.1.3 39). See SI Appendix, Section 2.2.11 for tests of assumptions for statistical tests (SI Appendix S5.6 Figures S13 - S16).

## Data Availability

All data and materials used in the analysis are available at https://osf.io/cxv48/.

## Code Availability

All code used in the analysis is available at https://osf.io/cxv48/.

## Authors Contributions

Conceptualization: BK, JT (Lead); JPS, CW, TP (Supp); Data curation: CW (Lead); TP (Supp); Formal analysis: JPS (Lead); CW (Supp); Funding acquisition: BK, JT (Lead); Investigation: CW (Lead); TP (Supp); BK, JT (Supp); Methodology: BK, JT (Equal); JPS, CW, TP (Supp); Project administration: CW (Lead); TP, JT (Supp); Resources: BK, JT (Equal); CW, TP (Supp); Software: TP (Lead); CW (Supp); Supervision: JT (Lead); BK (Supp); Validation: JPS, CW (Equal).

## Acknowledgements

We thank Annabelle Wang, Michael Fung, and Angela Yang for their research assistance; Kristina Gligorić, Chenyan Jia, Alexander Pentland, Will Shultz, and Amit Goldenberg for feedback on this manuscript; and Hazel Markus and the Culture Co-Laboratory and Michael Bernstein and the Social Media AI Seminar for feedback on the project. We also acknowledge the use of Large Language Models (i.e., ChatGPT-4o and ChatGPT-5 by OpenAI) to assist in refining language and code.

## Ethics declarations

The authors have no conflicts of interest to declare.

### Funding Information

National Science Foundation (NSF: 2214203)

Stanford Institute for Human-Centered Artificial Intelligence, Hoffmann–Yee Research Grant

Stanford Institute for Human-Centered Artificial Intelligence, Seed Grants

Stanford Ethics, Society, and Technology Seed Grant

# Supplementary Information for

# **Reducing Negative Sentiment on Social Media Increases Well-being**

Jonas P. Schöne, Christy Wang, Tiziano Piccardi, Brian Knutson, Jeanne Tsai

Corresponding authors: jschoene@stanford.edu, jeanne.tsai@stanford.edu, knutson@stanford.edu

**The PDF file includes:**

Materials and Methods
Supplementary Text
Figures. S1 to S17
Table S1 to S48
References

## Data availability

The data and analysis for Studies 1–3 are available at https://osf.io/cxv48/.

## Code availability

The code for the analysis of Studies 1–3 is available at https://osf.io/cxv48/.

# Table of Contents Supplementary Information

# S0 Materials and Methods

## S0.1 Ethics Information

The studies were approved by the Institutional Review Board at Stanford University (Protocol ID: IRB- 56438). All participants provided informed consent and were paid for their participation ($61 total, $1 for pre-screening survey, $60 for main study). Participants were randomly assigned to condition and were blind to the study design. We did not use deception. Because the study was conducted online, there was no in-person interaction between the experimenter and participants. Participants were debriefed at the end of the study.

## S0.2 Sample Size Estimation

As Study 1 was the first study to utilize the filter to manipulate HAN exposure and to examine its effects on well-being and mental health, we did not conduct a power analysis to determine the sample size, nor did we pre-register our hypotheses and analyses.

For Study 2, the target sample size was determined through a power analysis based on the observed filter effect on life satisfaction in Study 1 ($b = 0.058$, $SE = 0.020$, $t = 2.84$). Using this effect size as the reference, we estimated through simulation (1000 iterations per sample size) that a sample of 145 participants would provide approximately 90% power to detect the filter's effect on life satisfaction, our preregistered primary outcome. We aimed for 90% rather than the conventional 80% threshold to build in a buffer against higher-than-expected attrition, which was a concrete concern given the logistical challenges of running a field experiment during an election. Based on the attrition rate observed in Study 1, we expected approximately 8 participants per week to drop out over the four-week study (see SI Appendix, Section 4.6, for exact attrition rates across all studies). To reach an analytic sample of 145 after expected attrition, we therefore recruited a preregistered target of approximately 180 participants at study onset.

Recruitment during the election period was logistically challenging: participants had to be available across the four-week protocol, meet eligibility criteria, and be willing and able to install a browser extension, which sometimes required manual support and real-time troubleshooting. The final analytic sample of $N = 92$ fell below the target of 145 and yielded approximately 67 – 70% power to detect the Study 1 effect size, slightly below the conventional 80% threshold. Notwithstanding this reduced power, Study 2 produced the strongest results across the three studies, consistent with the election period amplifying the filter's effects beyond what Study 1 suggested.

For Study 3, sample size was based on the effect of HAN content exposure predicting life satisfaction in Study 1 ($b = -0.0021$, $t(212) = -1.69$, $p = .09$, 95% CI = $[-0.0045, 0.0003]$) because Study 3 also occurred outside of the election. Although this effect did not exceed conventional levels of statistical significance, the direction and magnitude suggested a potentially meaningful relationship. Because our design manipulated exposure directly, we aimed to identify the sample size at which this effect of exposure on well-being and mental health would become reliably detectable. Using the effect size in Study 1 as the basis for a power analysis, we determined that a sample of approximately 200 participants would be required to achieve adequate statistical power.

## S0.3 Participants

For all three studies, participants were eligible to participate if they: (1) were 18 years old or older, (2) identified as either a Democrat or Republican in the prescreening survey[1], (3) used X.com at least once per week on Google Chrome or Microsoft Edge browsers, and (4) provided consent to share their social media activity data. Participants received $1 after completing the pre-screen survey and $60 after completing the main study.

For Study 1 (before the election), we recruited participants from the United States through the participant-provider platform CloudResearch in four staggered waves of 19 to 53 participants each, occurring from June 3 to July 8, 2024, and then from September 2 to October 6, 2024, during the months leading up to the 2024 U.S. presidential election. Of the 727 individuals assessed for eligibility (see Section 5.7, Figure S17 for participant dropout flowchart), 558 completed the screening survey, 154 completed the pre-survey and installed the browser extension, and these 154 were randomized into one of two treatment groups (Filter-t1: n = 119; Filter-t2: n = 35). A further 57 participants (37.0%) attrited before contributing analyzable data per the preregistered inclusion criteria (logged into Twitter/X across the study period and completed the required number of daily surveys; see Section 4 for differential attrition analyses), yielding a final analytic sample of 97 U.S.-based adults (35 female, 61 male, 1 unspecified; age: M = 34.56, SD = 10.57, range = 18–67; 61.9% Democrats, 38.1% Republicans; see SI Appendix, Section 0.3 for details). Study 1 did not include a control group; participants were assigned to treatment group 1 (N = 74, 76.3%, who received the HAN filter during week 2) or treatment group 2 (N = 23, 23.7%, who received the HAN filter during week 3). Inference therefore relies on within-person contrasts, comparing each participant’s filter-on week to their filter-off weeks. This imbalance does not compromise inference because the step-wedge design yielded within-person contrasts, and each group contributed sufficient filter-off periods for estimation.

[1] Although the pre-screener required participants to identify as either Democrat or Republican, some participants indicated “Independent” affiliation on the baseline survey; these participants were retained and analyzed alongside the others.

For Study 2 (during the election), we recruited participants from the United States through the participant-provider platform CloudResearch during the month surrounding the 2024 U.S. presidential election, with data collection running from October 21 to November 24, 2024 (the election occurred on November 5, week 2 or 3 of the study). Based on our power analysis, the preregistered sample size was 145, but we recruited additional participants to account for dropout over the four-week protocol (see Section 0.2). Of the 756 individuals assessed for eligibility, 617 completed the screening survey, 153 completed the pre-survey and installed the browser extension, and these 153 were randomized into one of three conditions (Filter-$t_1$: $N = 46$; Filter-$t_2$: $N = 51$; Control: $N = 56$). A further 61 participants (39.9%) attrited before contributing analyzable data per the preregistered inclusion criteria (see Section S4 for differential attrition analyses), yielding a final analytic sample of 92 U.S.-based adults (37 females, 54 males, 1 other; age: $M =$

34.84, $SD$ = 11.80, range = 19-74; 70% Democrats, 30% Republicans) successfully completed the four weeks of data collection. None were excluded.

For Study 3 (after the election), we recruited participants from the United States through two participant-provider platforms, CloudResearch and Bovitz, in eight staggered waves of 15 to 94 participants each, between January 5 and March 30, 2025. The wave structure distributed data collection across a broader timeframe and minimized the influence of any single event. To meet the sample size determined by our power analysis (N = 200) and to account for potential attrition, we intentionally exceeded the initial recruitment target. Of the 3,642 individuals assessed for eligibility across the two platforms (CloudResearch: n = 1,462; Bovitz: n = 2,180), 3,186 completed the prescreening survey, 573 completed the pre-survey, and 474 also installed the browser extension. These 474 participants were randomized into one of three conditions (Filter-t~1~: n = 144; Filter-t~2~: n = 172; Control: n = 158). A further 223 participants (47.0%) attrited before contributing analyzable data per the preregistered inclusion criteria (see Section S4 for differential attrition analyses, Figure S17), and 34 additional participants were excluded because their geolocation data indicated they were outside the United States, and the platform providers flagged them as potentially fraudulent. This yielded a final analytic sample of 217 U.S.-based adults (78 female, 137 male, 2 other; age: M = 36.42, SD = 11.46, range = 18–71; 52.5% Democrats, 46.1% Republicans, 1.4% Independents; see Table S1 for detailed breakdown). The filter's effect on life satisfaction was nearly identical across the two recruitment platforms, so we collapsed the CloudResearch and Bovitz samples in the primary analyses and in the participant flow chart (Figure S17).

Attrition analyses (Section 4) showed no systematic differences between completers and dropouts in Studies 2 and 3. In Study 1, however, dropouts reported higher baseline life satisfaction and were more likely to politically identify as Republican. To address the concern that the effect of the filter on well-being and mental health was due to differential attrition in Study 1, we first included baseline life satisfaction and political affiliation as covariates and compared those models to versions without these covariates. Results did not change (Section 2.2.1). We then tested moderation by each variable and found no evidence that baseline life satisfaction or political affiliation moderated the treatment effects (Section 2.2.2).

## S0.4 Procedure

Eligible participants completed the baseline survey by Sunday night before the start of the month-long study. The baseline survey assessed demographics, personality (TIPI; Gosling et al., 2003), and baseline levels of life satisfaction (SWLS; Diener et al., 1985), affective experience (AVI, Tsai et al., 2006), anxiety symptoms (SAS, Zung, 1971), and depressive symptoms (CES-D; (Radloff, 1977). At the end of the survey, participants were instructed to download the browser extension. Upon installation, participants were randomly assigned to one of three conditions (i.e., treatment group 1, treatment group 2, or the control group) through a randomizer embedded in the extension in Studies 2 and 3, and to one of two conditions (i.e., treatment group 1, treatment group 2) in Study 1.

Participants were encouraged to use the social media site as usual. Starting the next day (i.e., Monday), participants received a daily reminder email at 7 PM (local time), prompting them to open their social media browser, scroll through their feed, and complete the daily survey. Additionally, a yellow banner appeared on their social media browser, displaying the same instructions to encourage participants to scroll through their feed. The yellow banner would flip and display the survey link once participants activated the survey and scrolled through 100 consecutive posts during that session. The daily survey assessed their life satisfaction, anxiety symptoms, depressive symptoms, affective experience, and phone use (except for the first 57 participants in Study 1, for whom phone use was assessed only on a weekly basis). Participants followed this procedure every day for four weeks. For Studies 2-3, on Sundays, we also collected exploratory measures that were not analyzed in this project (Section 0.5). In the weekly surveys in Study 3, we added an assessment of political engagement via a hypothetical donation task every week (Bonica, 2019), and in the final survey of Study 3, we included a news knowledge quiz that covered events during the entire month.

For participants assigned to the treatment groups, the extension filtered out HAN content from their feeds during week 2 for treatment group 1 and during week 3 for treatment group 2. The HAN filter itself used the same algorithm for both treatment groups. This staggered design helped to account for cohort effects, effects of study timing, and events that happened during specific weeks. Participants in the control group in Studies 2 and 3 received their feed content throughout the entire four weeks with no filtering. Upon completing all four weeks of the study, participants received a debriefing in their final weekly survey and were instructed to uninstall the extension. Compensation was provided weekly: $12 for each of the first three weeks and $24 for the final week.

In Study 1, filtering did not coincide with any single major event, and the wave design ensured that events were balanced across filter on and filter off weeks. In Study 2, the primary difference between the two treatment conditions was when the content filtering occurred relative to the election period. For treatment group 1, filtering of HAN content aligned with the week of the election, while for treatment group 2, filtering took place in the week following the announcement of the election results. In Section 2.2.5, we show that week had no significant effect on the results. As with Study 1, Study 3 did not coincide with any single major event, and the wave design ensured that events were balanced across filter on and filter off weeks.

## S0.5 Questionnaire Items

### S0.5.1 Study 1 Questionnaires

#### *Baseline Survey*

**Actual and Ideal Affect.** To assess their general actual and ideal affect, participants completed the Affect Valuation Index (AVI; Tsai et al., 2006). Specifically, they rated how much they actually feel and how much they would ideally like to feel 39 states (enthusiastic, dull, excited, sleepy, strong, sluggish, euphoric, idle, aroused, rested, astonished, quiet, surprised, still, passive, inactive, fearful, calm, hostile, peaceful, nervous, relaxed, elated, lonely, content, sad, happy, unhappy, satisfied, serene, energetic, ashamed, disgusted, stressed, guilty, contemptuous, fatigued, angry, and no emotion) over the course of a typical week on a scale from 1 (Never) to 5 (All the time).

We calculated affective experience by taking the average of all actual positive items ("enthusiastic", "excited", "calm", "peaceful", "relaxed", "elated", "content", "happy", "satisfied", Cronbach’s alpha = 0.93), subtracting the average of all actual negative items ("dull", "sleepy", "sluggish", "fearful", "hostile", "nervous", "lonely", "sad", "unhappy"; Cronbach’s alpha = 0.91, see all Cronbach’s alphas for each study and averages across all studies, Table S9, Table S14).

**Personality Traits.** To assess their personality traits, participants completed the Ten Item Personality Inventory (TIPI; Gosling et al., 2003), which measures each of the five personality dimensions using two items, one of which is reverse-coded. They rated the extent to which 10 pairs of traits apply to them on a scale of 1 (Disagree strongly) to 7 (Agree strongly).

Extraversion was the average of “extraverted, enthusiastic” and the reverse-scored “reserved, quiet” (Pearson’s $r = .48$, Spearman’s $\rho = .65$; see Table S11 for correlations for each study and averages across studies). Agreeableness was the average of the “sympathetic, warm” and reverse-scored “critical, quarrelsome" (Pearson’s $r = .28$, Spearman’s $\rho = .44$). Conscientiousness was the average of “dependable, self-disciplined” and the reserve-scored “disorganized, careless” (Pearson’s $r = .63$, Spearman’s $\rho = .77$). Emotional stability was the average of “Calm, emotionally stable” and reverse-scored “Anxious, easily upset” (Pearson’s $r = .72$, Spearman’s $\rho = .84$). Lastly, Openness to Experience was the average of “open to new experiences, complex” and the reserve-scored “conventional, uncreative” (Pearson’s $r = .40$, Spearman’s $\rho = .57$).

**Life Satisfaction.** To assess life satisfaction, participants completed the five-item Satisfaction with Life Scale (Diener et al., 1985). They rated the following items: “In most ways my life is close to my ideal”, “I am satisfied with my life,” “The conditions of my life are excellent,” “So far I have gotten the important things I want in life,” “If I could live my life over, I would change almost nothing” on a 7-point Likert scale, ranging from 1(Strongly disagree) to 7 (Strongly agree), with higher average scores reflecting greater life satisfaction (Cronbach’s alpha = 0.94).

**Depressive symptoms.** Depressive symptoms was measured using the 20-item Center for Epidemiologic Studies Depression Scale (CES-D; Radloff, 1977). Participants rated items such as “I felt depressed” and “I had trouble keeping my mind on what I was doing” on a 4-point frequency scale, ranging from 0 (Rarely or none of the time) to 3 (Most or all of the time), with higher average scores indicating greater depressive symptoms (Cronbach’s alpha = 0.94).

**Anxiety symptoms.** Anxiety symptoms were measured using the 20-item Zung Self-Rating Anxiety Scale (SAS; Zung, 1971). Participants rated the frequency of symptoms such as “I feel afraid for no reason at all” and “My arms and legs shake and tremble” on a 4-point scale, from 1 (A little of the time) to 4 (Most of the time), with higher average scores indicating greater anxiety symptoms (Cronbach’s alpha = 0.58).

**Demographics.** Participants reported their age, gender, educational level, political affiliation, and socioeconomic status. Due to an oversight, we did not include a measure of ethnicity in Study 1.

### *Daily Survey*

**Actual and Ideal Affect.** To assess their daily actual and ideal affect, participants completed the shortened AVI scale (Tsai, Knutson, & Fung, 2006). Specifically, they rated how much they actually feel and how much they would ideally like to feel 12 emotions (positive emotions: enthusiastic, satisfied, calm, excited, happy, relaxed; negative emotions: angry, lonely, sad, scared, nervous, sleepy) over the course of the day on a scale from 1 (Never) to 5 (All the time). **Affective experience** was calculated by taking the average of all actual positive items (“excited”, “enthusiastic”, “relaxed”, “calm”, “satisfied”, “happy”) (Cronbach’s alpha = 0.92), subtracting the average of all actual negative items (“scared”, “nervous”, “sleepy”, “angry”, “sad”, “lonely”) (Cronbach’s alpha = 0.83).

**Life Satisfaction.** To assess their life satisfaction, participants completed a shortened version of the Satisfaction with Life Scale (SWLS; Diener et al., 1985). They rated the extent to which they agree with three statements regarding their life satisfaction that day: “In most ways, my life is close to ideal,” “The conditions of my life are excellent,” and “I am satisfied with my life” on a scale of 1 (Strongly disagree) to 7 (Strongly agree). We calculated their life satisfaction by averaging the three item ratings (Cronbach’s alpha = 0.96).

**Depressive symptoms.** Participants completed a shortened version of the Center for Epidemiologic Studies Depression Scale (CES-D; Radloff, 1977), rating how often they experienced four symptoms: being bothered by things that usually don’t bother them, having trouble keeping their mind on tasks, feeling depressed, and perceiving everything they did as an effort for the day. Participants indicated their frequency on a scale of 0 (Rarely or none of the time) to 3 (Most or all of the time). We calculated their depressive symptoms level by averaging the four item ratings (Cronbach’s alpha = 0.85).

**Anxiety symptoms.** Participants completed a shortened version of the Zung Self-Rating Anxiety Scale (SAS; Zung, 1971). They rated how often they experienced three symptoms: feeling more nervous and anxious than usual, feeling afraid for no reason at all, and getting upset easily or feeling panicky for the day. Participants indicated their frequency on a scale of 1 (A little of the time) to 4 (Most of the time). We calculated their anxiety symptoms level by averaging the three-item ratings (Cronbach’s alpha = 0.86).

**Phone Use**. For the first 57 participants of Study 1, phone use was assessed during the last weekly evaluation, using the following prompt: “Did you check Twitter/X on your phone this week? (Your answer will not affect your compensation, so please be honest).” For the remaining participants in Study 1 and all subsequent studies, phone usage was assessed daily with the following prompt: How often did you check Twitter/X on your phone today? Participants used a 5-point scale from 1 (1 time) to 5 (5 times and above).

### S0.5.2 Study 2 Questionnaires

All Study 2 surveys, including the Baseline, Weekly, and Daily Surveys, were identical to those from Study 1, with the following additions:

### ***Baseline Survey***

**Demographics.** We added a measure of ethnicity in which participants were asked to indicate which ethnic group they identified with.

### ***Weekly Survey***

**Injunctive Emotion Norms** (Beliefs about what emotions others approve on social media). Participants indicated the extent to which they thought their Twitter/X followers would approve of them posting something that expresses anger, sadness, fear, disgust, joy, calm, pride, excitement, using 1–100 scale (higher = greater approval). We created a positive (joy, calm, pride, excitement) and a negative (anger, sadness, fear, disgust) aggregate. These results were originally registered as one of the primary hypotheses in the pre-registrations but are only presented in Section 3 and not in the main manuscript.

**Susceptibility to misinformation.** To assess participants’ susceptibility to misinformation, they completed a headline evaluation task. Each week, they viewed 10 headlines that were a mix of true and false items selected/constructed following Pennycook and colleagues’ procedures for news-veracity stimuli (Pennycook et a., 2021). Participants rated perceived accuracy, familiarity, and relevance to their life on 5-point scales ranging from 1 (Not at all) to 5 (Extremely) as well as three yes/no items for each headline indicating whether they liked the headline, wanted to learn more about it, and would share it. We did not focus on this measure in the present manuscript.

**News Consumption.** To assess their news consumption, participants reported how often they consumed news from TV news programs, newspapers, social media, news websites, word of mouth, and other sources on a 5-point scale, from 1 (Not at all) to 5 (All the time). We did not focus on this measure in the present manuscript.

**Political Polarization.** To assess attitudes toward political in- and out-groups, participants rated their willingness to talk with a person from the opposite party, from 1 (Not at all) to 5 (Extremely) and how extreme they perceived the opposite party, from 1 (Not at all extreme) to 5 (Strongly extreme). Participants also completed feeling thermometers toward the same and opposite party (1–100 sliders; higher = warmer/more favorable) and rated their empathy toward the same and opposite party, from 1 (Not at all) to 5 (A great deal). We did not focus on these data in the present manuscript.

### *Daily Survey*

**Descriptive Emotion Norms (Perceptions of Emotions on Feeds).** We created a three-item scale to assess how frequently participants perceived certain emotions in their feed. Participants rated the extent to which their social media feed expressed negative, neutral, and positive emotions that day using a 100-point slider, ranging from 0 (not at all) to 100 (in all content). Although we did not focus on this measure in the main manuscript, we did preregister hypotheses related to this measure, so these results are reported in Section 3.

**Phone Use**. Phone usage was assessed with the following prompt: “Did you check Twitter/X on your phone today? (Your answer will not affect your compensation, so please be honest).”

**Phone Frequency.** How often did you check Twitter/X on your phone today? Participants used a 5-point scale from 1 (1 time) to 5 (5 times and above).

## S0.5.3 Study 3 Questionnaires

All surveys, including the Baseline, Weekly, and Daily Surveys, were identical to those in Study 2, with the following exceptions and additions:

### *Weekly Survey*

**Injunctive Emotion Norms (Participants’ desired emotion on social media) .** To reduce participant burden, and because this was not the main focus of Study 3, we dropped this measure from Study 3.

**Political engagement**. Participants indicated how much they would be willing to donate to a political party or candidate they personally support. They were asked to imagine receiving $20 and to use a slider ranging from 0 to $20 to report their donation amount.

**News Knowledge.** On the final Sunday of Study 3 only, participants completed a news knowledge quiz based on the New York Times Weekly News Quiz. The quiz consisted of 20 true or false questions, with five questions covering each of the four weeks of their participation.

### *Daily Survey*

**Descriptive Emotion Norms (Perceptions of Emotions on Feeds).** To reduce participant burden, and because this was not the main focus of Study 3, we dropped this measure from Study 3.

## S0.6 Data Collection Tool and Example Categorizations

During the study, participants installed a browser extension that modified their feed on the social media platform X.com. The extension, available on the Chrome Web Store, worked with the web version of the social media site and was compatible with both Google Chrome and Microsoft Edge browsers. It became active only after participants gave their consent, and it operated exclusively on the social media site’s main feeds (i.e., the algorithmic feed and the chronological "Following" feed).

Once active, the extension sent each post in the feed to our research server before it appeared on the screen. The text of each post was analyzed using SentiStrength (Thelwall et al., 2012), a lexical sentiment analysis tool that independently estimates the intensity of positive and negative affect in a given text on a 5-point scale. Posts therefore received both a positive and a negative score. Based on their positivity scores, posts were classified as either High Arousal Positive (HAP; positivity score $\geq 3$) or Low Arousal Positive (LAP; positivity score $= 2$). Based on their negativity scores, posts were classified as either High Arousal Negative (HAN; negativity score $\leq -3$) or Low Arousal Negative (LAN; negativity score $= -2$). Posts with both a positivity score of 1 and a negativity score of $-1$ were classified as Neutral, indicating the absence of detectable positive or negative sentiment. Because positivity and negativity were scored independently, a single post could meet criteria for both a positive and a negative category. For example, a post with high positivity and high negativity scores could be classified simultaneously as HAP and HAN. Consequently, affective category percentages are not mutually exclusive and may sum to more than 100% in aggregate summaries (e.g., Table S47). Importantly, posts were filtered out if their negativity score was high enough to meet the HAN criterion (see Figure S2), regardless of their positivity score. SentiStrength shows moderate performance for affect detection in short social web texts: in its unsupervised (lexicon-based; no dataset-specific training) mode, it achieved 59.2% accuracy for positive and 66.1% accuracy for negative sentiment, and its scores correlated with human ratings (*r*s = .541 and .499, respectively) (Thelwall et al., 2012). Posts categorized as HAN were flagged and removed from the feed for participants assigned to the treatment groups (see Figure S3 for the proportion of content removed and content that replaced the removed material). This filtering process introduced only one additional network call to our server, and it occurred in real time with minimal delay, making it invisible to users.

The extension also recorded user behavior on the page, including which posts they saw and for how long they viewed them. This allowed us to track which content participants were exposed to during the experiment as well as how much they engaged with the platform and its content.

# S1 Supplementary Text: Language Analysis of Filtered and Unfiltered Content

## S1.1 Exploratory Content Analysis

Although the filter was designed to target HAN content specifically, it may have also removed specific topics, word categories, or linguistic styles that tend to co-occur with high-arousal negativity. We were particularly interested in whether the filter might have suppressed linguistic content related to politics as a byproduct. We therefore conducted an exploratory natural language processing analysis on the content participants encountered on filter-on days versus filter-off days.

Following the differential language analysis framework (Eichstaedt et al., 2015; Schwartz et al., 2017), we predicted filter status (on vs. off) from the words and phrases present in participants' feeds on a given day, using the open-source Python-based Differential Language Analysis Toolkit (dlatk.wwbp.org, Schwartz et al., 2017). Age, gender, personality, and political affiliation were included as covariates to account for participants’ demographic characteristics.

**Text extraction and preprocessing**. We aggregated all posts that a participant viewed on a given day into a single text document, yielding one document per participant-day. We then extracted the relative frequency of single words (unigrams) and two- to three-word phrases (bigrams and trigrams) from each document. To ensure sufficient text for reliable estimates, we restricted the sample to participant-days that contained at least 500 words of feed content, a threshold established in prior work (Kern et al., 2016). This restriction produced 2,569 daily documents in Study 1 (before the election; $M$ = 3,111.49 words per document, $SD$ = 3,381.05), 1,909 in Study 2 (during the election; $M$ = 2,879.43, $SD$ = 2,038.10), and 5,054 in Study 3 (after the election; $M$ = 2,275.30, $SD$ = 2,977.89).

The analysis revealed how the filter affected the content that users were exposed to. First, the filter successfully removed terms that are directly HAN-related, including anger, anxiety, and swearing words. Second, the filter also removed words and topics that are typically discussed using HAN framing, such as high-profile scandals (e.g., the P. Diddy scandal) and topics related to death and violent events. Third, consistent with our design intent, the filter did not suppress general political content, as political topics still surfaced in the topic model analysis. This suggests that while news was still shown, on filter-on days, participants encountered less clickbait-style news phrased with HAN terms, more positive-emotion terms, and more content related to leisure and everyday life. Together, these results indicate that the filter reduced HAN-framed engagement bait while preserving broader political discourse.

### S1.1.1 LIWC Categories.

To analyze the linguistic content that participants were exposed to and that was filtered out, we first used the Linguistic Inquiry and Word Count (LIWC) 2022 tool (Boyd et al., 2022; Pennebaker et al., 2015) to categorize words into 73 predefined dictionaries. This approach allowed us to assess the relative frequency of specific word categories (e.g., positive emotion, negative emotion), by determining what fraction of a user’s words fell into each category. To determine whether a language LIWC category was associated with the filter being on vs. off, we individually tested the language LIWC category in an in-sample linear regression model controlling for gender, age and political affiliation. We report its standardized regression coefficient ($\beta$) with the associated significance, corrected for multiple comparisons using Benjamin-Hochberg correction, given the exploratory nature of these analyses. The results are in Section 1.1.1, Tables S19–S21

Across all three studies, the LIWC analysis showed a highly consistent pattern (Section 1.1.1, Tables S19–S21). The LIWC categories that were the most strongly negatively correlated with the filter being on (i.e., present in filter-off feeds and reduced in filter-on feeds) were negative emotion words ($r = -0.40$, $-0.52$, and $-0.38$ in Studies 1, 2, and 3), anger words ($r = -0.33$, $-0.48$, and $-0.33$), and anxiety words ($r = -0.29$, $-0.34$, and $-0.22$). The filter additionally reduced sadness, death references, swear words, risk terms, sexual references, and general emotional-affect words. In contrast, the LIWC categories that were most positively correlated with the filter being on (i.e., reduced in filter-off feeds but present in filter-on feeds) were positive emotions, leisure activities, reward references, and everyday-life terms (time references, spatial and relative terms, second person, internet speak).

The magnitudes of these associations were larger in Study 2 (conducted during the 2024 U.S. presidential election, when HAN filters effect was also strongest) than in Studies 1 and 3 (e.g., negative emotion words: $r = -0.52$ in Study 2 vs. $-0.40$ and $-0.38$ in Studies 1 and 3, respectively; anger words: $r = -0.48$ in Study 2 vs. $-0.33$ and $-0.33$ in Studies 1 and 3, respectively). Notably, no political-language category (e.g., political terms, moral language, power terms) appeared among the ten categories most strongly associated with the filter being on in any study, indicating that the filter reduced negative-affect words more than politics-related words per se.

### S1.1.2 Topic Modelling.

To explore the broader thematic structure of the conversations, we applied Latent Dirichlet Allocation (LDA) topic modeling using the MALLET package (McCallum, 2002). Similar to factor analysis, LDA groups words into clusters based on their semantic contexts, resulting in 50 distinct topics that represent semantically coherent themes. This method enabled us to quantify the relative frequency of each topic in users’ conversations, providing a detailed distribution of language use across various topics. Here, we also correlated the topic frequencies with the condition dummy codes to identify the topics most associated with the filter being on or off on a given day. Given the exploratory nature of our language analyses, we applied the Benjamini-Hochberg procedure (1995) to adjust the customary $p = .05$ significance threshold for multiple comparisons across the number of language features explored. The results are in Section 1.1.2, Figures S7–S9.

Across all three studies, the LDA topic analysis showed that the topics most associated with the filter being off (i.e., that the filter successfully removed from participants' feeds) were topics discussing acute political conflict or scandal in emotionally charged framing, while the topics most associated with the filter being on (i.e., that participants viewed more during filter-on days) were topics discussing similar or related events in more neutral, informational, or everyday framing.

In Study 1 (before the election), when the filter was on (compared to filter-off), participants were less likely to view topics related to the Trump-Harris debate ($\beta = -.14$), the P. Diddy sex-trafficking scandal ($\beta = -.14$), and the Springfield/Haitian-immigrants controversy amplified by Laura Loomer ($\beta = -.13$), while participants were more likely to view everyday topics related to WWII/D-Day commemoration ($\beta = +.13$), streamer disputes ($\beta = +.12$), and general news headlines ($\beta = +.11$). In Study 2 (during the election), when the filter was on (compared to filter-off), participants were less likely to view topics related to Joe Rogan and Beyoncé endorsement conflicts ($\beta = -.06$), Project 2025 discourse ($\beta = -.06$), and the Hitler/Epstein-adjacent controversy ($\beta = -.05$), while participants were more likely to view topics related to Halloween and Puerto Rican cultural discourse around the "garbage island" comment made by comedian Tony Hinchcliffe ($\beta = +.14$), pro-Kamala get-out-the-vote content ($\beta = +.14$), and election-day updates about voting lines ($\beta = +.12$). In Study 3 (after the election), when the filter was on (compared to filter-off), participants were more likely to view topics related to Israel-Gaza ($\beta = -.08$), the U.S. Department of Education's dismantling ($\beta = -.07$), and personal-distress ($\beta = -.05$), while participants were less likely to view topics related to Russia-Ukraine and Zelensky’s visit to the Oval Office ($\beta = +.07$), Canada tariff developments ($\beta = +.05$), and sports/WWE (World Wrestling Entertainment) ($\beta = +.05$).

Taken together, these topic-level results confirm the results of the LIWC analysis: the filter did not suppress political content as a whole but instead removed HAN-charged political content and replaced it with more informational and neutral political content.

### S1.1.3 Words and Phrases Extraction.

As a fully data-driven, open-vocabulary complement to the previously mentioned methods, we analyzed which words and phrases were most associated with the filter being on vs. off. We selected words that appeared in at least 5% of the sample and extracted two-to-three-word phrases that were more likely to co-occur than by chance, as determined by the Pointwise Mutual Information (PMI) criterion. Following guidelines from prior research, we set a PMI threshold of 3 or higher to retain phrases (Kern et al., 2016). We then correlated each word and phrase with a dummy-coded variable representing the filter’s status (on vs. off) using an in-sample linear regression model that controlled for gender, age, and political affiliation. The results report the standardized regression coefficients ($\beta$) along with their significance levels, which have been corrected for multiple comparisons using the Benjamini-Hochberg procedure given the exploratory nature of these analyses. The results are in the main manuscript Figure 4.

The word- and phrase-level analysis reproduced the pattern seen in the LIWC and topic analyses at an even finer grain level of analysis. Across all three studies, the words and phrases most strongly associated with filter-off days were profanity, aggression, and distress terms ("fuck," "shit," "hate," "fight," "worst," "die," "crying"), along with references to violence and loss ("murder," "attack," "killed," "dead," "death"). By contrast, the words and phrases most strongly associated with filter-on days were substantively varied but largely emotionally neutral, and again included political and news content presented in more informational way (Study 1: "Harris," "Kamala," "Haitian," "Springfield"; Study 2: election-day get-out-the-vote content, Halloween, and neutral political references such as "the most important" or "47th president"; Study 3: post-election news items such as "Barron," "Musk," and immigration-related news via "ICE" and "Mexico"). Again, across studies, the filter consistently removed profanity and aggression terms, and retained neutral political and news terms among the retained content, demonstrating yet again that the filter targeted HAN-framed language rather than political content per se.

## S1.2 Political Content Classification

### S1.2.1 Political Classifier

To identify political content and its ideological leaning, we used the *Political DEBATE (DeBERTa Algorithm for Textual Entailment)* model (mlburnham/Political_DEBATE_large_v1.0) developed by Burnham et al., 2024. This model is a zero-shot natural language inference (NLI) classifier fine-tuned from Microsoft’s DeBERTa-v2 architecture on the PolNLI dataset, which contains political and policy-related text from diverse sources including social media, news articles, congressional bills, and court case summaries. The model supports multiple classification tasks, including stance detection, topic classification, hate speech detection, and event extraction, and achieves high performance on the PolNLI test set for zero-shot inference (see Burnham et al., 2024).

Unlike traditional supervised classifiers that require labeled training data for each new task, NLI-based zero-shot models evaluate whether a given text (“premise”) supports or contradicts a user-supplied statement (“hypothesis”). For example, a text may be paired with the hypothesis *“This text is about politics”* or *“This text expresses a right-leaning opinion.”* The model computes the probability that each hypothesis is true given the text, allowing flexible classification without retraining. This approach has been shown to generalize well across unseen topics and linguistic domains.

We applied the Political DEBATE model using Hugging Face’s transformers library (pipeline: "zero-shot-classification"). For each post in our dataset, we evaluated whether it was political or non-political using the hypotheses:

- *“This text is political.”*
- *“This text is non-political.”*

Posts with a predicted probability greater than 0.5 for the political hypothesis were labeled as political. Among those, we conducted a second classification step to infer ideological leaning (left vs. right) using hypotheses:

- *“This text expresses a left-leaning political opinion.”*
- *“This text expresses a right-leaning political opinion.”*

We used the **large version** of the model (_large_v1.0) to maximize classification accuracy in zero-shot settings, following the authors’ recommendations. For each post, the predicted label (left or right) and its confidence score were stored.

**Aggregation and analytic steps.** Daily-level metrics were computed by aggregating predictions across all posts for each participant and day. Specifically:

- The **proportion of political content** was calculated as the percentage of posts labeled political out of all posts encountered that day.
- The **ideological composition** of political content was summarized as the **proportion of right-leaning posts among all partisan posts** (left + right) that day.

These proportions were then used as dependent variables in multilevel regression models, with filter status (on vs. off; filter off is reference point) as a predictor and participant random intercepts to account for repeated measures. Additional analyses tested for interactions with participants’ political affiliation to examine whether the filter’s effects differed by political affiliation. The results shown in Figure S4 indicate that the proportion of political content significantly changed in Study 1, with an increase in political content when filter was off ($b$ = -2.62, 95% CI [−3.61, −1.63], $t(2206)$ = -5.19, $p < .001$, $R^2 = .73$), but not in Studies 2 ($b = 0.66$, 95% CI [−0.89, 2.21], $t(1991) = 0.83$, $p = .404$, $R^2 = .72$), and 3 ($b = −0.83$, 95% CI [−1.87, 0.21], $t(4651) = −1.56$, $p = .118$, $R^2 = .70$). Analyses of left- and right-leaning content revealed that for each party, the filter slightly decreased the amount of same party-leaning content (for Republicans, right-leaning content; for Democrats, left-leaning content), suggesting that the filter was not politically biased (Figures S5–S6).

# S2 Supplementary Text: Model Description, Robustness Checks & Moderation

## S2.1 Model description

In the main manuscript, we tested the pre-registered hypothesized effect of the filter on well-being and mental health using a multilevel regression with HAN filter status (on vs. off) as a dummy-coded predictor (reference level: filter-off) and with each outcome (life satisfaction, affective experience, depressive symptoms, anxiety symptoms) as the dependent variable. Although the design included three conditions (Filter-$t_1$, Filter-$t_2$, and Control), we modeled only filter status (on vs. off) because this variable captures the key variation of interest: whether the filter was on during a given day. Both treatment groups contributed observations to the filter-on and filter-off conditions, with the filter-on variable effectively averaging across both filter groups. This modeling choice allowed us to pool information and increase statistical power while retaining the within-person contrasts in the treatment groups and the between-person contrast with the control group. Because participants in both treatment groups experienced both filter-on and filter-off periods while those in the control group only experienced filter-off days, the model contains more total observations in the filter-off condition. Formally, for each outcome $Y$ and each daily observation $t$ nested within participant $i$, the primary model was specified as:

$$Y_{it} = \beta_0 + \beta_1 \cdot \text{FilterOn}_{it} + \beta_2 \cdot X_i + u_{0i} + w_{0t} + \varepsilon_{it}$$

where $\text{FilterOn}_{it}$ is a binary indicator equal to 1 if the filter was on for participant $i$ on day $t$ and 0 otherwise; $X_i$ is a vector of person-level covariates including age, gender, political affiliation, the five Big Five personality dimensions, and the participant’s life satisfaction, affective experience, depressive and anxiety symptoms at baseline; $u_{0i} \sim N(0, \tau_{participant}^2)$ is a participant-level random intercept; $w_{0t} \sim N(0, \tau_{week}^2)$ is a week-level random intercept; and $\varepsilon_{it} \sim N(0, \sigma^2)$ is the residual. The coefficient of primary interest is $\beta_1$, the average within-person change in the outcome associated with the filter being on vs. off, adjusting for person-level covariates and the nested random effects. In R syntax (lme4 / lmerTest), the model was fit as:

```
lmer(Y ~ FilterOn
          + Age + Gender + Political Affiliation + BigFive
          + BaselineLifeSatisfaction + BaselineAffectiveExperience
          + BaselineDepressive Symptoms + BaselineAnxiety Symptoms
   + (1 | Participant) + (1 | Week), data = daily_data)
```

All *p*-values are based on two-sided tests using Satterthwaite-approximated degrees of freedom, the default in *lmerTest*.

To verify that pooling “no-filter” (all observations for the control groups and observations during the weeks before participants in the treatment groups had the filter) and “post-filter” (observations during the weeks after participants in the treatment groups had the filter) observations within the filter-off reference category did not affect the estimated filter-on effect, we additionally estimated a three-level specification that separately models no-filter, filter-on, and post-filter periods. In that specification, the single FilterOnit indicator is replaced by two dummy-coded indicators, FilterOnit and PostFilterit, with the no filter periods as the reference category. Results from this three-level specification converge on the same substantive conclusions as the primary two-level model reported in the manuscript, particularly for life satisfaction, and show little evidence of algorithmic spillover into post-filter feeds; full results are reported in SI Appendix, Section 2.2.15.

## S2.2 Robustness Checks

### S2.2.1 Replication of Main Results without Covariates

We repeated the analysis reported in the main manuscript, but without covariates. Specifically, we conducted multiple regression analyses predicting life satisfaction, the most consistent finding across studies, using filter status (on vs. off) as a binary predictor (with filter-off as the reference). Unlike the main manuscript, we controlled only for baseline well-being and mental health, but not for age, gender, political affiliation or personality traits (Big Five), when accounting for individual differences.

We find that the filter continues to improve life satisfaction even without the control variables included in analyses, although the effect is descriptively weaker (see Table S22 for Study 1, Table S23 for Study 2, Table S24 for Study 3).

For completeness, we also repeated all primary analyses excluding both the baseline well-being measures and political affiliation, retaining only gender, age, and Big Five personality traits as covariates. The filter effect on life satisfaction remained statistically significant and in the predicted direction in every study and in the pooled model (Study 1: $b = 0.058$, $SE = 0.020$, $t(2244.6) = 2.83$, $p = .005$; Study 2: $b = 0.098$, $SE = 0.034$, $t(1866.7) = 2.84$, $p = .005$; Study 3: $b = 0.044$, $SE = 0.020$, $t(231.2) = 2.22$, $p = .027$; pooled: $b = 0.073$, $SE = 0.015$, $t(1792.6) = 4.93$, $p < .001$). This pattern indicates that the filter effects reported in the main text are not a product of covariate adjustment for pre-existing differences in baseline well-being or political composition between conditions. Because in Study 2 we also found effects on affective experience, symptoms of depression and anxiety, we repeated these analyses for all four outcomes. In the model with age, gender, and Big Five but without baseline well-being and political affiliation, the filter effects on all three additional outcomes were statistically significant (affective experience: $b = 0.146$, $SE = 0.062$, $t(2022.6) = 2.36$, $p = .018$; depressive symptoms: $b = -0.089$, $SE = 0.030$, $t(1865.7) = -2.91$, $p = .004$; anxiety symptoms: $b = -0.089$, $SE =$ 0.028, $t(2006.1) = -3.20$, $p = .001$). In the minimal model (baseline well-being only), results were also statistically significant and virtually identical (affective experience: $b = 0.139$, $SE = 0.062$, $t(2029.3) = 2.25$, $p = .025$; depressive symptoms: $b = -0.087$, $SE = 0.030$, $t(1881.8) = -2.86$, $p = .004$; anxiety symptoms: $b = -0.089$, $SE = 0.028$, $t(2021.9) = -3.20$, $p = .001$). Taken together, these results indicate that the Study 2 filter effects are not attributable to covariate adjustment.

### S2.2.2 Moderators of the Effect of the Filter on Life Satisfaction?

Here, we extend the main analysis by testing whether individual differences in age, gender, political affiliation, and personality traits moderate the effect of the filter. We conducted multiple regression analyses predicting life satisfaction, with filter status (on vs. off; filter-off as the reference) as the primary predictor. Baseline well-being and mental health, age, gender, political affiliation and personality traits (Big Five) were included as covariates. To test moderation, each potential moderator was entered as an interaction term with filter status. To increase statistical power, we pooled the samples from Studies 1 - 3. Except for age, extraversion, and conscientiousness, none of these factors moderated the effects.

**Political affiliation** showed no moderating effect: Democrats did not differ from Republicans ($b = 0.001$, 95% CI [-0.049, 0.051], $t(9747) = 0.041$, $p = .96$); Democrats did not differ from Independents ($b = –0.02$, 95% CI [-0.31, 0.26], $t(9747) = –0.16$, $p = .81$); and Republicans did not differ from Independents ($b = -0.03$, 95% CI [-0.32 – 0.27], $t(9747) = –0.17$, $p = .86$).

**Gender** did not moderate the effect: the interaction between filter status and female (vs. male) was not significant ($b = –0.04$, 95% CI [-0.01, 0.09], $t(9749) = 1.58$, $p = .14$), nor was the interaction between filter status and other gender identities (vs. male; $b = -0.01$, 95% CI [-0.25, 0.24], $t(9749) = -0.06$, $p = 0.95$).

**Personality**. Extraversion and conscientiousness moderated the filter’s effect on life satisfaction, but in opposite directions. The positive interaction with extraversion ($b = 0.03$, 95% CI [0.002, 0.051], $t(9750) = 2.08$, $p = .037$) indicates that the filter improved life satisfaction more for higher-extraversion participants. The negative interaction with conscientiousness ($b$ = -0.04, 95% CI [-0.07, -0.01], $t(9750)$ = -3.02, $p$ = .003), indicates that the filter improved life satisfaction less for higher-conscientiousness participants. Emotional stability ($b$ = 0.01, 95% CI [-0.02, 0.04], $t(9750)$ = 0.63, $p$ = .52), openness ($b$ = 0.01, 95% CI [-0.02, 0.03], $t(9750)$ = 0.56, $p$ = .57) and agreeableness did not moderate the effect of the filter ($b$ = 0.01, 95% CI [-0.02, 0.03], $t(9750)$ = 0.50, $p$ = .61).

**Age.** We found a significant interaction between filter status and age on life satisfaction ($b$ = –0.03, 95% CI [–0.06, 0.0004], $t(9750)$ = -2.29, $p$ = .015), indicating that the filter was more effective in improving life satisfaction for older participants. There was also a significant main effect of age ($b$ = -0.09, 95% CI [-0.17, -0.01], $t(9750)$ = -2.29, $p$ = .02).

**Ideal affect.** We found that neither ideal positive ($b$ = 0.01, 95% CI [-0.01, 0.04], $t(9749)$ = 0.98, $p$ = .33, positive emotions: enthusiastic, satisfied, calm, excited, happy, relaxed) nor ideal negative affect moderated the effect of the filter on life satisfaction ($b$ = 0.02, 95% CI [-0.00, 0.05], $t(9749)$ = 1.65, $p$ = .10, negative emotions: angry, lonely, sad, scared, nervous, sleepy).

**Life Satisfaction at Baseline.** In Study 1, dropouts started with higher life satisfaction than completers, raising a concern: if the filter’s effect depended on baseline life satisfaction (i.e., heterogeneous treatment effects), selective attrition could bias the estimated impact. We addressed this in two ways. First, we added baseline life satisfaction as a covariate and compared models with and without it; results were unchanged (SI Appendix, Section 2.2.1), indicating that mean differences at baseline are not driving the effect. We looked at Study 1 separately because it contained the baseline difference between conditions, but the filter effect on life satisfaction was effectively identical when baseline life satisfaction was used a covariate as well as whithout it finding the identical nearly results (full b = +0.058, p = .005; reduced b = +0.058, $p$ = .005). Second, we tested moderation by baseline life satisfaction. The interaction between baseline life satisfaction and filter condition was not significant (b = -0.004, 95% CI [-0.03, 0.02], t(9750) = -0.32, p = .75), implying that the filter’s effect does not vary by baseline life satisfaction. Together, these checks reduce the likelihood that the observed effects are artifacts of differential attrition.

## S2.2.3 Analyzing the Effect of the Filter on Engagement in the Pooled Dataset

In the main manuscript, we observed that posts viewed in all three studies and shared posts in Study 3 significantly decreased when the filter was on vs. off. To better understand whether and to what extent the filter might influence engagement metrics, we repeated this analysis on pooled data from all three studies, predicting each metric (time spent, posts viewed, posts liked, and shared) based on whether the filter was on vs. off. The analysis included covariates such as baseline well-being and mental health, age, gender, party affiliation, and personality traits (Big Five), along with random intercepts for participants and weeks.

We found that the time spent viewing posts remained largely unchanged ($b = -0.31$, 95% CI $[-1.90, 1.28]$, $t(9177) = -0.38$, $p = .70$), although participants viewed fewer posts ($b = -0.13$, 95% CI $[-0.18, -0.09]$, $t(9607) = -5.96$, $p < .001$). The number of liked posts did not differ significantly ($b = -0.03$, 95% CI $[-0.06, 0.01]$, $t(9753) = -1.42$, $p = .15$) but filtering HAN content did lead to a reduction in shared posts ($b = -0.03$, 95% CI $[-0.05, -0.01]$, $t(9172) = -2.98$, $p = .003$).

In summary, participants appeared to spend the same amount of time on the platforms and liked content to a similar degree. Consistent with research indicating that people tend to share more negative content (Knutson et al., 2024; Schöne et al., 2021, 2023), removing such content resulted in less sharing.

## S2.2.4 Repeating Main Analysis Correcting for Engagement Measures

In the main manuscript, we showed that the filter did not systematically affect engagement outcomes. Here, we test whether the main effect of the filter on life satisfaction remained after accounting not only for standard covariates (age, gender, political affiliation, and personality traits) but also for platform engagement variables, including time spent, posts viewed, likes, and shares. We conducted multiple regression analyses predicting the well-being and mental health variables, with filter status (on vs. off; filter-off as the reference) as the primary predictor, and we again used the pooled data from Studies 1 - 3.

After controlling for engagement measures, the filter continued to significantly increase life satisfaction ($b = 0.07$, 95% CI [0.04, 0.10], $t(9172) = 4.83$, $p < .001$). Effects on affective experience were not significant ($b = 0.023$, 95% CI [-0.039, 0.086], $t(8841) = 0.46$, $p = .15$); however, the filter continued to significantly reduce depressive symptoms ($b = –0.03$, 95% CI [–0.060, -0.007], $t(9162) = -2.51$, $p = .012$), and anxiety symptoms ($b = -0.036$, 95% CI -0.061, -0.012], $t(9107) = -2.92$, $p = .003$) symptoms in this combined dataset.

Thus, the main effect on life satisfaction, depressive symptoms, and anxiety symptoms was robust to engagement controls in the combined dataset.

### S2.2.5 Does Filter Week (2 or 3) Affect Life Satisfaction Improvement?

Here, we extend the main analysis by testing whether the specific week that the filter was on influenced the result. Specifically, we compared whether applying the filter in week 2 (treatment group 1) versus week 3 (treatment group 2) produced differential effects. We created a categorical variable distinguishing between participants in the control condition, treatment group 1, and treatment group 2. We then ran mixed-effects regression models predicting daily life satisfaction with this variable as the primary predictor, treatment group 1 as the reference category. Baseline well-being and mental health and demographic/personality covariates were included as in the main analysis. This approach allowed us to directly test whether filtering in week 2 versus week 3 led to differential improvements in life satisfaction while accounting for repeated measures within participants and across weeks. For this analysis, to increase power, we again use the combined dataset of Studies 1, 2, and 3.

Results indicated that both week 2 and week 3 filtering were associated with higher life satisfaction compared to the no-filter condition. Specifically, treatment group 1 reported significantly higher life satisfaction than the control group (week 2 filtering) ($b = 0.06$, 95% CI [–0.12, –0.01], $t(9750) = -2.57$, $p = .013$). Similarly, treatment group 2 (week 3 filtering) reported significantly higher life satisfaction than the control group ($b = 0.09$, 95% CI [-0.13, -0.05], $t(9750) = -4.34$, $p < .001$). In contrast, there was no difference between treatment group 1 and 2 ($b$ = -0.04, 95% CI [-0.02 – 0.10], $t(9750) = 1.12$, $p = .23$). Thus, the positive effect of filtering emerged regardless of whether it was applied in week 2 or week 3.

### S2.2.6 Phone Use

Although not pre-registered, we also examined whether participants’ self-reported phone usage could account for the observed effects. We approached this potential confound from two perspectives: (1) whether the effect of the filter on the well-being and mental health outcomes remained after controlling for phone usage, and (2) whether participants reported different levels of phone use when the filter was on vs. off. This analysis addressed the concern that the filter’s effects might reflect a shift in device use (e.g., from desktop to phone), which might, in turn, influence well-being, mental health, and news knowledge. For this analysis, to increase power, we again used the combined datasets of Studies 1, 2, and 3. Since the first 57 participants in Study 1 only had their phone use assessed at the end of the study, we excluded them from this analysis.

First, when including phone usage as a covariate in the pooled data, the filter continued to predict higher life satisfaction ($b = 0.08$, 95% CI [0.04, 0.11], $t(8572) = 4.00$, $p < .001$). Effects on affective experience became marginally significant ($b = 0.05$, 95% CI [–0.01, 0.11], $t(8333) = 1.88$, $p = .06$). The effects on depressive symptoms ($b = -0.03$, 95% CI [–0.06, -0.01], $t(8562) = -2.07$, $p = .04$) and anxiety symptoms ($b = -0.04$, 95% CI [–0.06, –0.01], $t(8501) = -2.69$, $p = .007$) symptoms remained significant.

Second, when predicting self-reported phone usage directly, the filter had no effect ($b = -0.003$, 95% CI [–0.02, 0.02], $t(8574) = -0.31$, $p = .77$), suggesting that the filter did <u>not</u> alter phone use.

In conclusion, the effects of the filter on well-being and mental health remained robust after correcting for potential leakage through self-reported phone use, and the filter itself did not increase phone use.

### S2.2.7 Correlation Between HAN Content and Well-Being & Mental Health

We hypothesized that the filter improves life satisfaction by reducing exposure to high-arousal negative (HAN) content. Accordingly, we tested whether daily HAN exposure correlates with well-being and mental health using our preregistered models. Specifically, we predicted each well-being and mental health outcome (life satisfaction, affective experience, depressive symptoms, anxiety symptoms) from the percent of HAN content viewed that day, controlling for baseline well-being and mental health, personality, age, political affiliation, and gender. We ran these models for each outcome including all days and then excluding filter-on weeks to verify that associations with HAN are not driven solely by periods when the filter was on. For this analysis, to increase power, we again used the combined dataset of Studies 1, 2, and 3.

Including filter-on weeks, greater HAN exposure was associated with lower life satisfaction ($b = -0.014$, 95% CI $[-0.020, -0.007]$, $t(4861.7) = -4.07$, $p < .001$), more negative (or less positive) affective experience ($b = -0.021$, 95% CI $[-0.037, -0.005]$, $t(5679.0) = -2.63$, $p = .009$), higher depressive symptoms ($b = 0.024$, 95% CI $[0.009, 0.038]$, $t(9085.9) = 3.12$, $p = .002$), and higher anxiety symptoms ($b = 0.021$, 95% CI $[0.006, 0.037]$, $t(5405.7) = 2.69$, $p = .007$). Restricting the analysis to filter-off weeks, daily HAN exposure showed weaker associations. Greater HAN exposure was associated with lower life satisfaction but did not reach conventional significance ($b = -0.008$, 95% CI $[-0.016, 0.001]$, $t(7343.4) = -1.821$, $p = .069$). By contrast, affective experience was significantly lower on days with more HAN exposure ($b = -0.029$, 95% CI $[-0.047, -0.011]$, $t(7304.7) = -3.115$, $p = .002$). Symptoms of depression and anxiety trended higher with greater HAN exposure but again only approached significance (depressive symptoms: $b = 0.016$, 95% CI $[-0.001, 0.034]$, $t(7501.6) = 1.844$, $p = .065$; anxiety symptoms: $b = 0.015$, 95% CI $[-0.003, 0.034]$, $t(7465.5) = 1.646$, $p = .10$).

## S2.2.8 Other Affective Content (HAP, LAP, LAN) and Life Satisfaction

Having established a link between HAN content and well-being and mental health, we asked whether other affective content is also associated with life satisfaction. We tested high-arousal positive (HAP), low-arousal positive (LAP), neutral (NEU), and low-arousal negative (LAN) content in separate models with life satisfaction as the outcome. Covariates were age, gender, personality traits, political affiliation, and baseline well-being and mental health. Each model included random intercepts for participant and week to account for the nested, repeated-measures design. We present all weeks, including the ones during which the filter was on. For this analysis, to increase power, we again used the combined dataset of Studies 1, 2, and 3.

In models testing the effects of other types of affective content, we found no reliable associations for life satisfaction. Life satisfaction did not vary with high-arousal positive content ($b = 0.0005$, 95% CI $[-0.0057, 0.0067]$, $t(9313.4) = 0.151$, $p = .880$), low-arousal negative content ($b = -0.0017$, 95% CI $[-0.0081, 0.0046]$, $t(9234.1) = -0.542$, $p = .588$), or low-arousal positive content ($b = -0.0009$, 95% CI $[-0.0069, 0.0050]$, $t(9288.0) = -0.311$, $p = .756$). By contrast, a higher share of neutral content was associated with greater life satisfaction ($b = 0.0089$, 95% CI $[0.0017, 0.0161]$, $t(9158.2) = 2.413$, $p = .016$), although this association disappeared when the percentage of HAN content was added to the model ($b = 0.0003$, 95% CI [-0.00054 – 0.0011], $t(9313.4) = 0.21$, $p = .47$).

Additionally, we repeated the analysis using the pooled data for each of the other outcomes (affective experience, symptoms of depression and anxiety), however, none of the other types of affective content (HAP, LAP, or LAN) was significantly associated with any other outcome (all $p$s $> .21$).

## S2.2.9 Political Content and Well-Being and Mental Health Outcomes

Because Study 2 featured the highest share of political content and showed the strongest filter-on effects, we tested whether political content itself correlated with well-being and mental health. For each outcome (life satisfaction, affective experience, depressive symptoms, anxiety symptoms), we modeled the percent of political content viewed that day, controlling for baseline well-being and mental health, personality, age, political affiliation, and gender. We estimated these preregistered models twice including all study days.

Daily political content showed limited associations with well-being and mental health. Life satisfaction did not vary significantly with the percent of political content viewed ($b = -0.0054$, 95% CI $[-0.0157, 0.0049]$, $t(9081.6) = -1.02$, $p = .31$). Although affective experience was lower (i.e., less positive and more negative) on days with more political content ($b = -0.031$, 95% CI $[-0.0546, -0.0063]$, $t(7925.5) = -2.47$, $p = .013$), symptoms of depression ($b = 0.015$, 95% CI $[-0.0073, 0.0376]$, $t(8517.2) = 1.32$, $p = .18$) and anxiety ($b = 0.0149$, 95% CI $[-0.0085, 0.0383]$, $t(8434.4) = 1.249$, $p = .21$) did not differ significantly as a function of political content.

### S2.2.10 Justification to Include Week as Random Intercept

Although our pre-registration did not specify a week-level random effect, we evaluated whether adding a random intercept for week was warranted to capture weekly variations (e.g., news cycles or platform dynamics) shared across participants in the same calendar week. Using a pooled complete-case dataset from all studies with identical fixed effects, we compared a model with random intercepts for participants to an otherwise identical model that additionally included a random intercept for week. Pooling the studies ensured that the week effect was estimated consistently across the full sample, allowed us to test this model on the maximum available data, and avoided drawing conclusions from potentially underpowered study-specific models.

A restricted–likelihood ratio test (REML LRT) favored the model with the week intercept, $\chi^2(1) = 22.78–23.04$, $p \approx 1.6–1.8 \times 10^{-6}$, and information criteria also improved ($\Delta$AIC $\approx -21$; $\Delta$BIC $\approx -14$). The estimated week-level variance was non-zero (*SD* week $\approx 0.037$), indicating meaningful between-week heterogeneity beyond individual differences and residual error.

As a complementary robustness check, we modeled week as fixed effects (week dummies); the substantive inference for the filter remained unchanged and statistically significant (e.g., filter on effect estimate $\approx 0.073$, $p < .001$).

Finally, we repeated the analysis without including the week variable in the model, as pre-registered, and found that the effect of the filter remained significant (e.g., filter on estimate $\approx 0.044$, $p < .001$). Together, these results justified including a week-level term to absorb shared weekly shocks, while demonstrating that our main conclusion about the filter’s association with higher life satisfaction did not depend on the specific way in which week was modeled.

### S2.2.11 Testing Assumptions for Statistical Tests of the Main Analysis

We estimated separate Ordinary Least Squares (OLS) regression models for each well-being and mental health outcome (life satisfaction, affective experience, depressive and anxiety symptoms) using the same covariate set (age, gender, Big-Five traits, political affiliation and baseline levels of well-being and mental health) for the pooled full sample of Studies 1 - 3. Again, we included random intercepts for week and participants. For each fitted model, we conducted standard regression diagnostics to assess whether the modeling assumptions were reasonable and whether any observations unduly influenced results (see Figure S13- S16). Specifically, we examined linearity of the mean structure by plotting residuals against fitted values; homoscedasticity by inspecting scale–location plots and by conducting a Breusch–Pagan test; normality of residuals using Q–Q plots (used for inference checks rather than as a strict requirement given large N); multicollinearity using Variance Inflation Factors (VIF); and leverage/influence using residual-versus-leverage plots with Cook’s distance contours. Because the Breusch–Pagan test indicated heteroskedasticity in several models, all reported standard errors, confidence intervals, and p-values are heteroscedasticity-robust (HC3). As a descriptive goodness-of-fit check, we overlaid the empirical outcome distribution with the distribution implied by the fitted model (posterior predictive check) to assess whether the model reproduced the observed marginal distribution. We repeated this diagnostic workflow for each outcome model and confirmed that the primary treatment effect estimates were stable in sensitivity analyses that excluded high-leverage observations. Model diagnostics indicated that the core assumptions were reasonably well met. Minor deviations from perfect normality and linearity were observed, but mixed-effects models are known to be robust to violations of this size, particularly in repeated-measures designs with adequate sample size. We therefore conclude that no severe violations of model assumptions compromised the validity of our results.

### S2.2.12 Durability of the Filter Effects on Well-Being & Mental Health

We examined whether the beneficial effects of the filter on life satisfaction, which is the most consistent outcome across studies, persisted after the filter was turned off. To do so, we conducted a series of multilevel regression analyses predicting daily life satisfaction in the days and weeks following the end of the filter period. Rather than modeling filter status as a binary on/off indicator, we created categorical variables indexing the first day through n days (or weeks) after the filter was turned off. Because filter-on periods occurred in different weeks across conditions, the first post-filter day corresponded to the first day of either week 3 (treatment group 1) or week 4 (treatment group 2). We additionally examined durability at the weekly level by averaging life satisfaction during the post-filter weeks. For participants who received the filter in Week 3, only one post-filter week was available prior to study completion. All models controlled for baseline well-being and mental health, demographic variables (age, gender, political affiliation) and personality traits (Big Five) as well as random intercepts for weeks and participants.

In Study 1, the effect of the filter on life satisfaction was no longer detectable on the first day after the filter was turned off ($b = 0.00004$, 95% CI [-0.09919, 0.099], $t(2310) = 0.0007$, $p = .98$), nor on any subsequent day (all $p$s > .05). Similarly, average life satisfaction during the week following filter deactivation did not differ from baseline levels ($b = -0.04$, 95% CI [-0.09 – 0.02], $t(2322) = -1.38$, $p = .16$).

A similar pattern was observed in Study 2. The beneficial effect of the filter on life satisfaction was not detectable on the first post-filter day ($b = -0.038$, 95% CI [-0.18, 0.10], $t(2180) = -0.51$, $p = .61$), nor did it re-emerge on any subsequent day (all $p$s > .05). Likewise, average life satisfaction across the post-filter week did not significantly differ from baseline ($b = 0.01$, 95% CI [-0.08, 0.10], $t(2193) = 0.20$, $p = .84$).

Results from Study 3 mirrored those of the previous studies. The effect of the filter on life satisfaction was no longer present on the first day post-filter ($b = 0.03$, 95% CI [-0.06, 0.11], $t(5183) = 0.60$, $p = .55$), and no significant effects were detected on later days either (all $p$s > .05). Aggregating life satisfaction over the post-filter week similarly revealed no reliable difference from baseline levels ($b = 0.01$, 95% CI [-0.04 – 0.06], $t(5195) = 0.49$, $p = .62$.

## S2.2.13 Testing the Filters’ Effect on Positive & Negative Affective Experience

In the primary analyses, we used a composite measure of affective experience by subtracting negative affective experience (daily negative items: angry, lonely, sad, scared, nervous, sleepy) from positive affective experience (daily positive items: enthusiastic, satisfied, calm, excited, happy, relaxed), consistent with common practice in the well-being literature. However, prior work reported effects on negative affect but not on positive affect (Piccardi et al., 2025). To assess whether the filter exerted differential effects on these components, we repeated the analyses separately for positive and negative affect in each study.

We estimated the same multilevel models as in the main analyses, including covariates for baseline well-being and mental health, personality traits, age, gender, and political affiliation, as well as random intercepts for participants and weeks.

In Study 1, the filter did not significantly affect positive affective experience ($b = -0.08$, 95% CI $[-0.21, 0.04]$, $\text{t}(1944) = -1.33$, $p = .18$) or negative affective experience ($b = 0.03$, 95% CI $[-0.05, 0.10]$, $\text{t}(1944) = 0.67$, $p = .51$).

In Study 2, the filter significantly improved both positive affective experience ($b = 0.07$, 95% CI $[-0.01, 0.15]$, $\text{t}(1944) = 1.97$, $p = .048$) and negative affective experience ($b = -0.072$, 95% CI $[-0.13, -0.01]$, $\text{t}(2198) = -2.33$, $p = .02$), indicating comparable effects across the two components of the composite measure.

In Study 3, neither positive affective experience ($b = -0.0001$, 95% CI $[-0.0304, 0.0303]$, $t(6013) = -0.0021$, $p = .98$) nor negative affective experience ($b = -0.03$, 95% CI $[-0.07, 0.01]$, $t(6013) = -1.62$, $p = .10$) was significantly affected by the filter.

### S2.2.14 Multiple Comparisons Correction (Benjamini-Hochberg)

The primary analyses examined four well-being outcomes (life satisfaction, affective experience, depressive symptoms, and anxious symptoms) without a pre-specified multiple comparison procedure. This was because our hypotheses about these four outcomes were directional, preregistered, and selected a priori on theoretical grounds. Adjusting for multiple comparisons is typically needed when exploratory analyses are conducted on outcomes chosen from a larger pool of measures. Indeed, some have raised concerns about routine multiple-comparison adjustment in confirmatory hypothesis testing. For instance, Perneger (1998) argues that family-wise corrections assume the joint null hypothesis, namely that all tested effects are zero, which is rarely true for a set of preregistered theoretical predictions. Such corrections also make Type II errors more likely without a principled threshold for what counts as a "family." Along these same lines, a recent comparable field experiment on social-media feed composition reports uncorrected p-values for analogous preregistered outcomes (Brady et al., 2026). For these reasons, we report uncorrected p-values in the main text.

That said, for completion, we applied post-hoc Benjamini-Hochberg (BH) FDR correction (Benjamini & Hochberg, 1995) to the two-sided p-values from the primary mixed-effects models. Outcomes within each study were treated as a single correction family of four tests. We used BH correction rather than Bonferroni correction because the four outcomes are positively correlated within participants, which Bonferroni’s independence assumption would over-penalize. Corrected and uncorrected p-values are reported in Table S42-44.

In Study 1 ($N = 97$), life satisfaction survived BH correction ($p_{BH} = .018$). The remaining three outcomes were null at the uncorrected level and therefore also null after BH correction. In Study 2 ($N = 92$), all four well-being outcomes survived BH correction ($p_{BH}$ range: .006 to .021). In Study 3 ($N = 217$), life satisfaction reached conventional significance uncorrected ($b = 0.044$, $t = 2.24$, $p = .026$) but was marginal after BH correction ($p_{BH} = .104$).

To complement the per-study correction, we also pooled all three studies in a single model ($N = 406$, study included as a fixed covariate; see Section 2.1 for full model description) and applied BH correction to the four pooled two-sided p-values. Three of four outcomes survived correction in the pooled model: life satisfaction ($b = 0.073$, $t = 4.95$, $pBH < .001$), depressive symptoms ($b = -0.033$, $t = -2.49$, $pBH = .017$), and anxious symptoms ($b = -0.034$, $t = -2.80$, $pBH = .010$). Affective experience was null in the pooled model after correction ($pBH = .414$), consistent with its effect being specific to the election context in Study 2.

Taken together, the primary preregistered finding, that filtering HAN content improves life satisfaction, holds after BH correction in two of the three individual studies and in the fully powered pooled model. We believe that the Study 3 marginal corrected p-value reflects the conservatism of within-family correction rather than a change in the underlying effect.

### S2.2.15 Three-Level Filter Model: Algorithmic Spillover Test

The primary models presented in the main text use a two-level specification for the filter variable (filter-on vs. filter-off). The filter-off period combined data from: (1) control groups for Studies 2 and 3, which never received the filter; (2) treatment groups for all three studies during the week(s) before they received the filter; and (3) treatment groups for all three studies during week(s) after they received the filter. We refer to the first two types of filter-off data as “no filter,” and the third type of filter-off data as “post-filter.” This pooling assumes that the post-filter period is not affected by the filter-on week for the treatment groups; however, it is possible that the post-filter period could be affected by the filter-on week. For example, participants who did not interact with HAN content during the filter-on week might subsequently encounter different amounts of HAN content, either because the platform's algorithm adjusts to their changed engagement patterns or because their own browsing behavior changes.

To examine whether this was the case, we compared the amount of HAN content during no-filter and post-filter weeks. Apart from Study 1, in which the amount of HAN content was elevated post-filter compared to no filter weeks (No filter: 15.36% vs. Post-filter: 19.81%), the amounts of HAN content during post-filter weeks in Studies 2 and 3 were within 1.7 percentage points of the amounts of HAN content during the no-filter weeks (No filter: 21.1% vs. Post-filter: 19.4%) (see Section Figure S3 for all changes).

Because there was little difference in HAN content between no-filter and post-filter weeks in Studies 2 and 3, and because our power analysis was conducted for the preregistered two-level comparison, we report the two-level specification models in the main manuscript. Yet, we believe that the three-level specification (filter on, no filter, post-filter) is interesting in its own right, we also ran the three-level specification on all outcomes (see Section 6.9 for full analysis in Tables S29–S35 in Figure S11).

The findings for life satisfaction, our most consistent outcome across studies, are essentially identical in size between the two-level and three-level specifications for the filter variable, and significant in every study and the pooled dataset, except Study 1 (where the filter on vs. no-filter comparison is marginal under two-tailed significance testing, $p = .098$) and Study 3 (where the filter-on vs. post-filter comparison is marginal at $p = .063$).

The pattern for the other outcomes is more complicated. In Study 1, the three-level decomposition reveals significant filter-on effects on depressive symptoms and anxiety compared to the no-filter weeks (depressive symptoms Yes_Filter: $b = -0.097$, $p < .001$; anxiety symptoms Yes_Filter: $b = -0.048$, $p = .015$) but not the post-filter weeks. However, this pattern does not replicate in Studies 2 and 3 and, for the reasons of power and preregistration described above, we do not overemphasize it.

In Study 2, the filter-on effects on affective experience ($b = +0.143$, $p = .021$), depressive symptoms ($b = -0.088$, $p = .004$), and anxiety symptoms ($b = -0.089$, $p = .002$) appear to be driven in part by the comparison between the filter-on and the post-filter period rather than the comparison between the filter-on and the no-filter period. These findings were strongest for Democrats whose filter-on period preceded the election and whose post-filter weeks therefore fell during and after the election result. This is the case in particular for the majority Wave 1 subgroup of Group 1 Democrats, who enrolled the week of October 21 and completed their filter period on November 3, and were therefore already in their post-filter period when their party lost the election. This finding suggests that HAN content carries different psychological weight depending on the external event it is associated with.

In Study 3, there was no significant difference between filter on and no filter or between filter on and post-filter weeks in terms of affective experience, depressive symptoms, or anxious symptoms.

In sum, for our main findings for life satisfaction, the results of the two-level and three-level specifications were similar. The patterns for affective experience, depressive symptoms, and anxious symptoms did suggest greater differences between the filter-on and post-filter period than the filter-on and no-filter period, but because we did not have a priori hypotheses about these differences, we do not focus on them in the main manuscript.

## S3 Supplementary Text: Norm Analyses (H1-2 in the Pre-registrations)

Study 1 was not pre-registered. The preregistrations for Studies 2 and 3 specified two additional hypotheses alongside the primary hypothesis examining the effects of the filter on well-being and mental health (H3). H1 predicted that the affective content of the feed would be associated with the emotions that participants perceived on their feeds ("descriptive emotion norms") as well as with what emotions participants believed that others would approve of on social media ("injunctive emotion norms"). H2 predicted that both types of norms would be associated with participant well-being. Descriptive emotion norms (i.e., perceptions of emotions on their feeds) were assessed daily in Studies 2 and 3: participants rated the negative and positive emotional content they perceived in their feeds that day. Injunctive emotion norms (i.e., beliefs about what emotions others would approve of on social media) were assessed weekly in Study 2 only: participants rated which negative and positive emotions others would approve of them posting on social media. Positive and negative composites were created for both descriptive and injunctive norms by averaging across positive and negative items for each type of norm, respectively.

## S3.1 Does Affective Content Shape Descriptive and Injunctive Norms?

Multilevel models with random intercepts for participant and week, and covariates for age, gender, political affiliation, Big Five personality, and baseline norm, tested whether the affective content of the feed predicted participants’ descriptive and injunctive emotion norms. Pooling data from Studies 2 and 3, the composition of participants' feeds predicted their perception of the emotional content of the feed in theoretically consistent directions. A greater percentage of HAN in participants' feeds predicted higher perceived negativity ($b = +0.161$, $t = 8.01$, $p < .001$, see Table S38) and lower perceived positivity ($b = -0.118$, $t = -6.31$, $p < .001$). A greater percentage of LAN in participants' feeds likewise predicted higher perceived negativity ($b = +0.074$, $t = 3.10$, $p = .002$) and lower perceived positivity ($b = -0.092$, $t = -4.13$, $p < .001$). A greater percentage of LAP predicted higher perceived positivity ($b = +0.049$, $t = 2.40$, $p = .016$) but did not significantly predict perceived negativity ($b = -0.027$, $p = .215$). HAP did not significantly predict either perceived negativity ($b = -0.003$, $p = .891$) or perceived positivity ($b = +0.020$, $p = .369$).

At the weekly level in Study 2 (Table S39), a greater percentage of HAN in participants' feeds predicted injunctive negative emotion norms ($b = +0.357$, $t = 2.00$, $p = .047$): in other words, the more HAN content in participants’ feeds, they more they thought other users would approve of them posting negative emotion on social media. Interestingly, a greater percentage of HAP and LAP content predicted lower injunctive negative emotion norms (HAP: $b = -0.986$, $p = .009$; LAP: $b = -0.916$, $p = .010$): the more HAP and LAP were in participants’ feeds, the less they thought other users would approve of them posting negative emotion on social media. None of the types of affective content predicted injunctive positive emotion norms (all $p > .49$).

Together, these results support H1 for descriptive norms: seeing more HAN or LAN content in their feeds raised participants' perception of negative emotion in their feeds and lowered their perception of positive emotion in their feeds, while seeing more LAP content raised their perception of positive emotion in their feeds. The injunctive-norm results in Study 2 additionally suggest that a feed dominated by negative content raises perceived approval of negative posting, while a feed dominated by positive content lowers it, further supporting the interpretation that affective content shapes participants' beliefs about what is approved on the platform. HAP was not consistently associated with either descriptive or injunctive norms.

## S3.2 Do Descriptive and Injunctive Norms Predict Well-being?

Multilevel models tested whether the two types of norms predicted well-being outcomes. Pooling Studies 2 and 3, descriptive negative emotion norms (perceived feed negativity) predicted poorer outcomes on all four well-being and mental health measures (all $p < .001$), and descriptive positive emotion norms (perceived feed positivity) predicted better outcomes on all four well-being and mental health outcomes (all $p < .001$). In Study 2, greater injunctive negative emotion norms predicted more negative affective experience ($b = -0.196$, $p < .001$, see Table S42) and higher anxiety symptoms ($b = +0.072$, $p = .002$), while greater injunctive positive emotion norms predicted the opposite. Life satisfaction was not significantly associated with injunctive emotion norms. Per-outcome estimates are reported in Table S40. Overall, these results support H2: both types of norms predicted day-to-day and week-to-week variation in well-being and mental health, with associations holding after controlling for covariates and participant random intercepts.

## S3.3 Summary of Pre-Registered Norm Analyses

Consistent with H1, exposure to high-arousal negative content increases both the perceived prevalence of negative emotion in the feed (descriptive emotion norm) and the degree to which negative emotion on social media is perceived to be approved by others (injunctive emotion norm) (H1). Consistent with H2, these norms in turn predict well-being and mental health outcomes. The H1 and H2 analyses receive less emphasis in the main manuscript because H3 provides the most direct causal test of the filter’s downstream effect (by predicting that removing HAN content will increase participant well-being and mental health), but the present section establishes that the full set of preregistered hypotheses was supported by the data.

## S4 Supplementary Text: Differential Attrition Analyses

To assess whether attrition threatens the internal validity of the treatment-effect estimates, we conducted a set of analyses following the Green Lab Standard Operating Procedures for differential attrition (Lin & Green, 2016) and the approach used in a contemporaneous browser-based field experiment on the same platform (Piccardi et al., 2025). The full numerical results are reported in Tables S43–S46. Three classes of tests were conducted: (a) within-study comparisons of baseline characteristics between participants who completed the study and those who attrited (Table S42 - 44); (b) tests of whether treatment assignment predicted attrition rates and attrition patterns in Studies 2 and 3 and in the pooled samples (Table S45 A and B); and (c) a within-Study-1 logistic regression of attrition on baseline life satisfaction and party affiliation (Table S45 C). Study 1 did not include a control condition, so the treatment-vs-control tests in Panels A and B were not applicable to Study 1 in isolation. For the pooled models that include Study 1, all Study 1 participants were coded as treated, so the treatment-vs-control contrast in those models is contributed only by Studies 2 and 3, with Study 1 entering through the study fixed effect.

In brief, none of these analyses indicate that attrition threatens the causal interpretation of the treatment effects: attrition was unrelated to treatment assignment in the two studies where treatment-induced selection is structurally possible (Studies 2 and 3), and the primary models adjust for the one baseline variable that predicted attrition in Study 1. The remainder of this section reports the supporting tests in detail.

## S4.1 Baseline Characteristics of Completers Versus Dropouts

For each study, we compared completers and dropouts on the characteristics measured at baseline, using chi-square tests for categorical variables (political affiliation, gender) and Welch’s t-tests for continuous variables (age, SES category, baseline HAN exposure, baseline negativity exposure in Study 3, the five Big Five personality dimensions, and baseline anxiety, depression, and life satisfaction). We applied Benjamini-Hochberg false discovery rate correction across the 13 tests in Studies 1 and 2 and the 14 tests in Study 3.

In Study 1, two variables differed between completers and dropouts at the uncorrected level: political affiliation (chi-square $p = .010$) and baseline life satisfaction ($p = .002$). Completers were 61.9% Democrat and 38.1% Republican, while dropouts were 39.7% Democrat and 58.6% Republican, indicating that Republicans were over-represented among dropouts. Completers also had lower baseline life satisfaction ($M = 3.63$, $SD = 1.72$) than dropouts ($M = 4.47$, $SD = 1.47$). After BH correction, only baseline life satisfaction survived the multiple-comparisons threshold ($p_{adj} = .027$); party did not ($p_{adj} = .088$). All other baseline characteristics, including age, SES, baseline HAN exposure, Big Five personality, and baseline depression and anxiety, did not differ significantly between completers and dropouts at either the uncorrected or corrected level (see Tables S44-46).

In Study 2, no baseline characteristic differed between completers and dropouts after BH correction. In Study 3, no baseline characteristic differed between completers and dropouts after BH correction. The smallest adjusted p-value was for agreeableness ($p_{adj} = .069$), which fell above the .05 threshold (see Table S42). Notably, party did not differ between completers and dropouts in Study 3 ($p = .276$; $p_{adj} = .451$), and baseline life satisfaction showed only a marginal unadjusted association ($p = .061$) that did not survive correction ($p_{adj} = .157$). Thus, the differences observed in Study 1 did not replicate in Study 3.

The Study 1 baseline differences merit closer examination because they are the only differences in any of the three studies to survive multiple-comparisons correction. We address their implications for the primary treatment estimates in Section S2.2.2.

## S4.2 Treatment-vs-Control Attrition Rates in Studies 2-3 and Pooled Samples

For Studies 2 and 3, which included control conditions, we tested whether treatment assignment predicted attrition following the Green Lab SOP. We regressed a binary attrition indicator (1 = dropped out, 0 = retained) on the treatment indicator in a linear probability model, so each coefficient is the treatment-minus-control difference in attrition rate, expressed as a proportion (e.g., 0.01 = 1 percentage points), with positive values indicating higher attrition under treatment. We obtained heteroskedasticity-consistent (HC2) robust standard errors. As an additional check, we ran a studentized permutation test with 10,000 reassignments of the treatment indicator, computing the proportion of permuted samples in which the treatment-control attrition difference equaled or exceeded the observed difference in absolute magnitude. The HC2 and permutation tests produced converging results across all model specifications.

In Study 2, the treatment-control difference in attrition rates was 0.037 higher than the control group's, a difference of 3.7 percentage points (HC2 $SE = 0.082$, HC2 $p = .651$; permutation $t = 0.454$, permutation $p = .711$). In Study 3, the difference was 0.073, or 7.3 percentage points (HC2 $SE = 0.049$, $p = .143$; permutation t = 1.47, $p = .164$). Pooling Studies 2 and 3 with study as a fixed effect, the difference was 0.064, or 6.4 percentage points (HC2 $SE = 0.042$, $p = .135$; permutation $t = 1.50$, $p = .139$). Pooling all three studies, again with study as a fixed effect and Study 1 participants coded as treated, the difference was effectively identical (0.064, or 6.4 percentage points; HC2 $SE = 0.042$, $p = .134$; permutation $t = 1.50$, $p = .136$), as expected given that Study 1 contributes no treatment-control contrast and enters only through the study fixed effect. Full results are reported in Table S45 A. No specification produced a p-value below conventional significance thresholds, indicating no detectable evidence that treatment assignment affected the likelihood of attrition.

## S4.3 Treatment-vs-Control Attrition Patterns in Studies 2-3 and Pooled Samples

A finding of equivalent attrition rates does not by itself rule out the possibility that treatment changed which participants attrited. To test this, we estimated a regression of the attrition indicator on treatment, baseline life satisfaction, party, and their interactions with treatment, and conducted a joint $F$-test on the two interaction terms with HC2 robust standard errors. The joint test asks whether treatment modifies the relationship between baseline characteristics and attrition. As in the rate test, we also conducted a studentized permutation version of the joint test. To maintain reliable estimation of treatment-by-party interactions, the pattern tests were restricted to participants identifying as Democrat or Republican; five Study 3 participants identifying as Independent were excluded for this reason.

In Study 2, the joint F-statistic on the interaction terms was 0.209 (HC2 $p = .812$; permutation $p = .812$). In Study 3 (Democrats and Republicans only), the joint F was 0.205 (HC2 $p = .814$; permutation $p = .818$). In the pooled model across Studies 2 and 3, the joint F was 0.310 (HC2 $p = .733$; permutation $p = .730$). In the pooled model across all three studies, the joint F was 0.146 (HC2 $p = .864$; permutation $p = .881$). Full results are reported in Table S45 B. No specification produced a p-value below conventional significance thresholds, indicating no detectable evidence that treatment changed the relationship between baseline characteristics and the likelihood of attrition.

## S4.4 Within-Study-1 Baseline Predictors of Attrition

Because Study 1 did not include a control condition, the treatment-vs-control tests in Sections S4.2 and S4.3 were not applicable: all Study 1 participants received the filter at some point in the design, and therefore, attrition during Study 1 cannot have been caused by the contrast between filter-on and no-filter exposure. The relevant question for Study 1 is therefore whether baseline characteristics predicted attrition regardless of treatment, which is a separate concern from the treatment-induced differential attrition that the Green Lab SOP is primarily designed to detect.

To address this question, we estimated a logistic regression of the attrition indicator on baseline life satisfaction and party. Baseline life satisfaction significantly predicted attrition (OR = 1.30, 95% CI [1.05, 1.62], $p = .019$), with higher baseline life satisfaction associated with a higher probability of dropping out. Party showed a non-significant trend in the same direction as the baseline-characteristic comparison in Section S4.1, with Republicans more likely to attrit than Democrats (OR = 1.95, 95% CI [0.97, 3.94], $p = .062$). Full results are reported in Table S45 C.

The substantive implication is that Study 1 attrition is not random with respect to baseline life satisfaction. This pattern is not a threat to the causal interpretation of the Study 1 treatment estimate for two reasons. First, attrition in Study 1 cannot have been caused by the experience of receiving versus not receiving the filter, because every Study 1 participant was assigned to receive filtering. The baseline-life-satisfaction-attrition association is therefore a feature of who chooses to remain in a 28-day daily diary study, not a treatment-induced selection process. Second, baseline life satisfaction and party are included as covariates in every primary well-being model reported in the main text and in the supplementary analyses. The Study 1 baseline imbalance between the two treatment groups (Group 1 and Group 2 filter timing) is therefore explicitly adjusted for in the primary models, and the treatment estimate would only be biased by Study 1 attrition if the unmeasured component of dropout were correlated with the within-person daily response to filter exposure conditional on these covariates. We have no theoretical reason to expect such a correlation, and the converging null results across the Studies 2 and 3 differential attrition tests, where treatment-induced selection is mechanically possible, are inconsistent with one.

## S4.5 Overall Conclusion of the Statistical Attrition Analysis

The differential attrition analyses provide no evidence that attrition threatens the causal interpretation of the treatment effects. In Studies 2 and 3, the two studies with control conditions in which treatment-induced differential attrition is structurally possible, neither attrition rates nor attrition patterns differed by treatment assignment under either HC2 robust standard errors or studentized permutation tests, and these conclusions held both per-study and in the pooled specifications. In Study 1, where no control condition was present and treatment-induced selection is structurally impossible, baseline life satisfaction significantly predicted attrition; however, the primary models adjust for baseline life satisfaction and party as covariates, so the treatment estimate is identified conditional on these variables. Comparisons of completers and dropouts on the full baseline characteristic set produced one variable surviving multiple-comparisons correction in Study 1 (baseline life satisfaction) and no variables surviving correction in Studies 2 or 3. Together, the analyses suggest that the primary treatment effects reflect the causal influence of the filter rather than attrition-driven selection.

## S4.6 Participant Flow and Attrition Across Studies

We created a consort-style flowchart of participant screening, randomization, and retention across Studies 1, 2, and 3, separately for each recruitment platform (see Figure S17). The flowchart shows three sequential stages: enrollment (participants assessed for eligibility, completed screening, completed the prescreening survey, and installed the browser extension), randomization (participants randomly assigned to one of the experimental conditions), and analysis (participants who met the pre-registered inclusion criteria of daily survey completion and continued platform use, and who therefore contribute to the primary models reported in the main text). Recruitment numbers reflect the funnel from initial outreach through final analytic samples: 727 individuals were assessed for eligibility in Study 1, 756 in Study 2, and 3,642 across the two recruitment platforms in Study 3 (CloudResearch and Bovitz). After screening, pre-survey completion, and extension installation, 154 participants entered Study 1, 153 entered Study 2, and 474 entered Study 3. Final analytic samples reflect participants who met the pre-registered inclusion criteria (logged into Twitter/X across the study period and completed the required number of daily surveys; see footnote to Figure S17): N = 97 in Study 1 (74 in Filter-$t_1$, 23 in Filter-$t_2$), N = 92 in Study 2 (30 in Filter-$t_2$, 27 in Filter-t2, 35 in Control), and N = 217 in Study 3 (70 in Filter-$t_1$, 92 in Filter-$t_2$, 89 in Control).

The differential attrition analyses reported above refer specifically to participants who were randomized into experimental conditions but did not contribute analyzable data, that is, participants in the Randomization stage who were not retained in the Analyzed stage of Figure S17 Pre-randomization losses, including participants who did not complete screening, did not finish the pre-survey, or did not install the browser extension, are reported in the Enrollment stage for completeness but are not part of the differential attrition analyses, since these participants were never assigned to a condition and therefore the question of treatment-induced selection does not apply to them. The differential attrition tests in Section 4.2 and Section 4.3 use the Randomized sample as the denominator and treat participants who failed to complete the pre-registered minimum of daily surveys or continuous platform use as the attrited group.

# S5 Supplementary Figures

## S5.1 Study Flow and Procedure

**Figure S1.** Detailed description of the study flow and procedure

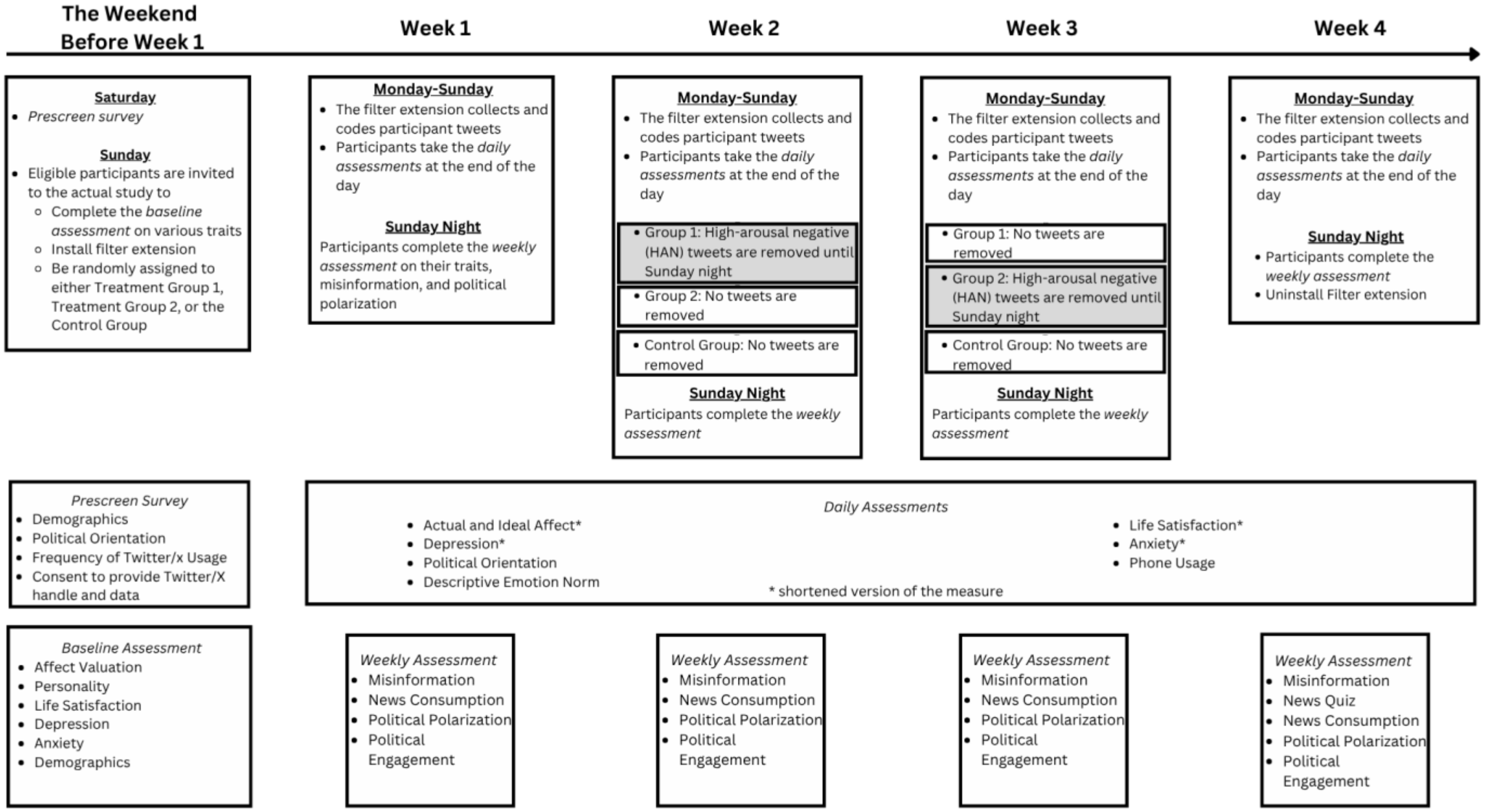

*Notes. This lists all the questionnaires employed in Study 3; refer to the above sections for surveys not included in Studies 1 and 2.*

## S5.2 HAN Filter Visualization

**Figure S2.** HAN Filter.

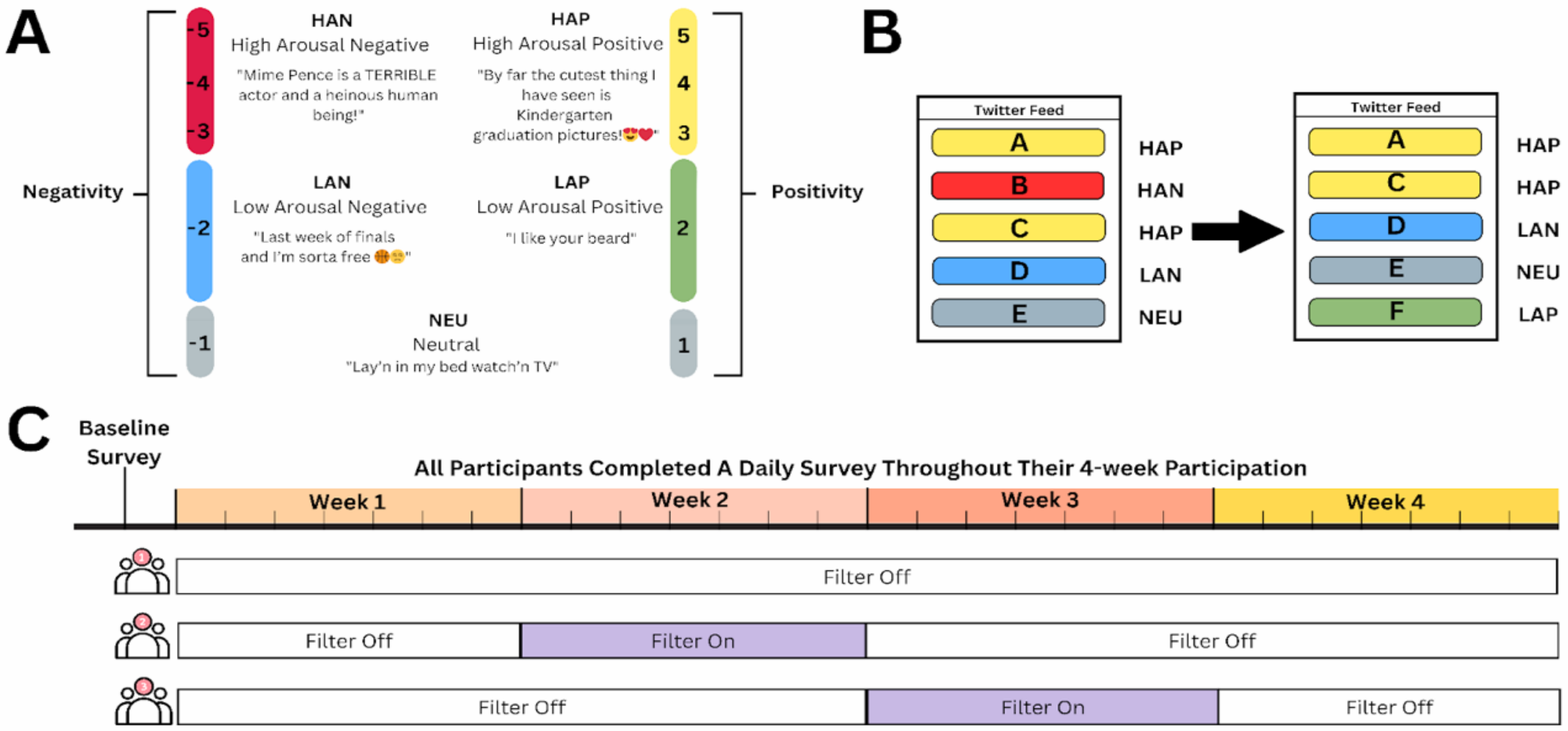

***Note.*** (A) *Every post received a negative and a positive score ranging from 1 – 5. A post can receive a 5 in both categories. In this case, the content was still filtered. (B) Posts more negative than -2 were categorized as HAN and removed from the feed. (C) Content was only filtered during one of the four weeks, either during week two or three, depending on the treatment group. Group 1 is the control group; Groups 2 and 3 are the treatment groups.*

**Figure S3.** Changes in the affective content of feeds.

The following graph shows that in all studies, the percentage of high-arousal negative (HAN) content decreased to nearly 0% when the filter was on. This reduction was accompanied primarily by an increase in neutral content, but also a slight increase in low arousal negative (LAN) content. See Table S46 for the exact percentage values for each study and Table S47 for statistical comparisons.

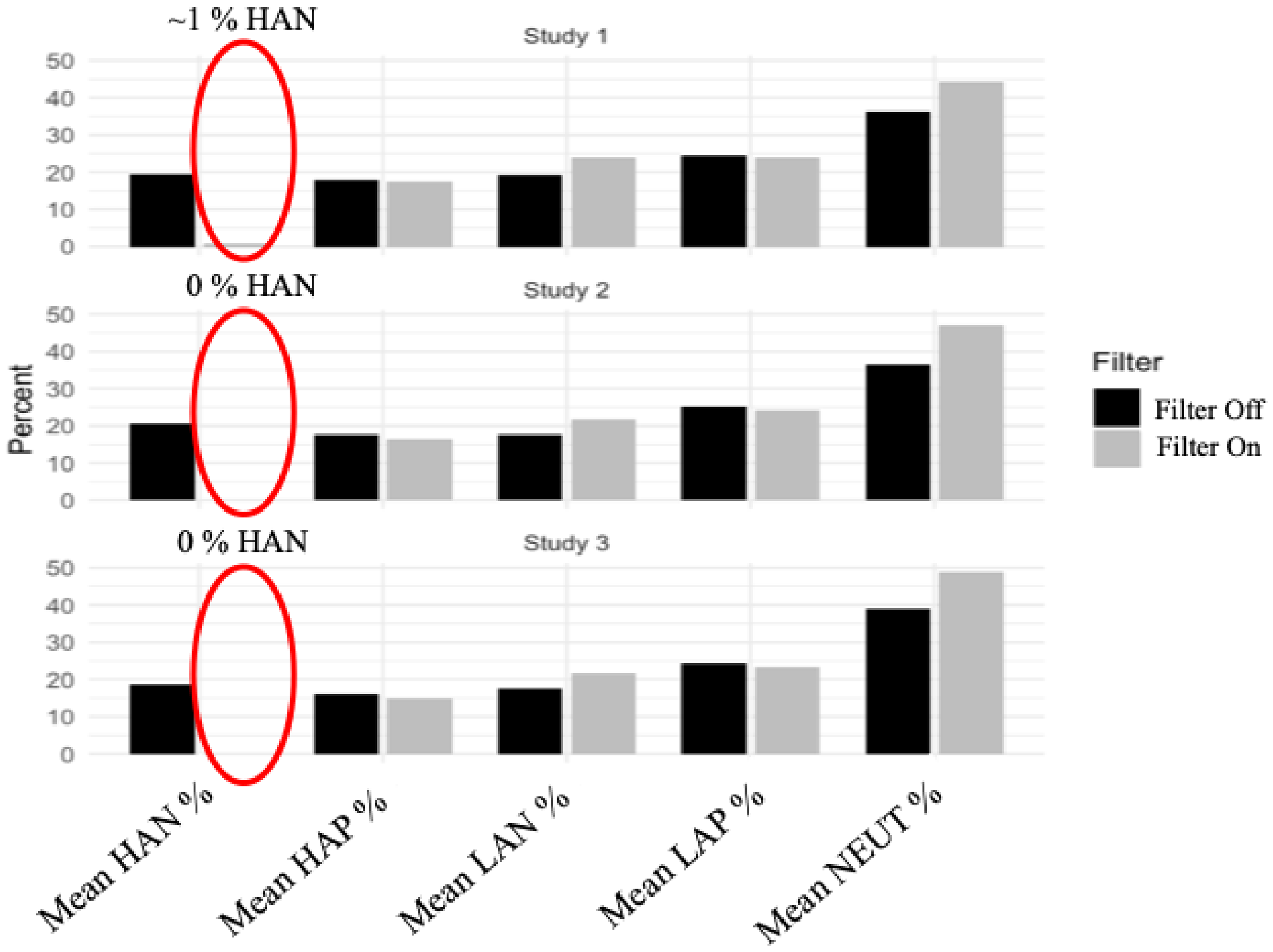

## S5.3 Changes in Overall Political Content and Left/Right-Leaning Political Content

**Figure S4.** Changes in proportions of political content.

The following graph shows that in all studies, the percentage of political content remained largely the same, with only Study 1 displaying a significant decrease in political content when the filter was on (see Table S25 for full statistics).

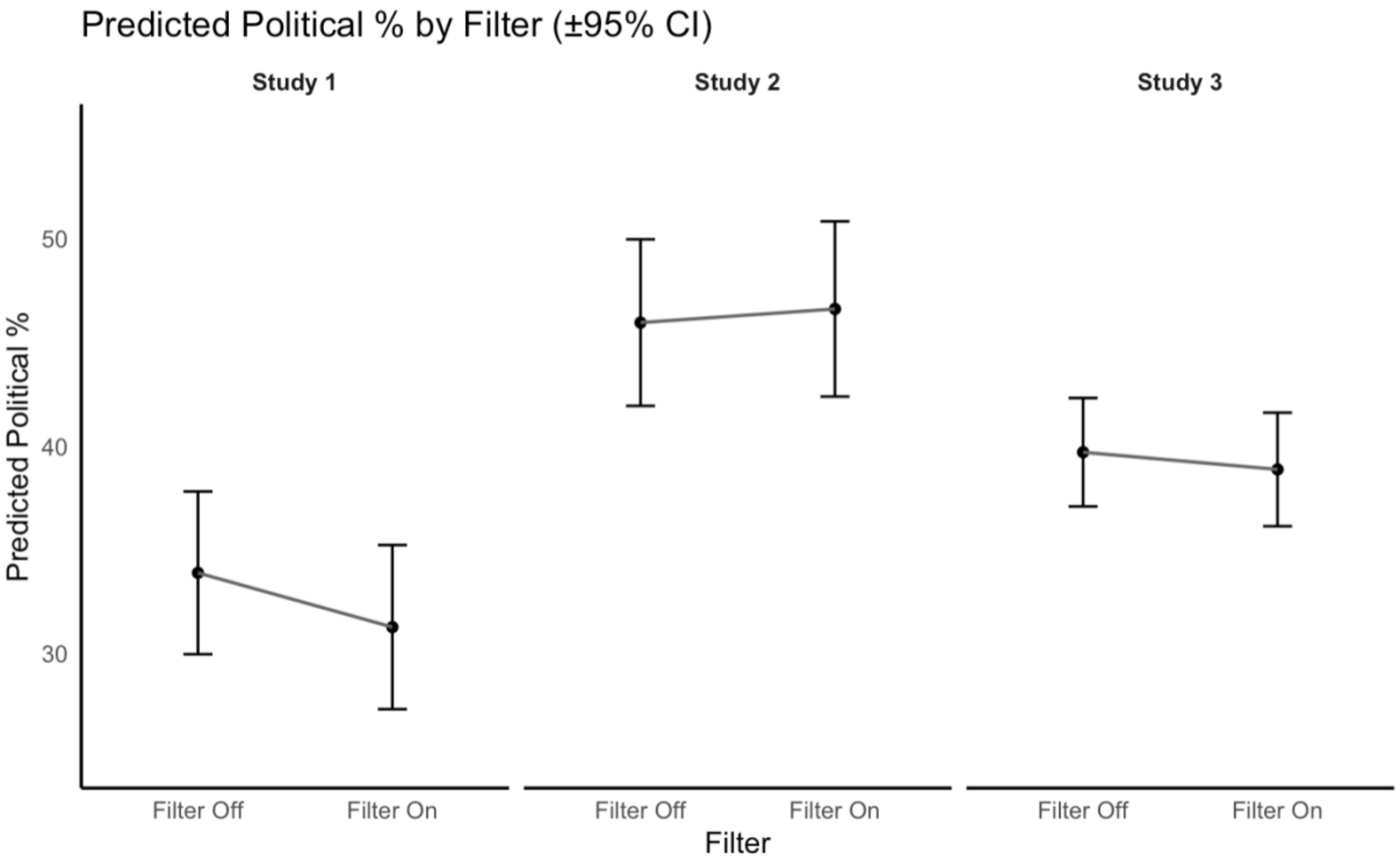

**Figure S5.** Changes in the proportions of right-leaning political content for different party affiliations (pooled data).

The graph indicates that compared to when the filter was off, Democrats saw the same proportion of right-leaning content, but Republicans saw significantly less right-leaning content when the filter was on (see Table S26 for full statistics).

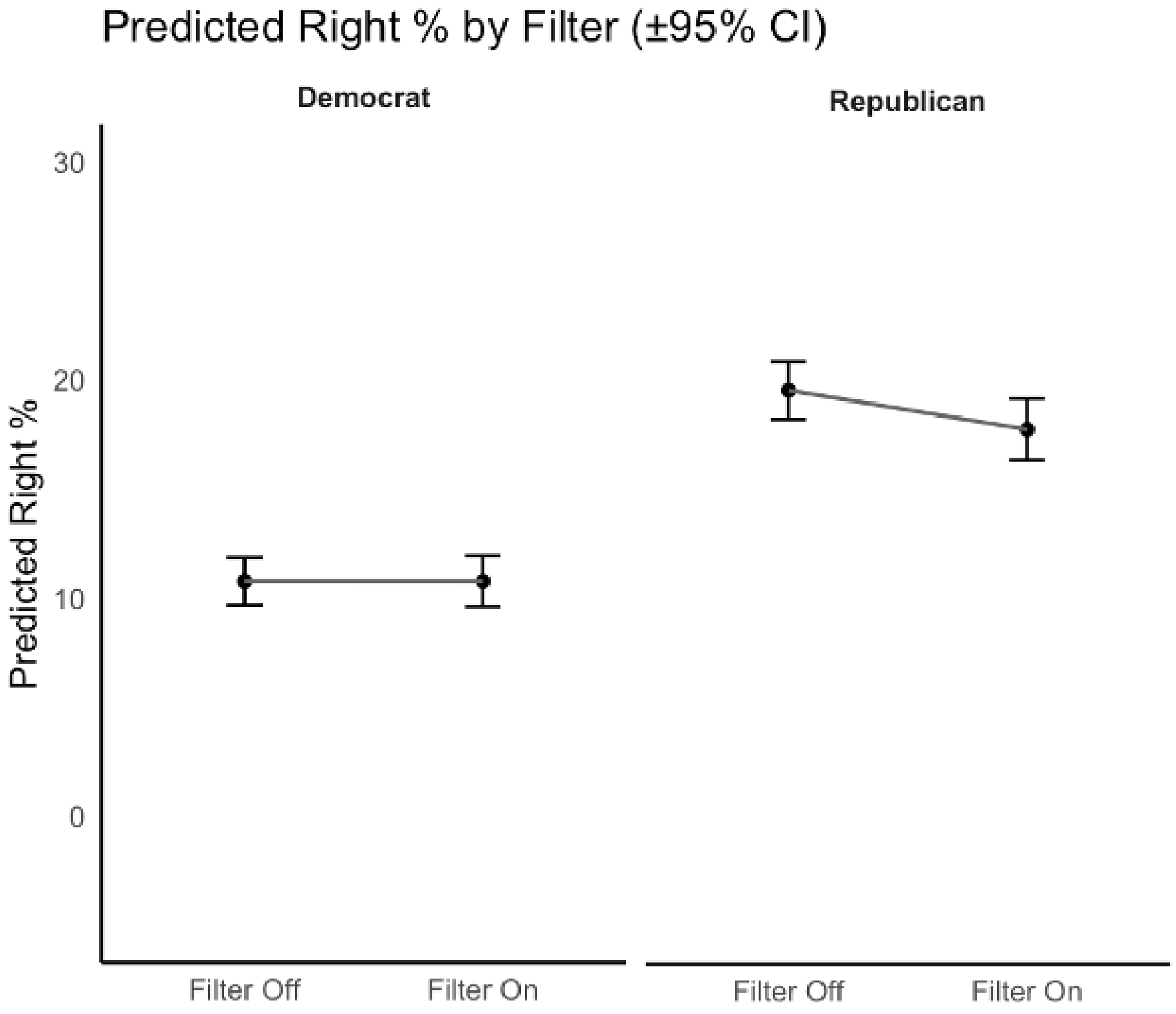

**Figure S6.** Changes in the proportions of left-leaning political content for different party affiliations (pooled data).

The graph indicates that compared to when the filter was off, Republicans saw the same proportion of left-leaning content but Democrats saw less significantly left-leaning content when the filter was on (see Table S27 for full statistics).

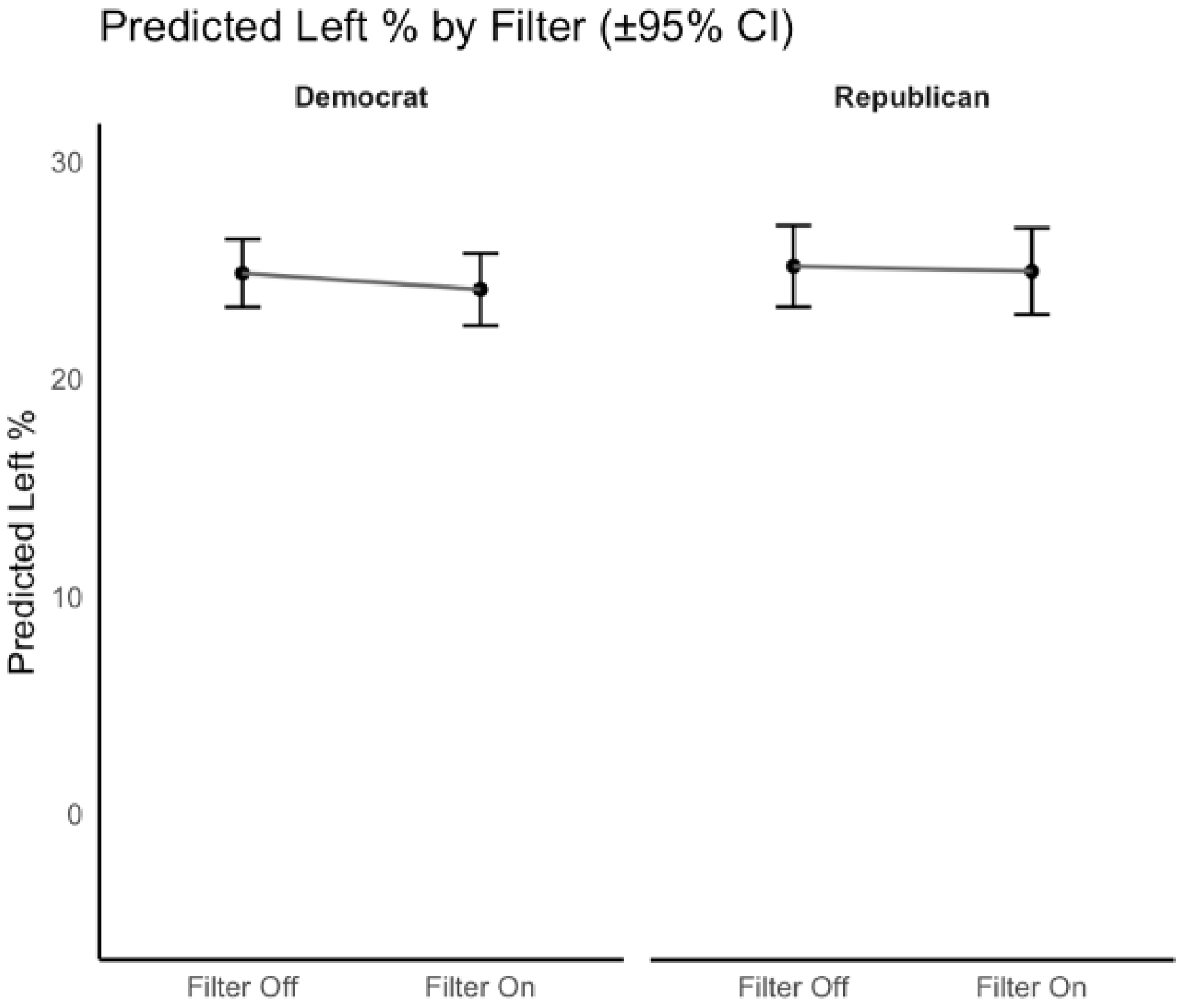

## S5.4 Topics Modelling on Content During Filter-on Days

**Figure S7.** Showcases the topics significantly associated with the filter being on, controlling for age, gender, and political affiliation for Study 1.

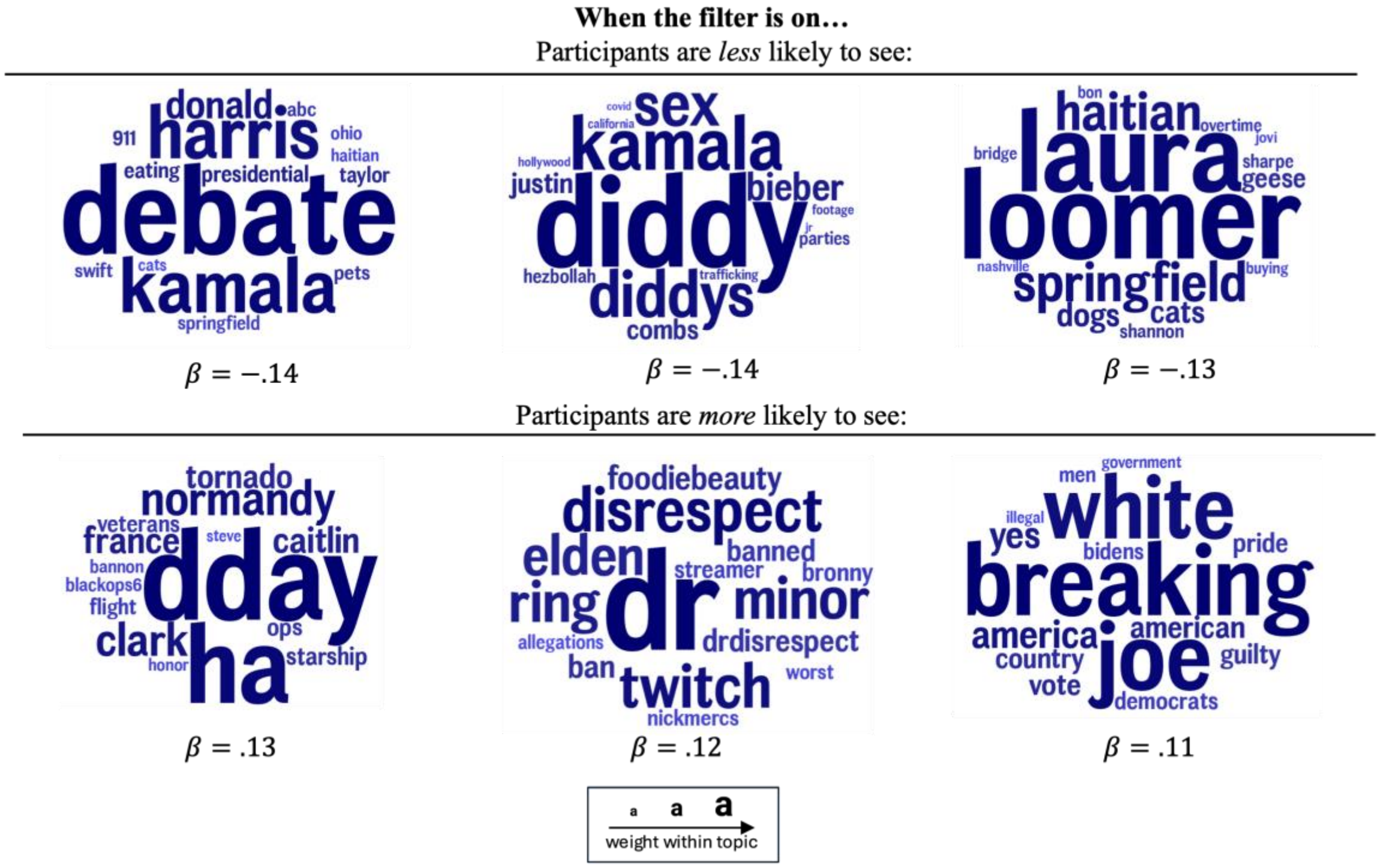

***Notes.*** *The size of the words within the table indicates the significance of each word within a given topic. The top panel displays topics participants were less likely to see during the days when the filter was on. The bottom panel displays topics participants were more likely to see during the days when the filter was on. All correlations presented in the table have been adjusted using the Benjamini-Hochberg procedure to correct for multiple comparisons.*

**Figure S8.** Showcases the topics significantly associated with the filter being on, controlling for age, gender, and political affiliation for Study 2.

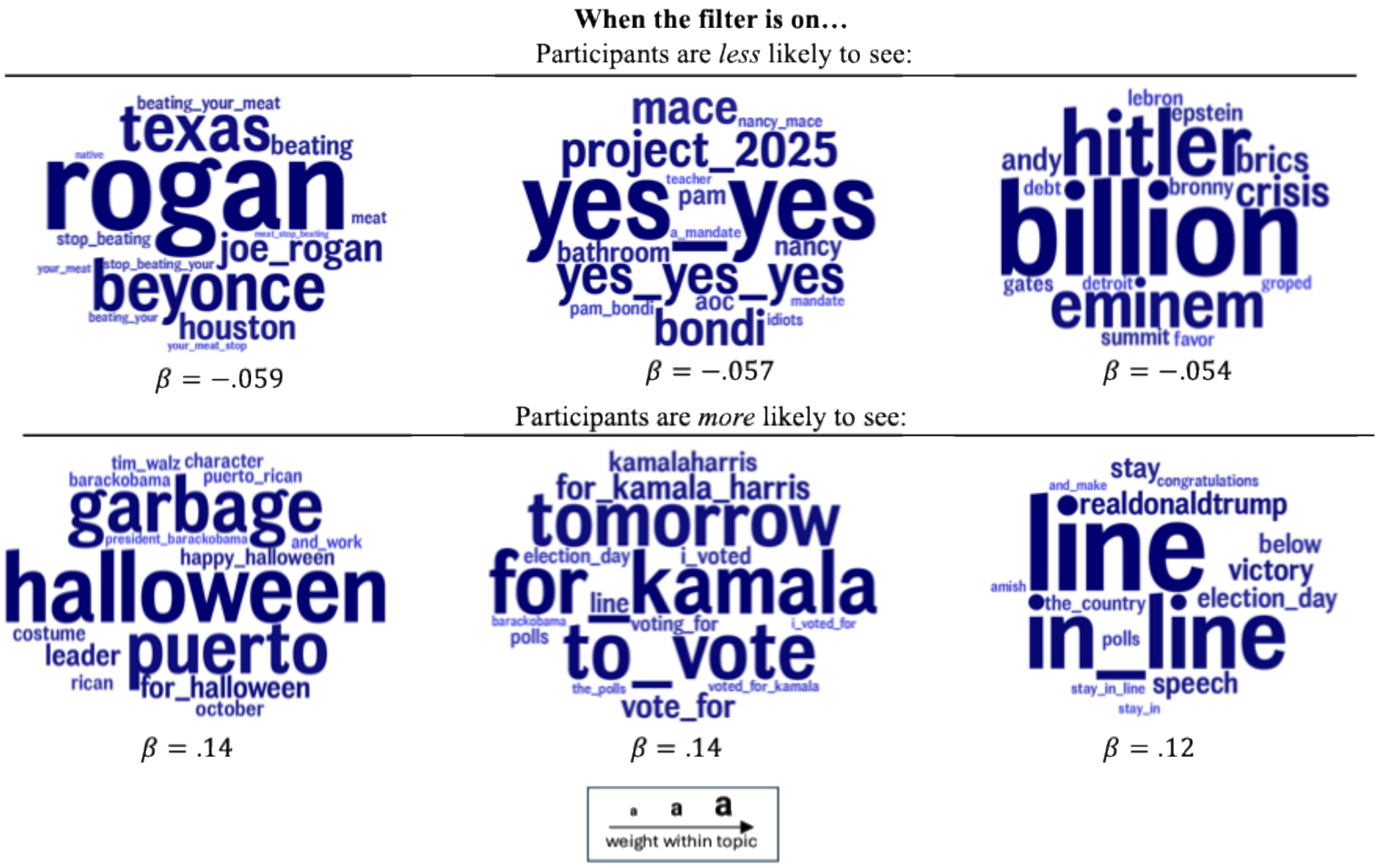

***Notes.*** *The size of the words within the table indicates the significance of each word within a given topic. The top panel displays topics participants were <u>less</u> likely to see during the days when the filter was on. The bottom panel displays topics participants were <u>more</u> likely to see during the days when the filter was on. All correlations presented in the table have been adjusted using the Benjamini-Hochberg procedure to correct for multiple comparisons.*

**Figure S9.** Showcases the topics significantly associated with the filter being on, controlling for age, gender, and political affiliation for Study 3.

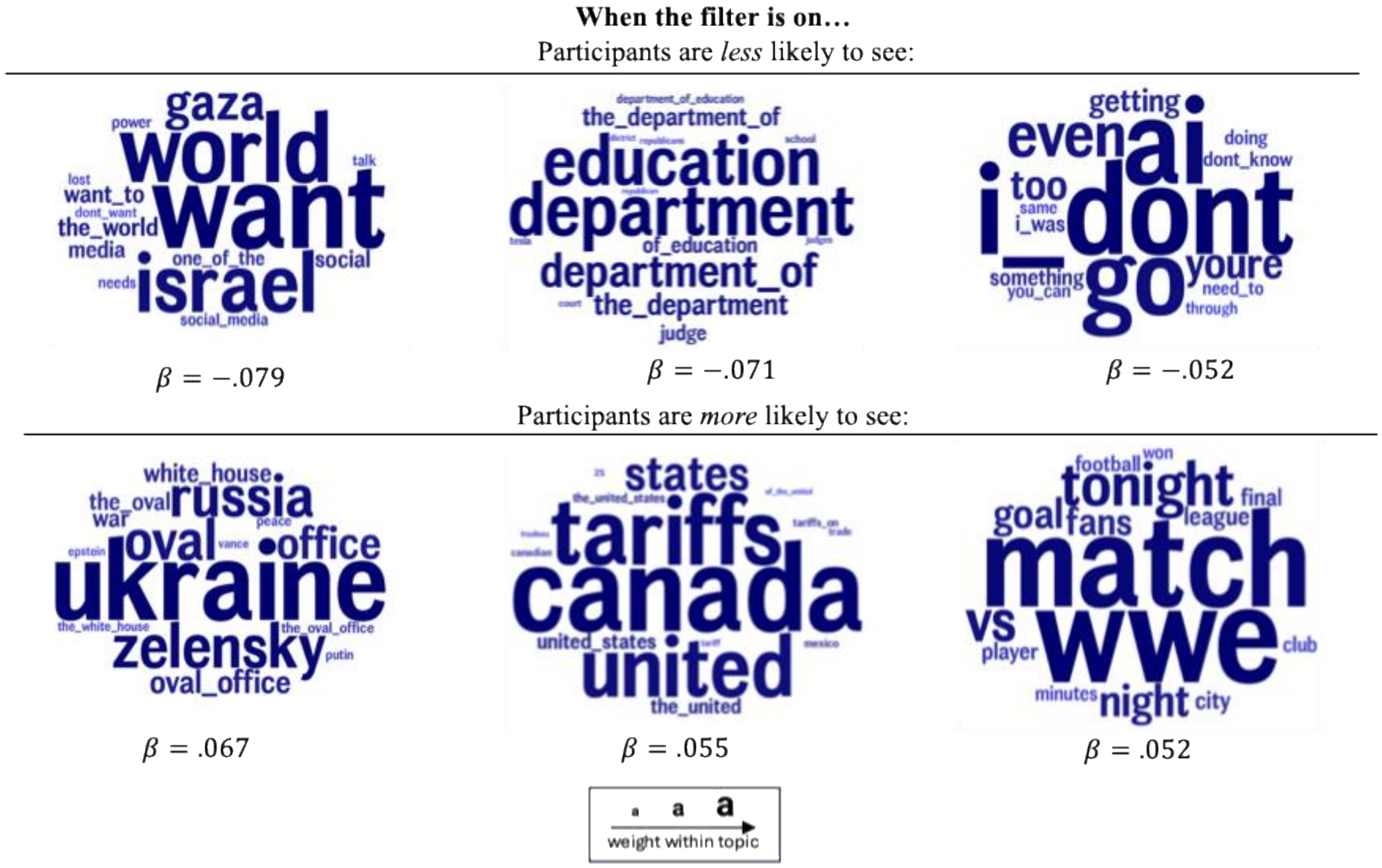

***Notes.*** *The size of the words within the table indicates the significance of each word within a given topic. The top panel displays topics participants were less likely to see during the days when the filter was on. The bottom panel displays topics participants were more likely to see during the days when the filter was on. All correlations presented in the table have been adjusted using the Benjamini-Hochberg procedure to correct for multiple comparisons.*

## S5.5 The Effect of the Filter on Engagement Outcomes in the Pooled Dataset

**Figure S10.** The effect of the filter on engagement outcomes in the pooled dataset

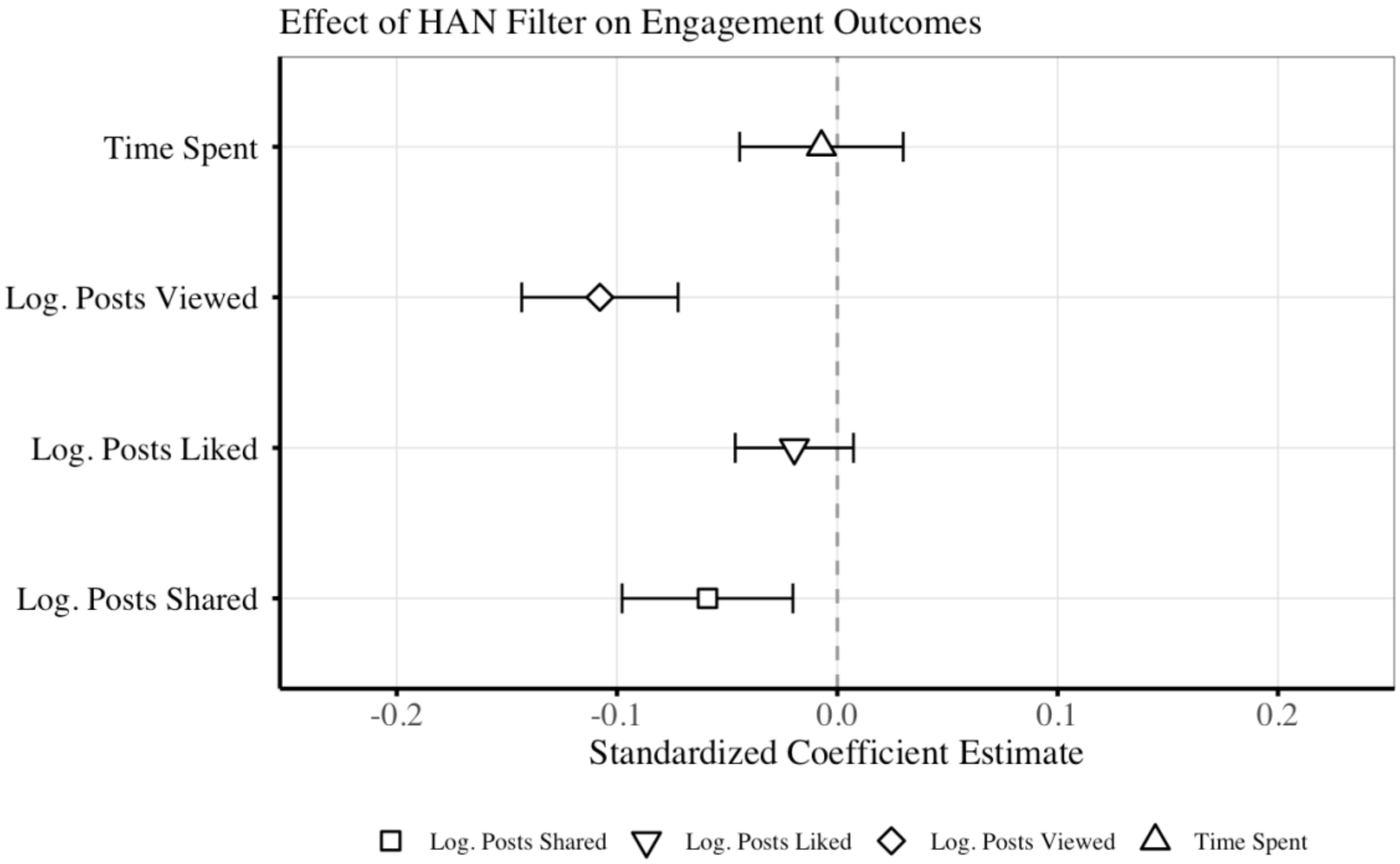

### S5.5.1 Three-Level Filter Model and Algorithmic Spillover Test

**Figure S11.** Three-Level Filter Model: Filter Effects on Well-Being Relative to the Filter-On Period

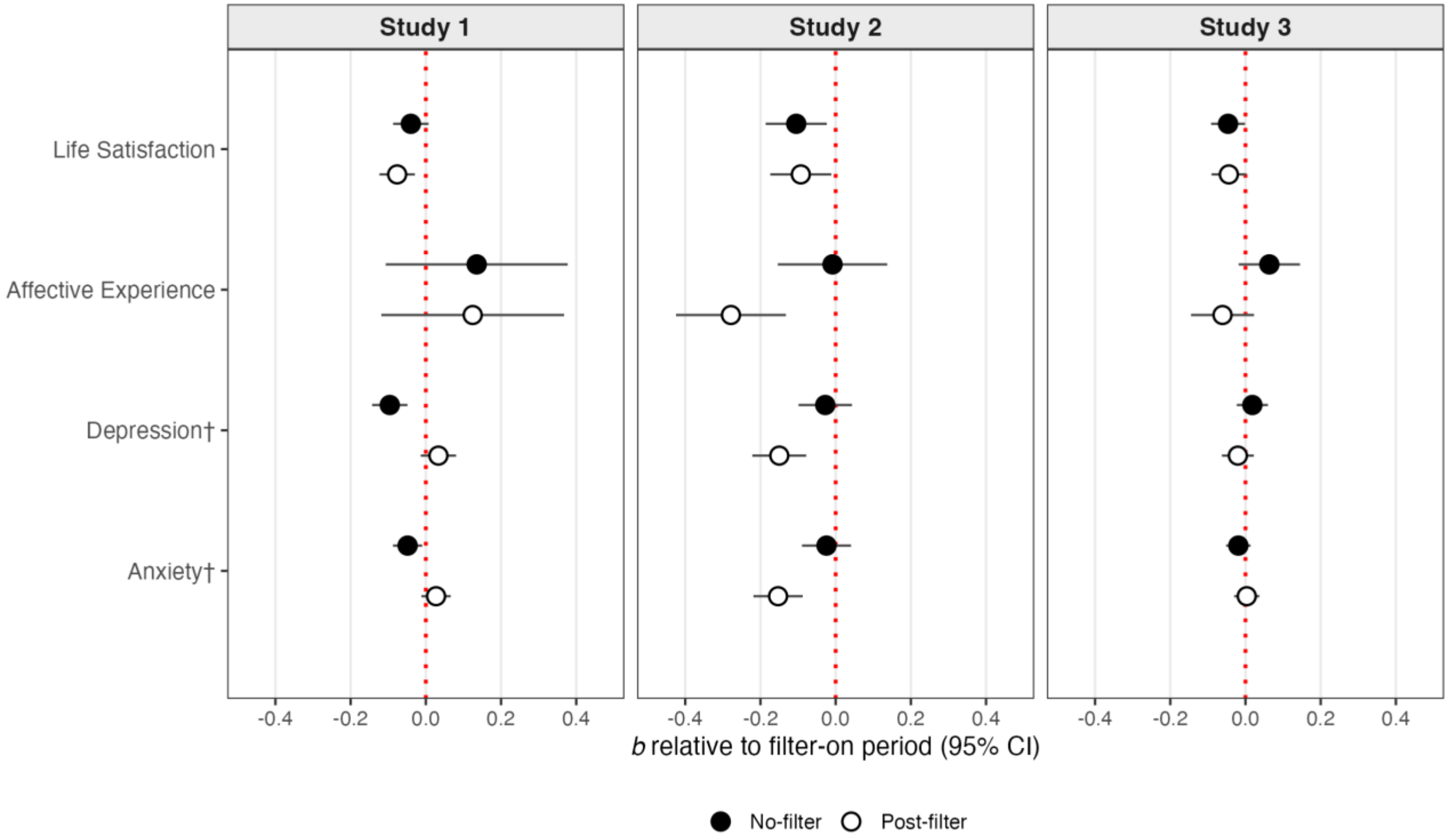

*Notes. Mixed-effects model coefficients estimating filter period effects on daily well-being, using the filter-on period as the reference level (red dotted line at zero; left = worse, right = better). Horizontal bars represent 95% confidence intervals. Depression (Dep) and Anxiety (Anx) Symptoms are sign-reversed so positive values consistently indicate improvement relative to filter-on. Models include random intercepts for participant and week, controlling for age, gender, political affiliation, Big Five, and baseline well-being.*

**Figure S12.** Study 2 Well-Being Trajectories Across Filter Periods by Political Party

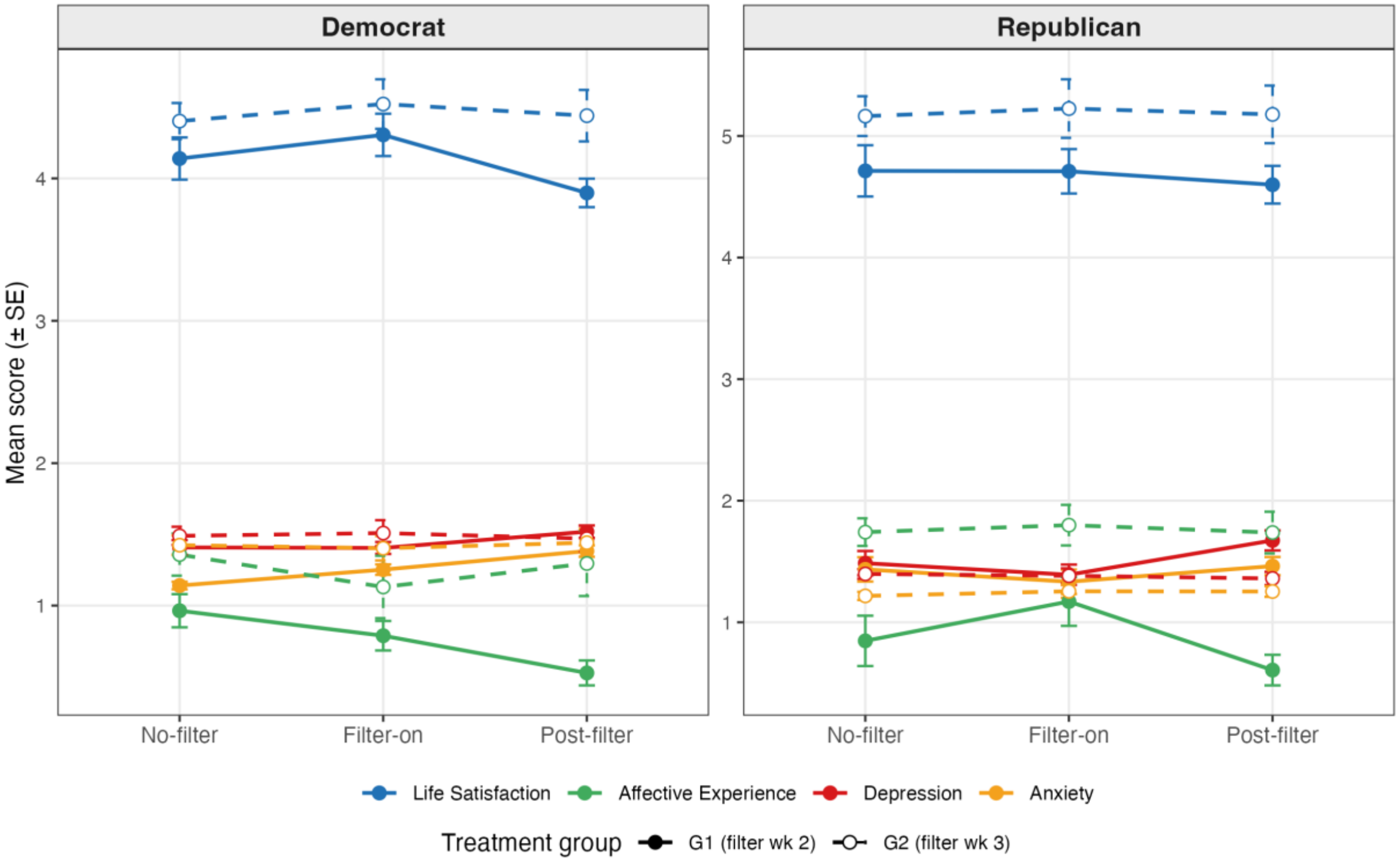

*Notes. Mean well-being outcomes (±1 SE) across three study periods (No Filter, Filter On, and Post-Filter) for Democrats and Republicans during the 2024 U.S. presidential election (Study 2; October to November). Line styles denote intervention timing: solid lines represent Group 1 (filter active in Week 2, Oct 28 – Nov 10, covering Election Day itself), while dashed lines represent Group 2 (filter active in Week 3, Nov 4 – Nov 17, covering the immediate post-election week). Colors indicate the specific outcome: Life Satisfaction (LS; blue, measured on a 1 to 7 scale), Affective Experience (AWB; green, positive minus negative affect), Depression symptoms (Dep; red), and Anxiety symptoms (Anx; orange). The sharp post-filter decline in affective experience among Group 1 Democrats reflects the fact that their filter was already deactivated by the time the election result became clear, leaving them exposed to the emotionally intense post-result week without the filter's protection. Group 2 Democrats, whose filter was still active during the days immediately following the election result and only deactivated one week later, showed no comparable decline. See Table S37 for full cell-level means and Section S2.2.15 for the substantive interpretation of these patterns.*

## S5.6 Testing Model Assumptions

**How to read the following figures:** Panel A (Posterior Predictive Check) compares the observed distribution of the outcome (green curve) to the distribution of model-predicted values (blue curves). Close alignment indicates the fitted model reproduces the marginal distribution of the data. Panel B (Linearity) plots residuals versus fitted values; a flat reference line suggests the additive; approximately linear mean structure is adequate. Panel C (Homogeneity of Variance) shows the scale–location plot of √|standardized residuals| versus fitted values; a flat band indicates constant error variance, whereas a trend signals heteroscedasticity. Panel D (Influential Observations) plots standardized residuals against leverage with Cook’s distance contours; points well inside the contours indicate no single case exerts undue influence. Panel E (Collinearity) reports VIFs for all predictors; values below the conventional thresholds (e.g., $<5$) indicate low multicollinearity. Panel F (Normality of Residuals) shows a Q–Q plot where points close to the reference line indicate approximate normality of residuals; modest tail deviations are expected. This analysis was done on the pooled data of Studies 1 – 3.

**Figure S13.** Testing assumptions for analyses examining the effects of the filter on life satisfaction using the pooled data.

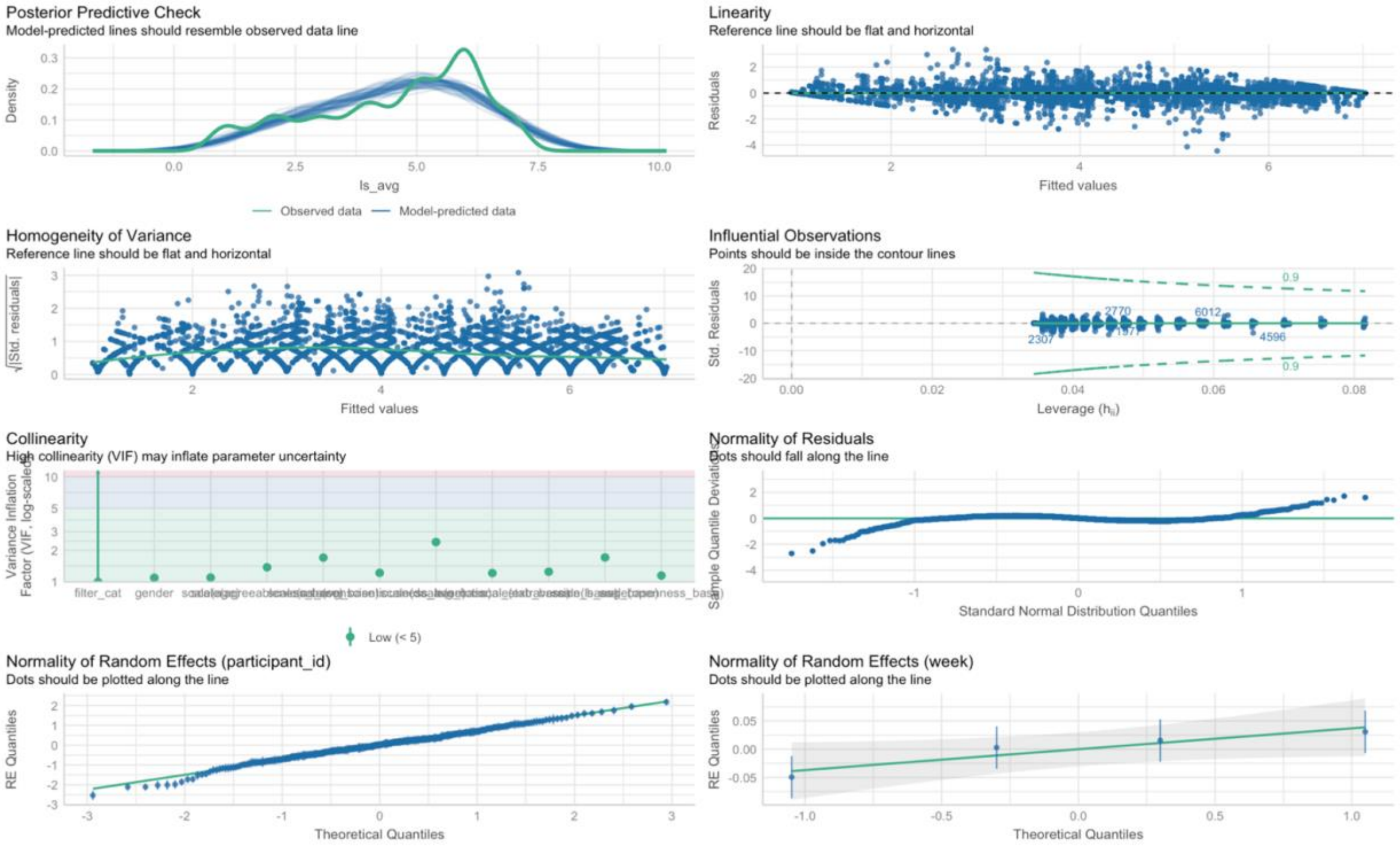

Notes. Panel A: Posterior predictive check. Panel B: Residuals vs. fitted (linearity). Panel C: Scale–location (homoscedasticity). Panel D: Residuals vs. leverage with Cook’s distance (influence). Panel E: Variance inflation factors (collinearity). Panel F: Q–Q plot of residuals (normality).

**Figure S14.** Testing assumptions for analyses examining the effect of the filter on affective experience using the pooled data.

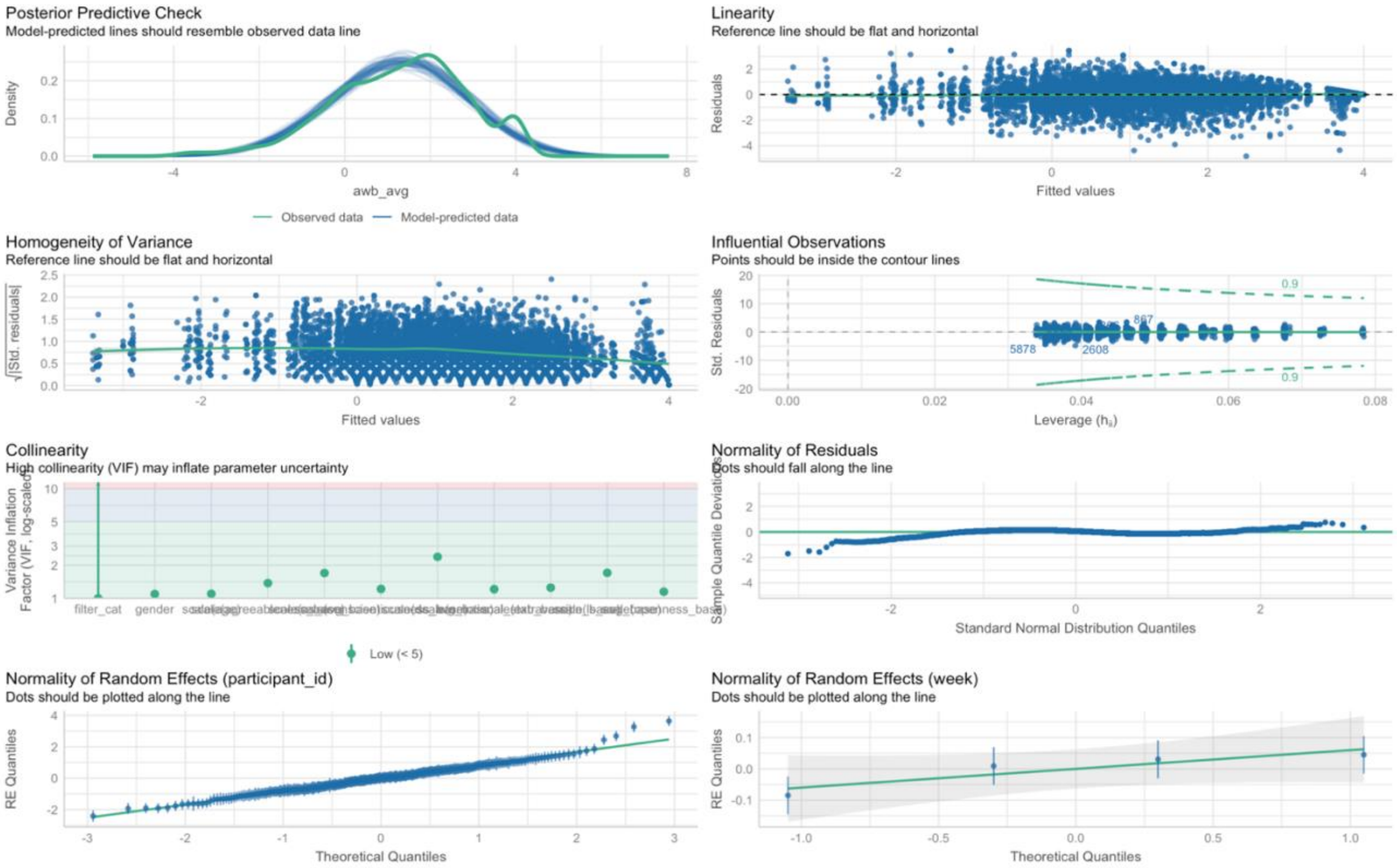

Notes. Panel A: Posterior predictive check. Panel B: Residuals vs. fitted (linearity). Panel C: Scale–location (homoscedasticity). Panel D: Residuals vs. leverage with Cook’s distance (influence). Panel E: Variance inflation factors (collinearity). Panel F: Q–Q plot of residuals (normality).

**Figure S15.** Testing assumptions for analyses examining the effects of the filter on depressive symptoms using the pooled data.

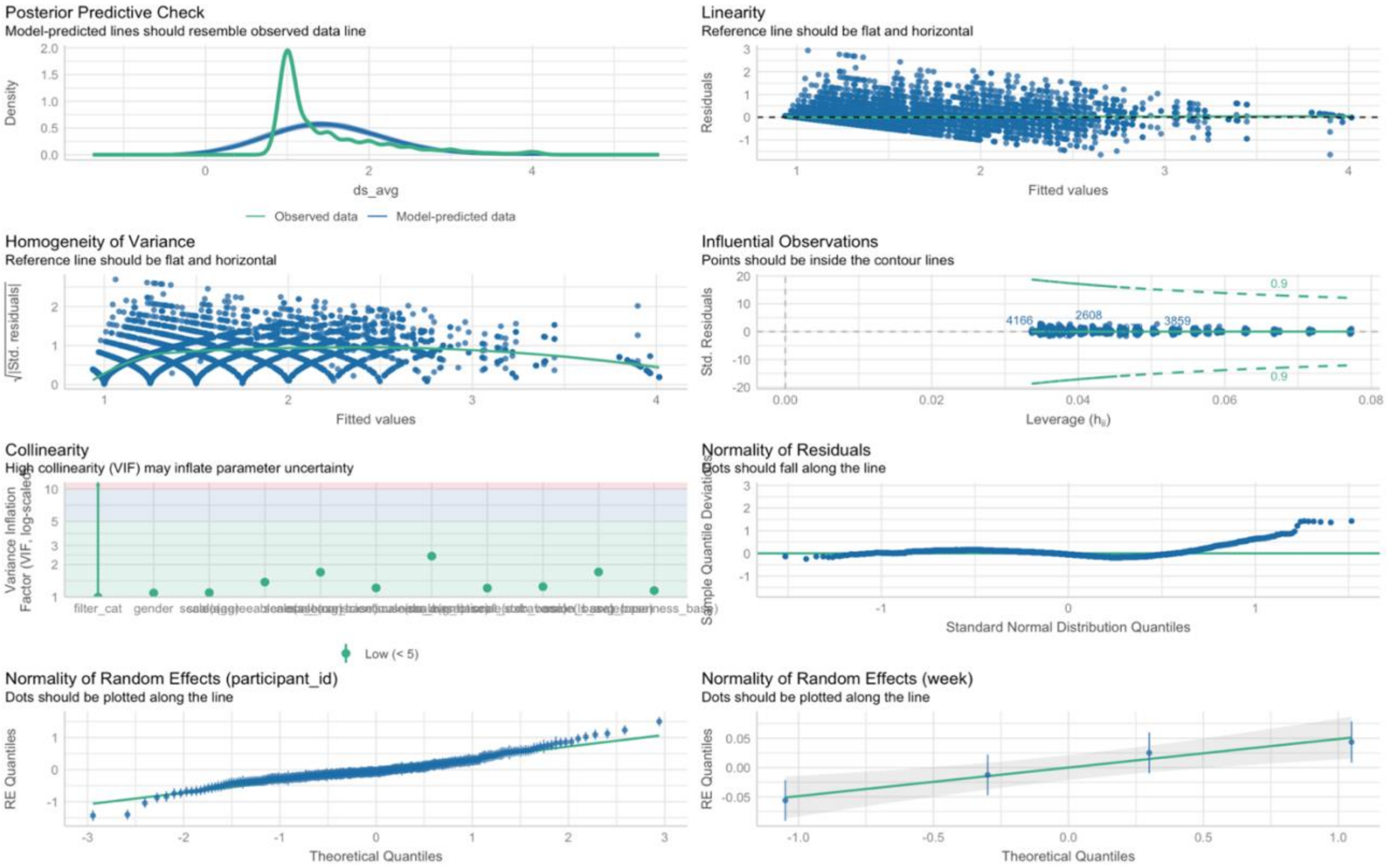

Notes. Panel A: Posterior predictive check. Panel B: Residuals vs. fitted (linearity). Panel C: Scale–location (homoscedasticity). Panel D: Residuals vs. leverage with Cook’s distance (influence). Panel E: Variance inflation factors (collinearity). Panel F: Q–Q plot of residuals (normality).

**Figure S16.** Testing assumptions for analyses of the effects of the filter on anxious symptoms using the pooled data.

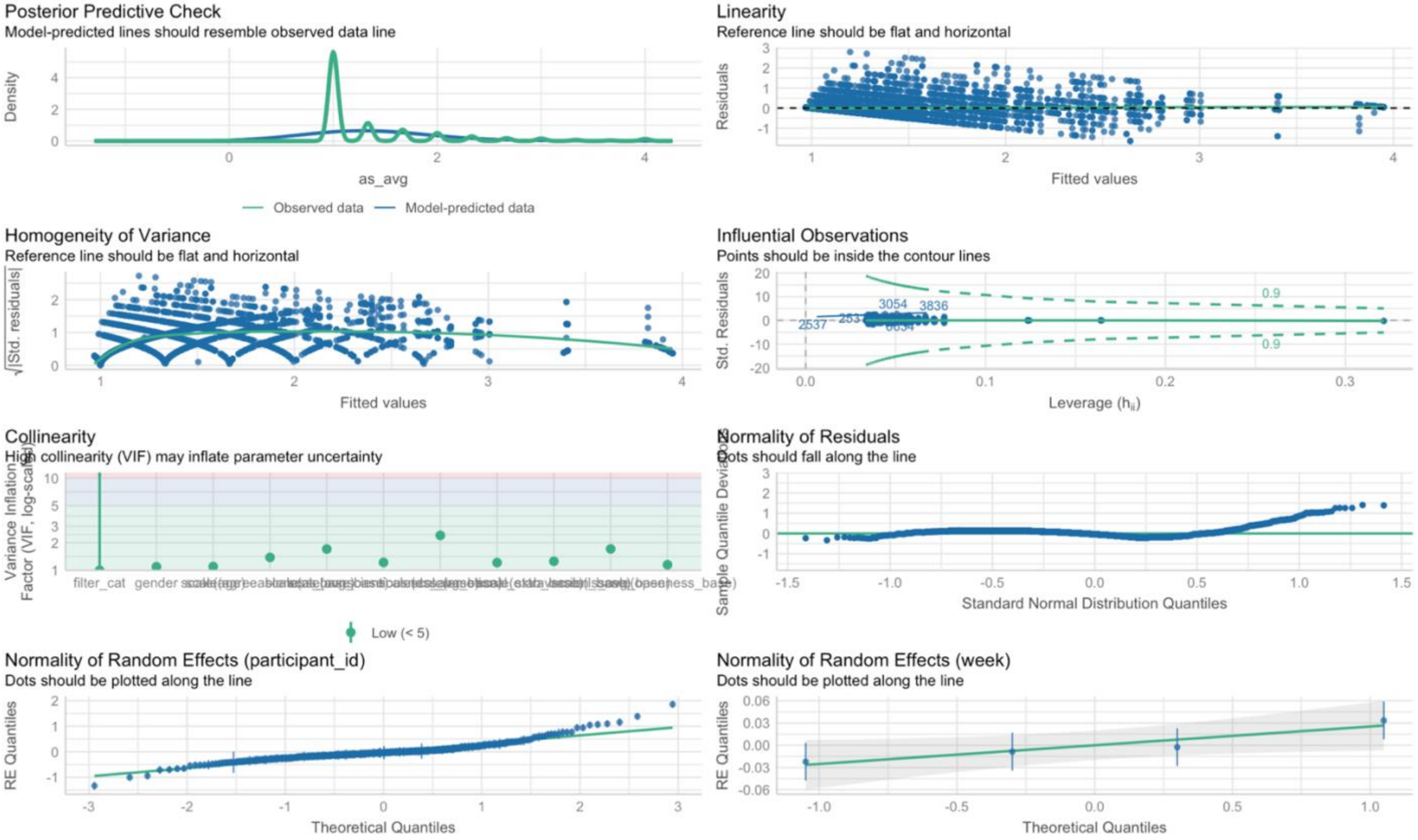

Notes. Panel A: Posterior predictive check. Panel B: Residuals vs. fitted (linearity). Panel C: Scale–location (homoscedasticity). Panel D: Residuals vs. leverage with Cook’s distance (influence). Panel E: Variance inflation factors (collinearity). Panel F: Q–Q plot of residuals (normality)

## S5.7 Participant Flow and Attrition Across Studies

**Figure S17.** Flowchart of participant screening, randomization, and retention across Studies 1–3.

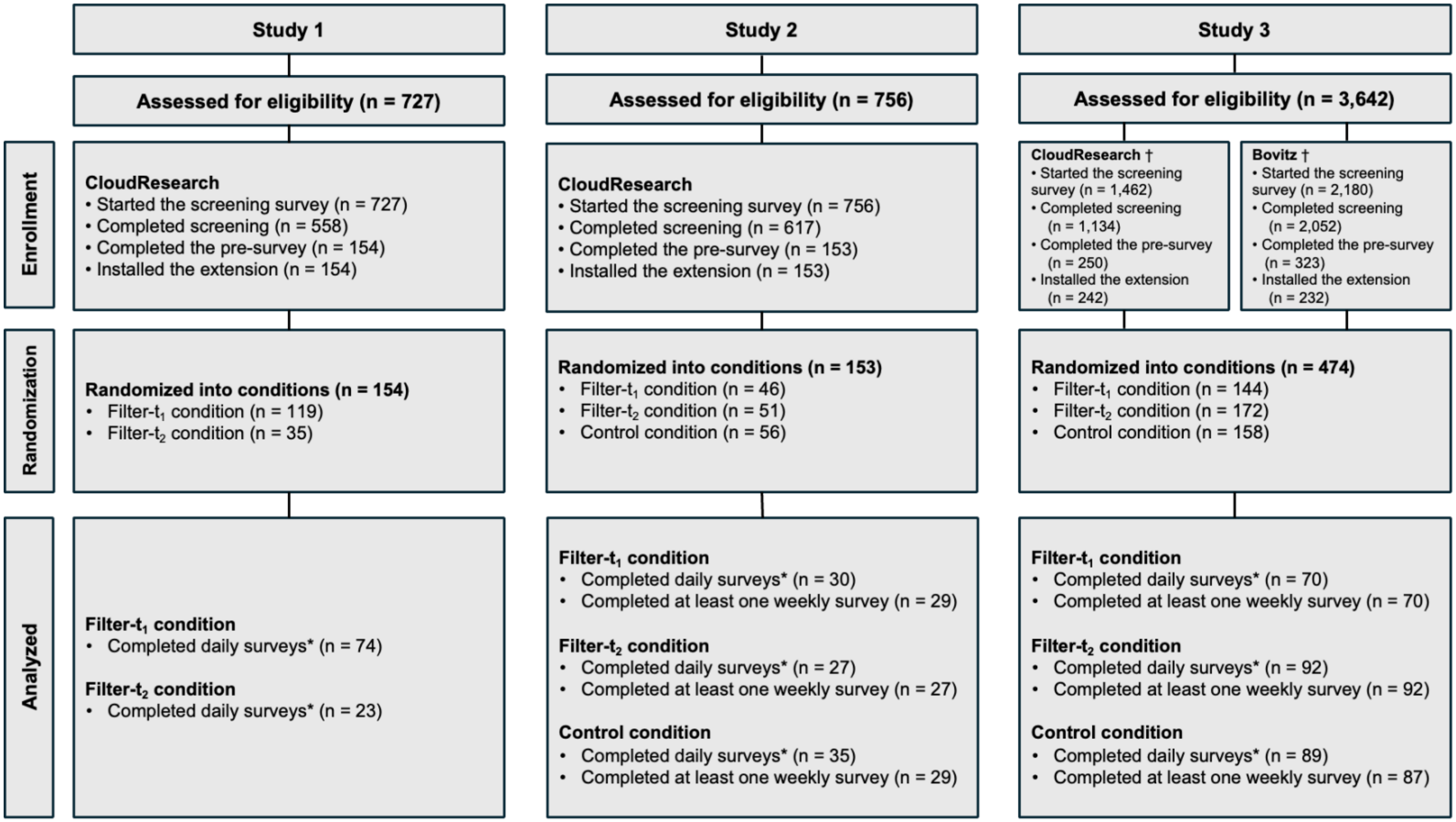

* Pre-registered exclusion criteria: Participants have not to logged into Twitter/X for four consecutive days or failed to complete four consecutive daily surveys

† The filter's effect on life satisfaction was nearly identical for both groups, so we collapsed the Bovitz and CloudResearch samples in the flowchart for simplicity.

# S6 Supplementary Tables

## S6.1 Detailed Sample Descriptions of Studies 1 - 3

**Table S1.** Sample description of Studies 1, 2, 3.

| Study | Variable | Category | N | % |
| --- | --- | --- | --- | --- |
| 1 | Age | 18–19 | 4 | 3.9 |
| 1 | Age | 20–29 | 32 | 31.4 |
| 1 | Age | 30–39 | 34 | 33.3 |
| 1 | Age | 40–49 | 17 | 16.7 |
| 1 | Age | 50–59 | 8 | 7.8 |
| 1 | Age | 60–69 | 2 | 2.0 |
| 1 | Age | 70–80 | 0 | 0.0 |
| 1 | Age | *NA* | 5 | 4.9 |
| 1 | Social status (ladder) | 1 | 1 | 1.0 |
| 1 | Social status (ladder) | 2 | 4 | 3.9 |
| 1 | Social status (ladder) | 3 | 25 | 24.5 |
| 1 | Social status (ladder) | 4 | 12 | 11.8 |
| 1 | Social status (ladder) | 5 | 10 | 9.8 |
| 1 | Social status (ladder) | 6 | 17 | 16.7 |
| 1 | Social status (ladder) | 7 | 19 | 18.6 |
| 1 | Social status (ladder) | 8 | 6 | 5.9 |
| 1 | Social status (ladder) | 9 | 2 | 2.0 |
| 1 | Social status (ladder) | 10 | 1 | 1.0 |
| 1 | Social status (ladder) | *NA* | 5 | 4.9 |
| 1 | Gender | Female | 35 | 34.3 |
| 1 | Gender | Male | 61 | 59.8 |
| 1 | Gender | Other | 6 | 5.9 |
| 1 | Family SES | Lower income | 14 | 13.7 |
| 1 | Family SES | Lower middle income | 17 | 16.7 |
| 1 | Family SES | Middle income | 30 | 29.4 |
| 1 | Family SES | Upper middle income | 31 | 30.4 |
| 1 | Family SES | Upper income | 4 | 3.9 |
| 1 | Family SES | Don’t know | 1 | 1.0 |
| 1 | Family SES | *NA* | 5 | 4.9 |
| 1 | SES composite | Lower income | 25 | 24.5 |
| 1 | SES composite | Lower middle income | 19 | 18.6 |
| 1 | SES composite | Middle income | 26 | 25.5 |
| 1 | SES composite | Upper middle income | 20 | 19.6 |
| 1 | SES composite | Upper income | 4 | 3.9 |
| 1 | SES composite | Don’t know | 3 | 2.9 |
| 1 | SES composite | *NA* | 5 | 4.9 |
| 1 | Family income | $0–$30,000 | 14 | 13.7 |
| 1 | Family income | $30,001–$60,000 | 26 | 25.5 |
| 1 | Family income | $60,001–$90,000 | 23 | 22.5 |
| 1 | Family income | $90,001–$120,000 | 19 | 18.6 |
| 1 | Family income | Over $120,000 | 15 | 14.7 |
| 1 | Family income | *NA* | 5 | 4.9 |
| 1 | Income | $0–$30,000 | 28 | 27.5 |
| 1 | Income | $60,001–$90,000 | 30 | 29.4 |
| 1 | Income | $90,001–$120,000 | 19 | 18.6 |
| 1 | Income | Over $120,000 | 10 | 9.8 |
| 1 | Income | *NA* | 15 | 14.7 |
| 1 | Race / Ethnicity | *NA* | 102 | 100.0 |
| 2 | Age | 10–19 | 1 | 1.1 |
| 2 | Age | 20–29 | 38 | 41.3 |
| 2 | Age | 30–39 | 28 | 30.4 |
| 2 | Age | 40–49 | 15 | 16.3 |
| 2 | Age | 50–59 | 5 | 5.4 |
| 2 | Age | 60–69 | 4 | 4.3 |
| 2 | Age | 70–80 | 1 | 1.1 |
| 2 | Social status (ladder) | 1 | 0 | 0.0 |
| 2 | Social status (ladder) | 2 | 5 | 5.4 |
| 2 | Social status (ladder) | 3 | 7 | 7.6 |
| 2 | Social status (ladder) | 4 | 16 | 17.4 |
| 2 | Social status (ladder) | 5 | 14 | 15.2 |
| 2 | Social status (ladder) | 6 | 27 | 29.3 |
| 2 | Social status (ladder) | 7 | 17 | 18.5 |
| 2 | Social status (ladder) | 8 | 5 | 5.4 |
| 2 | Social status (ladder) | 9 | 0 | 0.0 |
| 2 | Social status (ladder) | 10 | 0 | 0.0 |
| 2 | Social status (ladder) | *NA* | 1 | 1.1 |
| 2 | Gender | Female | 37 | 40.2 |
| 2 | Gender | Male | 54 | 58.7 |
| 2 | Gender | Other | 1 | 1.1 |
| 2 | Family SES | Lower income | 5 | 5.4 |
| 2 | Family SES | Lower middle income | 20 | 21.7 |
| 2 | Family SES | Middle income | 38 | 41.3 |
| 2 | Family SES | Upper middle income | 28 | 30.4 |
| 2 | Family SES | Upper income | 1 | 1.1 |
| 2 | SES composite | Lower income | 15 | 16.3 |
| 2 | SES composite | Lower middle income | 22 | 23.9 |
| 2 | SES composite | Middle income | 33 | 35.9 |
| 2 | SES composite | Upper middle income | 18 | 19.6 |
| 2 | SES composite | Upper income | 1 | 1.1 |
| 2 | SES composite | Don’t know | 3 | 3.3 |
| 2 | Family income | $0–$30,000 | 7 | 7.6 |
| 2 | Family income | $30,001–$60,000 | 27 | 29.3 |
| 2 | Family income | $60,001–$90,000 | 24 | 26.1 |
| 2 | Family income | $90,001–$120,000 | 20 | 21.7 |
| 2 | Family income | Over $120,000 | 14 | 15.2 |
| 2 | Income | $0–$30,000 | 28 | 30.4 |
| 2 | Income | $60,001–$90,000 | 25 | 27.2 |
| 2 | Income | $90,001–$120,000 | 29 | 31.5 |
| 2 | Income | Over $120,000 | 6 | 6.5 |
| 2 | Income | *NA* | 4 | 4.3 |
| 2 | Race / Ethnicity | European American | 50 | 54.3 |
| 2 | Race / Ethnicity | Latino American | 1 | 1.1 |
| 2 | Race / Ethnicity | African American | 26 | 28.3 |
| 2 | Race / Ethnicity | East Asian American | 5 | 5.4 |
| 2 | Race / Ethnicity | Southeast Asian American | 3 | 3.3 |
| 2 | Race / Ethnicity | South Asian American | 2 | 2.2 |
| 2 | Race / Ethnicity | *NA* | 5 | 5.4 |
| 2 | Political party | Democrat | 64 | 69.6 |
| 2 | Political party | Republican | 28 | 30.4 |
| 3 | Age | 18–19 | 6 | 2.8 |
| 3 | Age | 20–29 | 54 | 24.9 |
| 3 | Age | 30–39 | 81 | 37.3 |
| 3 | Age | 40–49 | 43 | 19.8 |
| 3 | Age | 50–59 | 21 | 9.7 |
| 3 | Age | 60–69 | 8 | 3.7 |
| 3 | Age | 70–80 | 3 | 1.4 |
| 3 | Age | *NA* | 1 | 0.5 |
| 3 | Social status (ladder) | 1 | 2 | 0.9 |
| 3 | Social status (ladder) | 2 | 6 | 2.8 |
| 3 | Social status (ladder) | 3 | 19 | 8.8 |
| 3 | Social status (ladder) | 4 | 37 | 17.1 |
| 3 | Social status (ladder) | 5 | 37 | 17.1 |
| 3 | Social status (ladder) | 6 | 48 | 22.1 |
| 3 | Social status (ladder) | 7 | 33 | 15.2 |
| 3 | Social status (ladder) | 8 | 20 | 9.2 |
| 3 | Social status (ladder) | 9 | 8 | 3.7 |
| 3 | Social status (ladder) | 10 | 7 | 3.2 |
| 3 | Gender | Female | 78 | 35.9 |
| 3 | Gender | Male | 137 | 63.1 |
| 3 | Gender | Other | 2 | 0.9 |
| 3 | Family SES | Lower income | 21 | 9.7 |
| 3 | Family SES | Lower middle income | 37 | 17.1 |
| 3 | Family SES | Middle income | 90 | 41.5 |
| 3 | Family SES | Upper middle income | 60 | 27.6 |
| 3 | Family SES | Upper income | 7 | 3.2 |
| 3 | Family SES | Don’t know | 1 | 0.5 |
| 3 | Family SES | *NA* | 1 | 0.5 |
| 3 | SES composite | Lower income | 45 | 20.7 |
| 3 | SES composite | Lower middle income | 39 | 18.0 |
| 3 | SES composite | Middle income | 77 | 35.5 |
| 3 | SES composite | Upper middle income | 45 | 20.7 |
| 3 | SES composite | Upper income | 9 | 4.1 |
| 3 | SES composite | Don’t know | 1 | 0.5 |
| 3 | SES composite | *NA* | 1 | 0.5 |
| 3 | Family income | $0–$30,000 | 28 | 12.9 |
| 3 | Family income | $30,001–$60,000 | 49 | 22.6 |
| 3 | Family income | $60,001–$90,000 | 51 | 23.5 |
| 3 | Family income | $90,001–$120,000 | 44 | 20.3 |
| 3 | Family income | Over $120,000 | 44 | 20.3 |
| 3 | Family income | *NA* | 1 | 0.5 |
| 3 | Income | $0–$30,000 | 64 | 29.5 |
| 3 | Income | $60,001–$90,000 | 49 | 22.6 |
| 3 | Income | $90,001–$120,000 | 59 | 27.2 |
| 3 | Income | Over $120,000 | 24 | 11.1 |
| 3 | Income | *NA* | 21 | 9.7 |
| 3 | Race / Ethnicity | European American | 132 | 60.8 |
| 3 | Race / Ethnicity | Latino American | 20 | 9.2 |
| 3 | Race / Ethnicity | African American | 30 | 13.8 |
| 3 | Race / Ethnicity | East Asian American | 7 | 3.2 |
| 3 | Race / Ethnicity | Southeast Asian American | 2 | 0.9 |
| 3 | Race / Ethnicity | South Asian American | 2 | 0.9 |
| 3 | Race / Ethnicity | *NA* | 24 | 11.1 |
| 3 | Political party | Democrat | 114 | 52.5 |
| 3 | Political party | Independent | 3 | 1.4 |
| 3 | Political party | Republican | 100 | 46.0 |

## S6.2 Events That Occurred During Studies

To contextualize participants’ exposure during the field experiments, we compiled timelines of major political, cultural, and scientific events that coincided with each study period (Table S2 - S4). Events were first identified through a combination of contemporaneous news outlets (New York Times, Washington Post, BBC News, CNN), official event calendars (e.g., U.S. federal holiday listings, sporting organizations), and curated timelines such as Wikipedia’s “2025 in the United States” and “2025 in science.” We then supplemented this list using natural language processing (NLP) analyses of participants’ feed content to identify additional topics and events that received significant coverage during the study period (see Figure S7 - 9). The aim was not to create an exhaustive record of all events, but to highlight salient moments likely to have shaped participants’ social media feeds and news environments.

For Study 1 (June 3rd and July $8^{th}$, September 2nd and October 6th, 2024.) and Study 3 (Jan 5–Mar 30), the timeline includes U.S. and international politics, cultural holidays, major sporting events, and scientific milestones. For Study 2 (Oct 21–Nov 24), the list is anchored around the U.S. presidential election and associated events but also includes other events. The staggered experimental design distributed exposure to these events across conditions, helping ensure that results were not driven by a single coinciding event.

**Table S2.** Events coinciding with Study 1 (Study time June $3^{rd}$ – October $6^{th}$, 2024).

| **Dates** | **Key Events** |
| --- | --- |
| June 1–2 | Start of Pride Month; French Open continues in Paris; Atlantic hurricane season officially begins |
| June 3–9 | **Participant recruitment begins (June 3)**; Apple Worldwide Developers Conference (June 3–7); D-Day 80th anniversary commemorations (June 6) |
| June 10–16 | G7 Summit in Apulia, Italy (June 13–15); NBA Finals and Stanley Cup Finals; Eid al-Adha preparations begin |
| June 17–23 | Juneteenth (June 19); U.S. presidential campaign debates and state primaries continue; Summer solstice (June 20); Glastonbury Festival (June 26–30) |
| June 24–30 | Wimbledon Championships begin (June 24); NASA’s Europa Clipper preparations announced; ongoing conflict updates in Gaza and Ukraine |
| July 1–7 | Canada Day (July 1); Fourth of July celebrations in the U.S.; NATO summit in Washington D.C. (July 9–11) announced; Hurricane Beryl makes landfall in the Caribbean |
| July 8–14 | End of Study 1 (July 8); Wimbledon finals; release of U.N. climate impact report; global attention on AI regulation following EU vote |
| Sept 1–7 | Labor Day (Sept 2); Back-to-school season; U.S. presidential campaign events; U.S. Open Tennis Championships continue |
| Sept 8–14 | Apple iPhone launch event; major protests in Germany over climate policy; NFL season opener (Sept 8) |
| Sept 15–21 | United Nations General Assembly (Sept 17–24); global climate strikes; Japan–South Korea diplomatic summit |
| Sept 22–30 | Autumn equinox (Sept 22); Nobel Prize nominations close; hurricane season peaks; U.S. inflation data release |
| Oct 1–6 | **Participant recruitment ends (Oct 6)**; Nobel Prize announcements (beginning Oct 7); Israeli–Lebanese border tensions escalate; MLB postseason begins |

**Table S3.** Events coinciding with Study 2 (Study time Oct. $21^{st}$ – Nov. $24^{th}$, 2024).

| **Dates** | **Key Events** |
| --- | --- |
| Oct 21–27 | **Participant recruitment begins (Oct 21)**; UN Day (Oct 24); U.S. presidential debates (Oct 22, Oct 29); MLB World Series begins (Oct 25) |
| Oct 28–31 | Halloween (Oct 31); Ongoing MLB World Series; U.S. presidential campaign in final stretch |
| Nov 1–3 | All Saints’ Day (Nov 1); New York City Marathon (Nov 3) |
| Nov 4–10 | U.S. Election Day (Nov 5); Diwali (Nov 7); Veterans Day observed Nov 11 (adjacent) |
| Nov 11–17 | Veterans Day (Nov 11); COP29 UN Climate Conference begins (Nov 11–22, Baku, Azerbaijan) |
| Nov 18–24 | Thanksgiving (Nov 28, outside range but context); Black Friday buildup; **Participant recruitment ends (Nov 24)** |

**Table S4.** Events coinciding with Study 3 (Study time Jan $5^{th}$ – March $30^{th}$, 2024).

| Dates | Key Events |
| --- | --- |
| Jan 1–4 | U.S. presidential inauguration (Jan 1); NATO mission launch to aid Ukraine |
| Jan 5–11 | **Participant recruitment begins (Jan 5)**; CES Expo in Las Vegas (Jan 5–10); Gas station explosion in Yemen (Jan 11) |
| Jan 12–18 | Croatian presidential election (Jan 12); Comet G3 perihelion (Jan 13); Handball World Championship begins (Jan 14–Feb 2); Israel–Hamas ceasefire (Jan 15–19) |
| Jan 19–25 | Winter World University Games in Turin (Jan 13–23); Artificial womb created in marsupials (Jan 15); Martin Luther King Jr. Day (Jan 20) |
| Jan 26–31 | NFL Playoffs; College Football Playoff National Championship; Lunar New Year (Jan 29) |
| Feb 1–7 | German federal election; Russia–Ukraine war anniversary; NASA SPHEREx launch; Super Bowl LIX (Feb 9, New Orleans); 67th Grammy Awards |
| Feb 8–14 | Asian Winter Games in Harbin (Feb 7–14); Munich Security Conference (Feb 14–16); Groundhog Day (Feb 2); Valentine’s Day (Feb 14) |
| Feb 15–21 | Daytona 500 (Feb 16); Presidents’ Day (Feb 17) |
| Feb 22–28 | K-12/university winter breaks (varies by region) |
| Mar 1–7 | EU defense meeting; Gaza reconstruction summit; China’s National People’s Congress; Women’s History Month begins |
| Mar 8–14 | International Women’s Day (Mar 8); Moon landing (Blue Ghost Mission 1, Mar 2); Super-solid light created (Mar 5); Daylight Saving Time begins (Mar 9); Pi Day (Mar 14) |
| Mar 15–21 | St. Patrick’s Day (Mar 17); Spring equinox (Mar 20); 128 new moons of Saturn discovered (Mar 11); Exoplanets around Barnard’s Star (Mar 11) |
| Mar 22–28 | Cryo-EM image of PINK1 proteins (Mar 13); Oxygen found in galaxy JADES-GS-z14-0 (Mar 20); Aurora on Neptune (Mar 26); NCAA March Madness (mid-late March) |
| Mar 29–30 | Partial solar eclipse (Mar 29); Earth Hour (Mar 29, 8:30–9:30 pm local time); **Participant recruitment ends (Mar 30)** |

## S6.3 Summary Statistics

To contextualize our findings, we report the number of observations for the main variables used in the manuscript. Specifically, we provide counts for baseline measures (e.g., life satisfaction, affect, depressive symptoms), personality traits, and daily outcome variables. Because some measures are collected once per participant (e.g., baseline, personality) while others are collected repeatedly (e.g., daily outcomes), we also distinguish between participant-level counts and observation-level counts. In addition, we present daily outcomes separately by experimental condition (treatment vs. control) to illustrate the balance of observations across groups.

### S6.3.1 Means and Standard Deviation in Baseline Survey Items

**Table S5.** Baseline Big Five personality measures of Studies 1 – 3.

| Personality Traits | | | | |
| --- | --- | --- | --- | --- |
| Study | Outcome | $N$ | $M$ | $SD$ |
| 1 | Agreeableness | 97 | 4.22 | 0.9 |
| 1 | Conscientiousness | 97 | 3.96 | 0.79 |
| 1 | Emotional stability | 97 | 4.39 | 0.73 |
| 1 | Extraversion | 97 | 4.42 | 0.99 |
| 1 | Openness | 97 | 4.04 | 0.88 |
| 2 | Agreeableness | 92 | 4.26 | 0.89 |
| 2 | Conscientiousness | 92 | 3.93 | 0.69 |
| 2 | Emotional stability | 92 | 4.38 | 0.77 |
| 2 | Extraversion | 92 | 4.4 | 0.95 |
| 2 | Openness | 92 | 4.07 | 0.88 |
| 3 | Agreeableness | 217 | 4.41 | 1.02 |
| 3 | Conscientiousness | 217 | 4.13 | 0.9 |
| 3 | Emotional stability | 217 | 4.31 | 0.98 |
| 3 | Extraversion | 217 | 4.64 | 1.08 |
| 3 | Openness | 217 | 4.2 | 0.93 |

**Table S6.** Baseline well-being and mental health outcome measures of Study 1 – 3.

| Baseline Survey | | | | |
| --- | --- | --- | --- | --- |
| Study | Outcome | $N$ | $M$ | $SD$ |
| 1 | Actual Negative | 97 | 2.24 | 0.73 |
| 1 | Actual Positive | 97 | 3.08 | 0.83 |
| 1 | Anxiety symptoms | 97 | 2.31 | 0.59 |
| 1 | Depressive symptoms | 97 | 0.93 | 0.65 |
| 1 | Ideal Negative | 97 | 1.3 | 0.52 |
| 1 | Ideal Positive | 97 | 4.1 | 0.52 |
| 1 | Life satisfaction | 97 | 3.63 | 1.72 |
| 2 | Actual Negative | 92 | 2.14 | 0.85 |
| 2 | Actual Positive | 92 | 3.14 | 0.76 |
| 2 | Anxiety symptoms | 92 | 2.44 | 0.8 |
| 2 | Depressive symptoms | 92 | 0.82 | 0.65 |
| 2 | Ideal Negative | 92 | 1.33 | 0.46 |
| 2 | Ideal Positive | 92 | 4.03 | 0.67 |
| 2 | Life satisfaction | 92 | 4.27 | 1.59 |
| 3 | Actual Negative | 217 | 2.09 | 0.73 |
| 3 | Actual Positive | 217 | 3.22 | 0.8 |
| 3 | Anxiety symptoms | 217 | 2.45 | 0.86 |
| 3 | Depressive symptoms | 217 | 0.77 | 0.59 |
| 3 | Ideal Negative | 217 | 1.36 | 0.62 |
| 3 | Ideal Positive | 217 | 4.1 | 0.61 |
| 3 | Life satisfaction | 217 | 4.34 | 1.49 |

### S6.3.2 Means and Standard Deviation in Daily Survey Items

**Table S7.** Daily well-being and mental health outcomes measures of Studies 1 – 3.

| Daily Survey | | | | |
|---|---|---|---|---|
| Study | Outcome | $N$ | $M$ | $SD$ |
| 1 | Life satisfaction | 2212 | 4.39 | 1.77 |
| 1 | Affective experience | 2180 | 1.33 | 1.62 |
| 1 | Anxiety symptoms | 2340 | 1.36 | 0.62 |
| 1 | Depressive symptoms | 2340 | 1.56 | 0.72 |
| 2 | Affective experience | 2213 | 1.1 | 1.61 |
| 2 | Anxiety symptoms | 2189 | 1.39 | 0.71 |
| 2 | Depressive symptoms | 2210 | 1.51 | 0.75 |
| 3 | Life satisfaction | 2212 | 4.39 | 1.77 |
| 3 | Affective experience | 5242 | 1.38 | 1.51 |
| 3 | Anxiety symptoms | 5194 | 1.33 | 0.58 |
| 3 | Depressive symptoms | 5234 | 1.48 | 0.66 |
| 3 | Life satisfaction | 5242 | 4.66 | 1.66 |

Note. Affective experience = actual positive minus actual negative affect.

**Table S8.** Daily well-being and mental health outcome measures in Studies 1 – 3, reported separately for days with the filter on versus days without the filter.

| Daily Survey | | | | | |
|---|---|---|---|---|---|
| Study | Filter on/off | Outcome | $N$ | $M$ | $SD$ |
| 1 | Off | Affective experience | 1191 | 1.36 | 1.57 |
| 1 | On | Affective experience | 769 | 1.28 | 1.69 |
| 1 | Off | Anxiety symptoms | 1423 | 1.36 | 0.62 |
| 1 | On | Anxiety symptoms | 917 | 1.36 | 0.64 |
| 1 | Off | Depressive symptoms | 1423 | 1.56 | 0.72 |
| 1 | On | Depressive symptoms | 917 | 1.56 | 0.72 |
| 1 | Off | Life satisfaction | 1423 | 3.98 | 1.85 |
| 1 | On | Life satisfaction | 917 | 4.04 | 1.85 |
| 2 | Off | Affective experience | 1879 | 1.09 | 1.62 |
| 2 | On | Affective experience | 334 | 1.12 | 1.53 |
| 2 | Off | Anxiety symptoms | 1861 | 1.40 | 0.73 |
| 2 | On | Anxiety symptoms | 328 | 1.30 | 0.55 |
| 2 | Off | Depressive symptoms | 1877 | 1.53 | 0.77 |
| 2 | On | Depressive symptoms | 333 | 1.42 | 0.60 |
| 2 | Off | Life satisfaction | 1878 | 4.35 | 1.78 |
| 2 | On | Life satisfaction | 334 | 4.59 | 1.75 |
| 3 | Off | Affective experience | 4395 | 1.37 | 1.50 |
| 3 | On | Affective experience | 847 | 1.39 | 1.53 |
| 3 | Off | Anxiety symptoms | 4362 | 1.33 | 0.57 |
| 3 | On | Anxiety symptoms | 832 | 1.33 | 0.60 |
| 3 | Off | Depressive symptoms | 4388 | 1.48 | 0.66 |
| 3 | On | Depressive symptoms | 846 | 1.47 | 0.66 |
| 3 | Off | Life satisfaction | 4395 | 4.63 | 1.68 |
| 3 | On | Life satisfaction | 847 | 4.77 | 1.54 |

### S6.3.3 Internal Consistency for Baseline Measures

**Table S9.** Cronbach’s Alpha for baseline well-being and mental health measures of Studies 1 – 3

| Scale | No. items | Cronbach’s Alpha | Study |
| --- | --- | --- | --- |
| Life Satisfaction | 5 | 0.94 | 1 |
| Depressive symptoms | 20 | 0.94 | 1 |
| Anxiety symptoms | 20 | 0.59 | 1 |
| Affective Experience (Positive) | 9 | 0.94 | 1 |
| Affective Experience (Negative) | 9 | 0.89 | 1 |
| Life Satisfaction | 5 | 0.93 | 2 |
| Depressive symptoms | 20 | 0.95 | 2 |
| Anxiety symptoms | 20 | 0.76 | 2 |
| Affective Experience (Positive) | 9 | 0.92 | 2 |
| Affective Experience (Negative) | 9 | 0.93 | 2 |
| Life Satisfaction | 5 | 0.93 | 3 |
| Depressive symptoms | 20 | 0.93 | 3 |
| Anxiety symptoms | 20 | 0.78 | 3 |
| Affective Experience (Positive) | 9 | 0.92 | 3 |
| Affective Experience (Negative) | 9 | 0.90 | 3 |

**Table S10.** Mean Cronbach’s Alpha for baseline well-being and mental health measures across all studies

| Scale | No. items | Cronbach’s Alpha |
| --- | --- | --- |
| Life Satisfaction | 5 | 0.94 |
| Depressive symptoms | 20 | 0.94 |
| Anxiety symptoms | 20 | 0.75 |
| Affective Experience (Positive) | 9 | 0.93 |
| Affective Experience (Negative) | 9 | 0.91 |

**Table S11.** Correlations of baseline personality trait items of Studies 1 – 3

| Scale | Pearson’s r | Spearman’s rho | Study |
| --- | --- | --- | --- |
| Extraversion | 0.48 | 0.65 | 1 |
| Agreeableness | 0.28 | 0.44 | 1 |
| Conscientiousness | 0.63 | 0.77 | 1 |
| Emotional Stability | 0.72 | 0.84 | 1 |
| Openness | 0.40 | 0.57 | 1 |
| Extraversion | 0.54 | 0.70 | 2 |
| Agreeableness | 0.33 | 0.50 | 2 |
| Conscientiousness | 0.65 | 0.79 | 2 |
| Emotional Stability | 0.65 | 0.79 | 2 |
| Openness | 0.34 | 0.50 | 2 |
| Extraversion | 0.45 | 0.62 | 3 |
| Agreeableness | 0.25 | 0.40 | 3 |
| Conscientiousness | 0.41 | 0.58 | 3 |
| Emotional Stability | 0.47 | 0.64 | 3 |
| Openness | 0.30 | 0.46 | 3 |

*Note*. These correlations serve as internal consistency estimates since there were only two items per trait.

**Table S12.** Average Correlations of baseline personality trait items across all studies

| Scale | Pearson’s r | Spearman’s rho |
| --- | --- | --- |
| Extraversion | 0.48 | 0.65 |
| Agreeableness | 0.27 | 0.43 |
| Conscientiousness | 0.51 | 0.68 |
| Emotional Stability | 0.57 | 0.72 |
| Openness | 0.33 | 0.50 |

*Note*. These correlations serve as internal consistency estimates since there were only two items per trait.

### S6.3.4 Internal Consistency for Daily Measures

**Table S13.** Cronbach’s Alpha for daily well-being and mental health measures of Studies 1 – 3

| Scale | Mean Cronbach’s Alpha | Min. Cronbach’s Alpha | Max. Cronbach’s Alpha | Study |
| --- | --- | --- | --- | --- |
| Life Satisfaction | 0.96 | 0.94 | 0.97 | 1 |
| Depressive symptoms | 0.85 | 0.80 | 0.90 | 1 |
| Anxiety symptoms | 0.86 | 0.72 | 0.93 | 1 |
| Affective Experience (Positive) | 0.91 | 0.89 | 0.93 | 1 |
| Affective Experience (Negative) | 0.81 | 0.70 | 0.86 | 1 |
| Life Satisfaction | 0.96 | 0.94 | 0.97 | 2 |
| Depressive symptoms | 0.89 | 0.84 | 0.94 | 2 |
| Anxiety symptoms | 0.91 | 0.81 | 0.95 | 2 |
| Affective Experience (Positive) | 0.92 | 0.89 | 0.96 | 2 |
| Affective Experience (Negative) | 0.84 | 0.77 | 0.88 | 2 |
| Life Satisfaction | 0.96 | 0.94 | 0.97 | 3 |
| Depressive symptoms | 0.85 | 0.80 | 0.89 | 3 |
| Anxiety symptoms | 0.83 | 0.77 | 0.87 | 3 |
| Affective Experience (Positive) | 0.92 | 0.90 | 0.94 | 3 |
| Affective Experience (Negative) | 0.82 | 0.78 | 0.87 | 3 |

**Table S14.** Mean Cronbach’s Alpha for daily well-being and mental health measures across all studies

| Scale | Mean Cronbach’s Alpha | Min. Cronbach’s Alpha | Max. Cronbach’s Alpha |
| --- | --- | --- | --- |
| Life Satisfaction | 0.96 | 0.95 | 0.97 |
| Depressive symptoms | 0.86 | 0.84 | 0.89 |
| Anxiety symptoms | 0.86 | 0.83 | 0.89 |
| Affective Experience (Positive) | 0.92 | 0.91 | 0.94 |
| Affective Experience (Negative) | 0.83 | 0.77 | 0.85 |

### S6.3.5 Ambient Mood Levels for Each Study During Baseline

We assumed that during the election period (Study 2), the overall perceived stress level, as measured by the various trait well-being and mental health assessments at baseline, might be different because it is a high-intensity event. In the tables below, Study 2 is set as the reference, so each coefficient is the difference from Study 2. Two parts of each model carry different information. The intercept simply reflects whether the baseline outcome differs from zero in Study 2, which is not substantively meaningful here and can be disregarded. The quantity of interest is the Study 1 and Study 3 coefficients, which test whether baseline levels in those studies differ from Study 2. These contrasts were generally non-significant, indicating that baseline stress and related outcomes were not elevated in Study 2 relative to the other studies, contrary to what the election context might suggest.

As shown in the tables, baseline levels of life satisfaction, anxiety symptoms, and depressive symptoms did not differ significantly across the three studies. Thus, participants entering the studies reported comparable trait-level well-being and mental health, including during the election period. This lack of baseline differences does not undermine the interpretation of Study 2 as an emotionally intense context. Prior work indicates that 69% of the U.S. population described the presidential election as a major source of stress (APA, 2024), potentially suggesting that such events primarily elevate situational stress and emotional reactivity rather than stable trait-level well-being and mental health measures. Consistent with this interpretation, our content analyses show that exposure to political content was substantially higher during Study 2 (see Figure S28 - 31), increasing the likelihood that participants encountered emotionally intense and personally relevant information during daily social media use. Together, these findings support the view that Study 2 differed from the other studies in terms of state-level emotional intensity and exposure, even though baseline trait measures remained comparable across samples.

**Table S15.** Differences in life satisfaction at baseline assessment

| | **Life Satisfaction at Baseline** | | | | |
|---|---|---|---|---|---|
| *Predictors* | *Estimates* | *CI* | *Statistic* | *p* | *df* |
| Intercept (Study 2) | 3.37 | 2.58 – 4.17 | 8.43 | **<0.001** | 74.00 |
| Study 1 | 0.44 | -0.58 – 1.47 | 0.86 | 0.390 | 74.00 |
| Study 3 | 1.47 | 0.53 – 2.40 | 3.11 | **0.003** | 74.00 |
| Observations | 406 | | | | |
| $R^2$ / $R^2$ adjusted | 0.142 / 0.119 | | | | |

**Table S16.** Differences in trait anxiety at baseline assessment

| | **Trait Anxiety at Baseline** | | | | |
|---|---|---|---|---|---|
| *Predictors* | *Estimates* | *CI* | *Statistic* | *p* | *df* |
| Intercept (Study 2) | 2.44 | 2.28 – 2.60 | 29.61 | **<0.001** | 403.00 |
| Study 1 | -0.13 | -0.35 – 0.10 | -1.12 | 0.263 | 403.00 |
| Study 3 | 0.01 | -0.18 – 0.21 | 0.14 | 0.888 | 403.00 |
| Observations | 406 | | | | |
| $R^2$ / $R^2$ adjusted | 0.006 / 0.001 | | | | |

**Table S17.** Differences in trait depressive mood at baseline assessment

| | **Trait Depressive Mood at Baseline** | | | | |
| --- | --- | --- | --- | --- | --- |
| *Predictors* | *Estimates* | *CI* | *Statistic* | *p* | *df* |
| Intercept (Study 2) | 0.82 | 0.69 – 0.94 | 12.72 | **<0.001** | 403.00 |
| Study 1 | 0.11 | -0.06 – 0.29 | 1.24 | 0.214 | 403.00 |
| Study 3 | -0.04 | -0.19 – 0.11 | -0.58 | 0.565 | 403.00 |
| Observations | 406 | | | | |
| $R^2$ / $R^2$ adjusted | 0.011 / 0.006 | | | | |

## S6.4 Examples of Posts with Different Affect Types

Below we show randomly-selected examples of posts of different affect types from each study.

**Table S18.** Samples of posts of different affect types during Studies 1 - 3.

| Study | Post | Category |
| --- | --- | --- |
| 1 | I can’t believe how **stupid** and **reckless** the city council is. This is going to **blow up** in everyone’s face! | HAN |
| 1 | Feeling a bit down reading about the budget cuts… disappointed for the community. | LAN |
| 1 | Our library announced its summer reading schedule today. | NEUT |
| 1 | Just enjoyed a quiet walk by the lake, so relaxing and peaceful. | LAP |
| 1 | Absolutely overjoyed that I got accepted to the grad program I dreamed of!!! 🎉” | HAP |
| 2 | The most corrupt AG in U.S. History. No doubt.. I **absolutely hate** him. He will go down as the most **corrupt** AG in our history. | HAN |
| 2 | This football season has been a bit **disappointing**. | LAN |
| 2 | Davante Adams going from the Raiders to the Jets | NEUT |
| 2 | All things considered, a Russell Wilson comeback season would be one of the **funniest** things to happen in football in many years. | LAP |
| 2 | This is the **absolutely greatest** day of my life! | HAP |
| 3 | BREAKING 🚨 A Brand New FIRE in Los Angeles County California. What is going on in California? This looks like Eco **Terrorism.** | HAN |
| 3 | Heidi Montag and Spencer Pratt react to **losing** their home in the Palisades fire… Heidi says they were *‘living check to check’* before the fires. | LAN |
| 3 | NEW: The City of Chattanooga plans to implement new traffic technology in an effort to make part of downtown safer for drivers and pedestrians. | NEUT |
| 3 | **Kindness** costs nothing but changes everything. ⍰ Amen. | LAP |
| 3 | Ohhhhh I **love love love** working with Jane. A true honor !!! 🙏🙏🙏 | HAP |

## S6.5 Language Categories Associated with the Filter Being On vs. Off for Study 1.

**Table S19.** Language (LIWC) categories significantly associated with the filter being on vs. off (reference is filter off), each adjusted for age, gender and political affiliation in Study 1.

**A**

| LIWC Feature | Correlation (r) | p-value | Examples |
| --- | --- | --- | --- |
| Positive Emotions | 0.06 | < .001 | happy, excited, proud |
| Religion | 0.06 | < .001 | god, hell, church |
| Leisure Activities | 0.05 | < .001 | game, holiday, relax |
| Seeing | 0.05 | < .001 | see, view, watch |
| Second Person | 0.05 | < .001 | you, your, you're |
| Internet Speak | 0.04 | < .001 | lol, btw, omg |
| Reward References | 0.03 | < .001 | prize, win, reward |
| Perception | 0.03 | < .001 | feel, see, hear |
| Friends | 0.03 | < .001 | friend, boyfriend, bro |
| Social References | 0.03 | < .001 | you, we, he |

**B**

| LIWC Feature | Correlation (r) | p-value | Examples |
| --- | --- | --- | --- |
| Negative Emotions | -0.40 | < .001 | bad, worse, worst |
| Anger Terms | -0.33 | < .001 | angry, hate, annoyed |
| Anxiety | -0.29 | < .001 | nervous, afraid, tense |
| Sadness | -0.21 | < .001 | sad, cry, upset |
| Death References | -0.18 | < .001 | died, kill, funeral |
| Emotional Affect | -0.15 | < .001 | felt, emotion, feel |
| Sexual References | -0.12 | < .001 | sex, fuck, |
| Swear Words | -0.12 | < .001 | damn, shit, fuck |
| Risk Terms | -0.11 | < .001 | danger, doubt, risk |
| Power Terms | -0.07 | < .001 | order, allow, power |

***Notes.*** *The language categories are ranked by the strength of their correlations, and shades of green (for positive correlations) and red (for negative correlations). LIWC = Linguistic Inquiry and Word Count. Table A shows the LIWC categories most positively associated with having the filter on. Table B details the categories most negatively correlated with the filter being on, highlighting the content that participants were less likely to see. All correlations have undergone Benjamini-Hochberg correction for multiple comparisons.*

**Table S20.** Language (LIWC) categories significantly associated with the filter being on vs. off, each adjusted for age, gender and political affiliation for Study 2.

**A**

| LIWC Feature | Correlation (r) | p-value | Examples |
| --- | --- | --- | --- |
| Positive Emotions | 0.08 | < .001 | happy, excited, proud |
| Leisure Activities | 0.07 | < .001 | game, holiday, relax |
| Time References | 0.07 | < .001 | hour, minute, day |
| Future Focus | 0.06 | < .001 | will, soon, tomorrow |
| Relative Terms | 0.05 | < .001 | area, category, level |
| Reward References | 0.04 | < .001 | prize, win, reward |
| Non-Fluencies | 0.04 | < .001 | umm, uh, mmm |
| Second Person | 0.04 | < .001 | you, your, you're |
| Internet Speak | 0.04 | < .001 | lol, btw, omg |
| Spatial Terms | 0.03 | < .001 | in, out, under |

**B**

| LIWC Feature | Correlation (r) | p-value | Examples |
| --- | --- | --- | --- |
| Negative Emotions | -0.52 | < .001 | bad, worse, worst |
| Anger Terms | -0.48 | < .001 | angry, hate, annoyed |
| Anxiety | -0.34 | < .001 | nervous, afraid, tense |
| Emotional Affect | -0.31 | < .001 | felt, emotion, feel |
| Sadness | -0.23 | < .001 | sad, cry, upset |
| Risk Terms | -0.23 | < .001 | danger, doubt, risk |
| Death References | -0.20 | < .001 | died, kill, funeral |
| Swear Words | -0.20 | < .001 | damn, shit, fuck |
| Sexual References | -0.14 | < .001 | sexy, love, kiss |
| General Functions | -0.12 | < .001 | because, effect, hence |

***Notes.*** *The language categories are ranked by the strength of their correlations, and shades of green (for positive correlations) and red (for negative correlations). LIWC: Linguistic Inquiry and Word Count. Table A shows the LIWC categories most positively associated with having the filter on. Table B details the categories most negatively correlated with the filter being on. All correlations have undergone Benjamini-Hochberg correction for multiple comparisons.*

**Table S21.** Language (LIWC) categories significantly associated with the filter being on vs. off, each adjusted for age, gender and political affiliation for Study 3.

**A**

| LIWC Feature | Correlation (r) | p-value | Examples |
| --- | --- | --- | --- |
| Leisure Activities | 0.07 | < .001 | game, holiday, relax |
| Relative Terms | 0.06 | < .001 | area, category, level |
| Movement Terms | 0.05 | < .001 | go, walk, fast |
| Time References | 0.05 | < .001 | will, soon, tomorrow |
| Internet Speak | 0.04 | < .001 | lol, btw, omg |
| Home | 0.03 | < .001 | home, house, room |
| Reward References | 0.03 | < .001 | prize, win, reward |
| Perception | 0.03 | < .001 | feel, see, hear |
| Numbers | 0.03 | < .001 | one, 49, 2024 |
| Positive Emotions | 0.03 | < .001 | happy, excited, proud |

**B**

| LIWC Feature | Correlation (r) | p-value | Examples |
| --- | --- | --- | --- |
| Negative Emotions | -0.38 | < .001 | bad, worse, worst |
| Anger Terms | -0.33 | < .001 | angry, hate, annoyed |
| Anxiety | -0.22 | < .001 | nervous, afraid, tense |
| Emotional Affect | -0.21 | < .001 | felt, emotion, feel |
| Sadness | -0.18 | < .001 | sad, cry, upset |
| Death References | -0.15 | < .001 | damn, shit, fuck |
| Swear Words | -0.13 | < .001 | danger, doubt, risk |
| Risk Terms | -0.13 | < .001 | danger, doubt, risk |
| Conjuctions | -0.10 | < .001 | and, but, whereas |
| General Functions | -0.09 | < .001 | because, effect, hence |

***Notes.*** *The language categories are ranked by the strength of their correlations, and shades of green (for positive correlations) and red (for negative correlations). LIWC = Linguistic Inquiry and Word Count. Table A shows the LIWC categories most positively associated with having the filter on. Table B details the categories most negatively correlated with the filter being on. All correlations have undergone Benjamini-Hochberg correction for multiple comparisons.*

## S6.6 Replication of Main Results without Covariates

**Table S22.** Effect of filter on life satisfaction Study 1.

| | **Life Satisfaction** | | | | |
|---|---|---|---|---|---|
| *Predictors* | *Estimates* | *CI* | *Statistic* | *p* | *df* |
| (Intercept) | 3.99 | 3.84 – 4.13 | 54.05 | **<0.001** | 2332.00 |
| Filter [Filter on vs. off] | 0.06 | 0.02 – 0.10 | 2.85 | **0.004** | 2332.00 |
| Life satisfaction baseline | 1.28 | 1.41 – 1.75 | 18.19 | **<0.001** | 2332.00 |
| Anxiety baseline | -0.01 | -0.17 – 0.15 | -0.16 | 0.87 | 2332.00 |
| Depression baseline | -0.12 | -0.31 – 0.07 | -1.25 | 0.21 | 2332.00 |
| Observations | 2341 | | | | |
| Marginal $R^2$ / Conditional $R^2$ | 0.706 / 0.925 | | | | |

**Table S23.** Effect of filter on life satisfaction Study 2.

| | **Life Satisfaction** | | | | |
|---|---|---|---|---|---|
| *Predictors* | *Estimates* | *CI* | *Statistic* | *p* | *df* |
| (Intercept) | 4.37 | 4.19 – 4.54 | 49.49 | **<0.001** | 2204.00 |
| Filter [Filter on vs. off] | 0.10 | 0.03 – 0.17 | 2.89 | **0.004** | 2204.00 |
| Life satisfaction baseline | 1.52 | 1.32 – 1.72 | 15.04 | **<0.001** | 2204.00 |
| Anxiety baseline | 0.03 | -0.17 – 0.23 | 0.27 | 0.78 | 2204.00 |
| Depression baseline | -0.05 | -0.30 – 0.19 | -0.42 | 0.67 | 2204.00 |
| Observations | 2212 | | | | |
| Marginal $R^2$ / Conditional $R^2$ | 0.706 / 0.925 | | | | |

**Table S24.** Effect of filter on life satisfaction Study 3.

| | **Life Satisfaction** | | | | |
|---|---|---|---|---|---|
| *Predictors* | *Estimates* | *CI* | *Statistic* | *p* | *df* |
| (Intercept) | 4.63 | 4.53 – 4.74 | 85.37 | **<0.001** | 5233.00 |
| Filter [Filter on vs. off] | 0.04 | 0.00 – 0.08 | 2.12 | **0.034** | 5233.00 |
| Life satisfaction baseline | 1.28 | 1.14 – 1.41 | 19.05 | **<0.001** | 5233.00 |
| Anxiety baseline | 0.13 | 0.00 – 0.25 | 2.00 | **0.046** | 5233.00 |
| Depression baseline | -0.25 | -0.40 – -0.10 | -3.21 | **0.001** | 5233.00 |
| Observations | 5241 | | | | |
| Marginal $R^2$ / Conditional $R^2$ | 0.706 / 0.925 | | | | |

## S6.7 Filter Effects on Overall and Partisan Political Content Exposure

### S6.7.1 Proportion of Overall Political Content

The exploratory language analyses reported above suggested that political content was largely preserved during filter-on periods. To quantify this precisely, we conducted a follow-up analysis measuring the share of political versus non-political content participants encountered on filter-on versus filter-off days. Furthermore, to ensure that the HAN filter did not disproportionately reduce content of any political leaning (left vs. right), we further classified the political posts to predict their most probable leaning. We used a transformer-based text classifier trained on political discourse datasets to identify the orientation of each post (Burnham et al., 2024) and aggregated predictions by participant and day to estimate the share of political and partisan content.

We estimated separate mixed-effects models for each study, with daily political-content proportion as the outcome, filter status (with filter-on as reference) as the predictor, and random intercepts for participant. Because the reduction in political content is the mechanically expected consequence of filtering, the coefficient of interest is the *size* of that reduction relative to the substantial baseline level of political content that participants encountered throughout each study.

Across the three studies, the filter had a small significant effect on political content only in Study 1, and no significant effect in Studies 2 or 3 (Table S25-27). In Study 1 (pre-election), filter-off days contained on average 33.89% political content, and filter-on days contained 31.27% political content, a reduction of 2.62 percentage points (95% CI $[-3.61, -1.63]$, $p < .001$), or an 8% relative reduction from the filter-off baseline. In Study 2 (during the election), filter-off days contained 45.96% political content, and filter-on days contained 46.62% political content, a difference of 0.66 percentage points that was not statistically significant (95% CI [−0.89, 2.21], $p = .404$). In Study 3 (post-election), filter-off days contained 39.70% political content, and filter-on days contained 38.87% political content, a difference of 0.83 percentage points that was likewise not statistically significant (95% CI [−1.87, 0.21], $p = .118$). Overall exposure to political content, pooled across filter status, was highest during the election (Study 2 mean = 46.21%) and lower before and after (Study 1 = 33.21%; Study 3 = 39.41%; Table S28), reflecting the increased prominence of political content on the platform during the election period.

Together, these results indicate that the filter primarily targeted HAN-framed content rather than political content per se. During the two studies in which political content was most prominent on the platform, particularly during the election, the filter had no significant effect on political-content exposure. Only during the pre-election period, when overall political-content prevalence was lowest, did the filter produce a small significant reduction. This pattern is consistent with the interpretation that the filter's effect on well-being is not driven by suppression of political discourse but by removal of the high-arousal negative framing that characterized a subset of that discourse.

**Table S25.** Study 1. Political Content by Filter Status (pre-election period)

| Predictor | Estimate | 95% CI | t | p | df |
|---|---|---|---|---|---|
| Intercept (Filter Off, Study 1) | 33.89 | 30.13 – 37.64 | 17.68 | < .001 | *** |
| Filter Status [Filter On] | -2.62 | -3.61 – -1.63 | -5.19 | < .001 | *** |

*Note. Mixed-effects model predicting daily % political content with Filter On as reference. No Filter = filter-off days. Random intercepts for participant and week.* * $p < .05$, ** $p < .01$, *** $p < .001$.

**Table S26.** Study 2. Political Content by Filter Status (election period)

| Predictor | Estimate | 95% CI | t | p | df |
|---|---|---|---|---|---|
| Intercept (Filter Off, Study 2) | 45.96 | 41.97 – 49.95 | 22.57 | < .001 | *** |
| Filter Status [Filter On] | 0.66 | -0.89 – 2.21 | 0.83 | 0.404 | |

*Note. Mixed-effects model predicting daily % political content with Filter On as reference. No Filter = filter-off days. Random intercepts for participant and week.* * $p < .05$, ** $p < .01$, *** $p < .001$.

**Table S27.** Study 3, Political Content by Filter Status (post-election period)

| Predictor | Estimate | 95% CI | t | p | df |
| --- | --- | --- | --- | --- | --- |
| Intercept (Filter Off, Study 3) | 39.70 | 37.03 – 42.37 | 29.14 | < .001 | *** |
| Filter Status [Filter On] | -0.83 | -1.87 – 0.21 | -1.56 | 0.118 | |

*Note. Mixed-effects model predicting daily % political content with Filter On as reference. No Filter = filter-off days. Random intercepts for participant and week.* * $p < .05$, ** $p < .01$, *** $p < .001$.

**Table S28.** Overall Proportion of Political Content by Study (All Days Pooled)

| Study | Mean % | SD | SE | 95% CI | N |
| --- | --- | --- | --- | --- | --- |
| Study 1 (Pre-election) | 33.21 | 21.65 | 0.44 | [32.34, 34.07] | 2,395 |
| Study 2 (Election) | 46.21 | 22.87 | 0.50 | [45.22, 47.19] | 2,075 |
| Study 3 (Post-election) | 39.41 | 23.64 | 0.34 | [38.74, 40.07] | 4,844 |

*Note. Means calculated across all observations (filter-on and filter-off days combined). SE = standard error*

### S6.7.2 Proportion of Right- and Left-Leaning Content by Party Affiliation

We next repeated these analyses separately for left- and right-leaning political content using the pooled data. In these models, participants’ own political affiliation (Democrat vs. Republican) was included as a moderator, allowing us to assess whether the filter differentially affected exposure to ingroup versus outgroup content.

As shown in Table S29 filter-on days, Republicans encountered on average 7.10% right-leaning content in their feeds, and Democrats encountered on average 10.76% (both $p < .001$). The higher proportion for Democrats is a within-Democrat feature of their feed composition rather than a group difference in exposure to opposing content; it reflects the mix of political discourse Democrats encounter, which includes substantial right-leaning content given the current political environment on the platform. Crucially, when the filter was off, the proportion of right-leaning content for Republicans increased by 1.80 percentage points ($p < .001$), while the proportion remained essentially unchanged for Democrats (0.00 percentage points, $p = .987$). In other words, for Republicans specifically, the filter was removing right-leaning (ingroup) content, but the filter was not affecting the amount of right-leaning content Democrats saw.

Table S30 reports the corresponding results for left-leaning political content. During filter-on days, Democrats encountered on average 24.11% left-leaning content in their feeds, and Republicans encountered only 0.84% (which was not statistically distinguishable from zero, $p = .524$), reflecting that Republican feeds on the platform contained very little left-leaning content overall. When the filter was off, the proportion of left-leaning content for Democrats increased by 0.75 percentage points ($p = .045$), while the small proportion remained essentially unchanged for Republicans (−0.52 percentage points, $p = .371$). For Democrats specifically, the filter was removing left-leaning (ingroup) content, but the filter was not affecting the very small amount of left-leaning content Republicans saw.

In sum, for both Democrats and Republicans, the filter primarily reduced exposure to politically congruent (ingroup) content, rather than to content from the opposing party.

**Table S29.** Proportion of Right-leaning Political Content for each Political Party

| | **% of Right Leaning Political Content** | | | | |
|---|---|---|---|---|---|
| *Predictors* | *Estimates* | *CI* | *Statistic* | *p* | *df* |
| Party Affiliation [Democrat ] | 10.76 | 9.58 – 11.94 | 17.89 | **<0.001** | 9121.00 |
| Filter [No_Filter] × Party Affiliation [Democrat] | 0.00 | -0.54 – 0.55 | 0.02 | 0.987 | 9121.00 |
| Party Affiliation [Republican] | 7.10 | 5.26 – 8.95 | 7.56 | **<0.001** | 9121.00 |
| Filter [No_Filter] × Party Affiliation [Republican] | 1.80 | 0.95 – 2.65 | 4.15 | **<0.001** | 9121.00 |
| **Random Effects** | | | | | |
| $\sigma^2$ | 58.94 | | | | |
| $\tau_{00\ \text{participant_id}}$ | 71.87 | | | | |
| ICC | 0.55 | | | | |
| $N_{\text{participant_id}}$ | 406 | | | | |
| Observations | 9129 | | | | |
| Marginal $R^2$ / Conditional $R^2$ | 0.119 / 0.603 | | | | |

**Table S30.** Proportion of Left-leaning Political Content for each Political Party

| | **% of Left Leaning Political Content** | | | | |
|---|---|---|---|---|---|
| *Predictors* | *Estimates* | *CI* | *Statistic* | *p* | *df* |
| Party Affiliation [Democrat] | 24.11 | 22.45 – 25.77 | 28.47 | **<0.001** | 9121.00 |
| Filter [No_Filter] × Party Affiliation [Democrat] | 0.75 | 0.02 – 1.48 | 2.00 | **0.045** | 9121.00 |
| Party Affiliation [Republican] | 0.84 | -1.75 – 3.44 | 0.64 | 0.524 | 9121.00 |
| Filter [No_Filter] × Party Affiliation [Republican] | -0.52 | -1.66 – 0.62 | -0.90 | 0.371 | 9121.00 |
| **Random Effects** | | | | | |
| $\sigma^2$ | 105.96 | | | | |
| $\tau_{00\ \text{participant_id}}$ | 145.03 | | | | |
| ICC | 0.58 | | | | |
| $N_{\text{participant_id}}$ | 406 | | | | |
| Observations | 9129 | | | | |
| Marginal $R^2$ / Conditional $R^2$ | 0.005 / 0.580 | | | | |

## S6.8 Multiple Comparisons Correction (Benjamini-Hochberg)

This section presents the full Benjamini-Hochberg false discovery rate correction applied to the four well-being and mental health outcomes within each study and to the pooled model. The rationale and choice of correction family are described in SI Appendix, Section 2.2.14 We note that we do not include this correction in the main manuscript because our outcomes were preregistered and directional, and several methodologists have argued that family-wise corrections are not strictly necessary for confirmatory tests of preregistered hypotheses (e.g., Perneger, 1998). That said, we present the BH-corrected results here for completeness. The table below reports the unstandardized coefficient (b), standard error, t-statistic, two-sided uncorrected p-value, and BH-corrected p-value for each combination of study and outcome.

The corrected results provide three reasons to view the primary findings as robust to multiple-comparison concerns. First, the effect of the filter on life satisfaction, the most consistent outcome across studies, survives BH correction in Studies 1 and 2 and in the pooled dataset (Study 1: $p_{BH} = .018$; Study 2: $p_{BH} = .006$; pooled: $p_{BH} < .001$). The only exception is Study 3, where the effect is significant uncorrected ($p = .027$) and falls just above the corrected threshold with the correction ($p_{BH} = .109$). Given the directional, preregistered nature of H3, a one-sided test would place this at the threshold of significance. Second, Study 2, conducted during the 2024 U.S. presidential election, shows the strongest single block of evidence, with the filter's effect on all four well-being outcomes surviving BH correction ($p_{BH}$ range: .006 to .022). Third, in the pooled model ($N = 406$), three of four outcomes survive correction: life satisfaction ($p_{BH} < .001$), depressive symptoms ($p_{BH} = .017$), and anxiety symptoms ($p_{BH} = .011$). Affective experience is null in the pooled model ($p_{BH} = .430$), consistent with its effect being specific to the election context in Study 2. Taken together, the primary preregistered effect on life satisfaction holds after correction in two of three studies and in the pooled model, all four outcomes in Study 2 hold under correction, and three of four outcomes hold in the pooled model.

**Table S31.** Filter Effect on Well-Being: Two-Tailed p-Values Before and After Benjamini-Hochberg Correction

| Study | Outcome | b | SE | t | p (two-tailed) | p (BH) |
|---|---|---|---|---|---|---|
| Study 1 | Life Satisfaction | 0.058 | 0.020 | 2.85 | .004 ** | .018 * |
| Study 1 | Affective Experience | -0.088 | 0.086 | -1.02 | .323 | .519 |
| Study 1 | Depressive symptoms | -0.022 | 0.029 | -0.76 | .446 | .519 |
| Study 1 | Anxiety symptoms | -0.015 | 0.024 | -0.65 | .519 | .519 |
| Study 2 | Life Satisfaction | 0.099 | 0.034 | 2.87 | .004 ** | .006 ** |
| Study 2 | Affective Experience | 0.142 | 0.062 | 2.30 | .022 * | .022 * |
| Study 2 | Depressive symptoms | -0.087 | 0.030 | -2.87 | .004 ** | .006 ** |
| Study 2 | Anxiety symptoms | -0.089 | 0.028 | -3.18 | .001 ** | .006 ** |
| Study 3 | Life Satisfaction | 0.044 | 0.020 | 2.22 | .027 * | .109 |
| Study 3 | Affective Experience | -0.011 | 0.032 | -0.36 | .723 | .963 |
| Study 3 | Depressive symptoms | -0.001 | 0.018 | -0.03 | .976 | .976 |
| Study 3 | Anxiety symptoms | -0.008 | 0.016 | -0.54 | .587 | .963 |
| Pooled | Life Satisfaction | 0.073 | 0.015 | 4.95 | < .001 *** | < .001 *** |
| Pooled | Affective Experience | 0.025 | 0.031 | 0.79 | .430 | .430 |
| Pooled | Depressive symptoms | -0.033 | 0.013 | -2.49 | .013 * | .017 * |
| Pooled | Anxiety symptoms | -0.033 | 0.012 | -2.78 | .006 ** | .011 * |

*Notes. Primary mixed-effects models (filter on vs. off; reference = No Filter). BH correction applied within each study to the family of four well-being outcomes. Pooled model includes study as a fixed covariate ($N = 406$). Covariates: age, gender, political affiliation, Big Five, baseline well-being.* * $p < .05$, ** $p < .01$, *** $p < .001$.

## S6.9 Three-Level Filter Model and Algorithmic Spillover Test

This section presents the full numerical results from the three-level specification and algorithmic spillover analyses described in SI Appendix, Section 2.2.15. The three-level specification distinguishes No_Filter (reference; all weeks for control-group participants and pre-treatment weeks for treatment-group participants), Yes_Filter (the filter on week for treatment groups), and Post_Filter (weeks after filter was on for treatment groups). Six tables are reported, organized around three substantive questions about the validity of the preregistered two-level specification.

Table S32 applies the three-level model to feed composition (HAN%). We show that the filter-on coefficient (no-filter is the reference) is large and significant across all studies (pooled $b = -18.40$ percentage points, $p < .001$), confirming the manipulation worked, while the post-filter coefficient is mostly non-significant, with the exception of Study 1, in which HAN levels post filter were significantly elevated by around 4% ($p < .001$).

Table S33, Table S34 report the three-level model on the four well-being outcomes, with No_Filter and Yes_Filter as alternative reference categories. For life satisfaction, the filter-on coefficient against the no filter coefficient (Table S33) and against the post-filter coefficient (Table S34) are essentially identical to the two-level coefficient in every study and in the pooled model. For the other three outcomes, the pattern is more heterogeneous and described in Section 2.2.15.

Table S35, Table S36 split the Study 2 three-level analysis by political affiliation, and Table S33 reports cell-level means by treatment-group timing within each party. The reader will see that the post-filter deterioration on depressive symptoms and anxiety in Study 2 is concentrated in Democrats (Table S35: depressive symptoms $b = +0.115$, $p = .024$; anxiety symptoms $b = +0.137$, $p = .004$; affective experience $b = -0.260$, $p = .011$), and is largely absent in Republicans on these outcomes (all $p > .14$). Within Democrats, the post-filter decline is concentrated in Group 1 participants, the majority of whom (Wave 1, enrolled the week of October 21) completed their filter period on November 3 and were already in their post-filter period when the election result arrived; a smaller subgroup (Wave 2, enrolled the week of October 28) had their filter active through November 10 and covered Election Day itself. Because Wave 1 comprised the majority of Group 1, the majority of Group 1 Democrats were exposed to the immediate post-election period without the filter's protection (Table S37: affective experience dropping from 0.96 at no-filter baseline to 0.53 post-filter). Group 2 Democrats, whose filter was still on during the post-election week and only off a week after the result was clear, show no comparable decline (affective experience: 1.36 no-filter baseline vs. 1.30 post-filter). A similar post-filter drop in affective experience is descriptively present in Group 1 Republicans (0.85 no-filter baseline vs. 0.61 post-filter), consistent with the possibility that the post-election week on the platform carried elevated affective demands regardless of political affiliation; however, the Republican decline on other outcomes and in Group 2 is minimal. Section S2.2.15 discusses the substantive interpretation of these patterns.

**Table S32.** Algorithmic Spillover Test: HAN% in Yes-Filter and Post-Filter Periods vs. No-Filter Periods (3-Level Model)

| Study | Period | b | SE | t | p | |
|---|---|---:|---:|---:|---:|---|
| Study 1 | Yes_Filter | -15.36 | 0.76 | -20.23 | < .001 | *** |
| Study 1 | Post_Filter | 4.45 | 1.04 | 4.28 | < .001 | *** |
| Study 2 | Yes_Filter | -21.41 | 0.73 | -29.24 | < .001 | *** |
| Study 2 | Post_Filter | -1.15 | 0.78 | -1.48 | .142 | |
| Study 3 | Yes_Filter | -18.12 | 0.38 | -47.36 | < .001 | *** |
| Study 3 | Post_Filter | -0.07 | 0.36 | -0.19 | .851 | |
| Pooled | Yes_Filter | -18.40 | 0.26 | -70.53 | < .001 | *** |
| Pooled | Post_Filter | 0.43 | 0.25 | 1.68 | .092 | |

*Notes. Outcome: percentage of High-Arousal Negative (HAN) posts in the daily feed. Three-level model with no covariates (HAN% is a feed-level measure). Random intercepts for participant and week. A significant Post_Filter coefficient would indicate algorithmic spillover (i.e., changed engagement signals altering the platform algorithm), which is only evident in Study 1.* * $p < .05$, ** $p < .01$, *** $p < .001$.

**Table S33.** Three-Level Filter Model: Well-Being Effects with Filter On as Reference

| Study | Outcome | Contrast | b | SE | t | p | |
|---|---|---|---|---|---|---|---|
| Study 1 | Life Satisfaction | vs. No_Filter | -0.040 | 0.024 | -1.66 | .098 | |
| Study 1 | Life Satisfaction | vs. Post_Filter | -0.076 | 0.024 | -3.17 | .002 | ** |
| Study 1 | Affective Experience | vs. No_Filter | 0.135 | 0.123 | 1.10 | .294 | |
| Study 1 | Affective Experience | vs. Post_Filter | 0.125 | 0.124 | 1.01 | .335 | |
| Study 1 | Depressive symptoms | vs. No_Filter | 0.096 | 0.024 | 3.99 | .016 | * |
| Study 1 | Depressive symptoms | vs. Post_Filter | -0.033 | 0.024 | -1.39 | .234 | |
| Study 1 | Anxiety symptoms | vs. No_Filter | 0.048 | 0.020 | 2.44 | .015 | * |
| Study 1 | Anxiety symptoms | vs. Post_Filter | -0.027 | 0.020 | -1.37 | .170 | |
| Study 2 | Life Satisfaction | vs. No_Filter | -0.105 | 0.041 | -2.53 | .012 | * |
| Study 2 | Life Satisfaction | vs. Post_Filter | -0.093 | 0.041 | -2.24 | .025 | * |
| Study 2 | Affective Experience | vs. No_Filter | -0.008 | 0.074 | -0.11 | .911 | |
| Study 2 | Affective Experience | vs. Post_Filter | -0.278 | 0.075 | -3.74 | < .001 | *** |
| Study 2 | Depressive symptoms | vs. No_Filter | 0.028 | 0.036 | 0.76 | .446 | |
| Study 2 | Depressive symptoms | vs. Post_Filter | 0.150 | 0.037 | 4.10 | < .001 | *** |
| Study 2 | Anxiety symptoms | vs. No_Filter | 0.024 | 0.033 | 0.73 | .466 | |
| Study 2 | Anxiety symptoms | vs. Post_Filter | 0.153 | 0.033 | 4.58 | < .001 | *** |
| Study 3 | Life Satisfaction | vs. No_Filter | -0.046 | 0.023 | -2.01 | .047 | * |
| Study 3 | Life Satisfaction | vs. Post_Filter | -0.044 | 0.023 | -1.88 | .063 | |
| Study 3 | Affective Experience | vs. No_Filter | 0.063 | 0.042 | 1.52 | .130 | |
| Study 3 | Affective Experience | vs. Post_Filter | -0.061 | 0.043 | -1.43 | .155 | |
| Study 3 | Depressive symptoms | vs. No_Filter | -0.018 | 0.021 | -0.87 | .386 | |
| Study 3 | Depressive symptoms | vs. Post_Filter | 0.020 | 0.022 | 0.94 | .350 | |
| Study 3 | Anxiety symptoms | vs. No_Filter | 0.019 | 0.017 | 1.14 | .252 | |
| Study 3 | Anxiety symptoms | vs. Post_Filter | -0.003 | 0.017 | -0.20 | .842 | |

*Note. Same models as Table S32 with Filter On as reference level. No Filter vs. Filter On replicates the primary two-level filter effect (filter-on outperforms pre-treatment baseline). Post Filter vs. Filter On tests whether well-being returned to filter-on levels after filter was on. Pooled model includes study as a fixed covariate ($N = 406$). Covariates: age, gender, political affiliation, Big Five personality, baseline well-being. Random intercepts for participant and week.* * $p < .05$, ** $p < .01$, *** $p < .001$.

**Table S34.** Three-Level Filter Model: Well-Being Effects with No-Filter as Reference

| Study | Outcome | Contrast | b | SE | t | p | |
|---|---|---|---|---|---|---|---|
| Study 1 | Life Satisfaction | vs. Yes_Filter | 0.040 | 0.024 | 1.66 | .098 | |
| Study 1 | Life Satisfaction | vs. Post_Filter | -0.036 | 0.025 | -1.44 | .150 | |
| Study 1 | Affective Experience | vs. Yes_Filter | -0.135 | 0.123 | -1.10 | .294 | |
| Study 1 | Affective Experience | vs. Post_Filter | -0.011 | 0.156 | -0.07 | .948 | |
| Study 1 | Depressive symptoms | vs. Yes_Filter | -0.096 | 0.024 | -3.99 | .016 | * |
| Study 1 | Depressive symptoms | vs. Post_Filter | -0.129 | 0.026 | -5.03 | .022 | * |
| Study 1 | Anxiety symptoms | vs. Yes_Filter | -0.048 | 0.020 | -2.44 | .015 | * |
| Study 1 | Anxiety symptoms | vs. Post_Filter | -0.076 | 0.021 | -3.62 | < .001 | *** |
| Study 2 | Life Satisfaction | vs. Yes_Filter | 0.105 | 0.041 | 2.53 | .012 | * |
| Study 2 | Life Satisfaction | vs. Post_Filter | 0.012 | 0.046 | 0.26 | .793 | |
| Study 2 | Affective Experience | vs. Yes_Filter | 0.008 | 0.074 | 0.11 | .911 | |
| Study 2 | Affective Experience | vs. Post_Filter | -0.270 | 0.083 | -3.26 | .001 | ** |
| Study 2 | Depressive symptoms | vs. Yes_Filter | -0.028 | 0.036 | -0.76 | .446 | |
| Study 2 | Depressive symptoms | vs. Post_Filter | 0.122 | 0.040 | 3.04 | .002 | ** |
| Study 2 | Anxiety symptoms | vs. Yes_Filter | -0.024 | 0.033 | -0.73 | .466 | |
| Study 2 | Anxiety symptoms | vs. Post_Filter | 0.129 | 0.037 | 3.49 | < .001 | *** |
| Study 3 | Life Satisfaction | vs. Yes_Filter | 0.046 | 0.023 | 2.01 | .047 | * |
| Study 3 | Life Satisfaction | vs. Post_Filter | 0.002 | 0.024 | 0.09 | .932 | |
| Study 3 | Affective Experience | vs. Yes_Filter | -0.063 | 0.042 | -1.52 | .130 | |
| Study 3 | Affective Experience | vs. Post_Filter | -0.124 | 0.045 | -2.74 | .009 | ** |
| Study 3 | Depressive symptoms | vs. Yes_Filter | 0.018 | 0.021 | 0.87 | .386 | |
| Study 3 | Depressive symptoms | vs. Post_Filter | 0.039 | 0.024 | 1.59 | .113 | |
| Study 3 | Anxiety symptoms | vs. Yes_Filter | -0.019 | 0.017 | -1.14 | .252 | |
| Study 3 | Anxiety symptoms | vs. Post_Filter | -0.022 | 0.016 | -1.43 | .152 | |

*Note. Mixed-effects models with three filter periods: No Filter (reference; pre-treatment weeks for treatment participants and all weeks for control participants), Filter On (filter on week for treatment participants), and Post Filter (weeks after filter on for treatment participants). Two contrasts shown per outcome: Filter On vs. No Filter tests whether the filter improved well-being above baseline; Post Filter vs. No Filter tests whether post-deactivation outcomes differed from pre-treatment baseline. Pooled model includes study as a fixed covariate ($N = 406$). Covariates: age, gender, political affiliation, Big Five personality, baseline well-being. Random intercepts for participant and week.* * $p < .05$, ** $p < .01$, *** $p < .001$.

**Table S35.** Study 2 Three-Level Filter Model by Political Party, Reference = Filter On

| | | Democrats | | | | | Republicans | | | | |
|---|---|---|---|---|---|---|---|---|---|---|---|
| **Outcome** | **Contrast** | **b** | **SE** | **t** | **p** | | **b** | **SE** | **t** | **p** | |
| Life Satisfaction | vs. No_Filter | -0.072 | 0.052 | -1.40 | .161 | | -0.056 | 0.056 | -1.00 | .318 | |
| Life Satisfaction | vs. Post_Filter | -0.091 | 0.051 | -1.79 | .074 | | -0.054 | 0.058 | -0.92 | .359 | |
| Affective Experience | vs. No_Filter | 0.118 | 0.095 | 1.24 | .214 | | -0.166 | 0.104 | -1.60 | .122 | |
| Affective Experience | vs. Post_Filter | -0.143 | 0.093 | -1.53 | .126 | | -0.344 | 0.108 | -3.17 | .004 | ** |
| Depressive symptoms | vs. No_Filter | -0.008 | 0.047 | -0.16 | .873 | | 0.080 | 0.042 | 1.88 | .061 | |
| Depressive symptoms | vs. Post_Filter | 0.108 | 0.047 | 2.30 | .022 | * | 0.129 | 0.044 | 2.92 | .004 | ** |
| Anxiety symptoms | vs. No_Filter | 0.019 | 0.044 | 0.44 | .663 | | 0.026 | 0.038 | 0.68 | .495 | |
| Anxiety symptoms | vs. Post_Filter | 0.156 | 0.043 | 3.62 | < .001 | *** | 0.062 | 0.040 | 1.55 | .121 | |

*Note. Same models as Table S34 with Filter On as reference level. No Filter vs. Filter On tests whether the acute filter benefit differed by party. Post Filter vs. Filter On tests whether well-being returned to filter-on levels after filter was on, separately for each party. The Democrat post-filter worsening on affective experience, depressive symptoms, and anxiety symptoms is concentrated in Group 1 Democrats whose post-filter period coincided with the 2024 U.S. presidential election outcome*

* $p < .05$, ** $p < .01$, *** $p < .001$.

**Table S36.** Study 2 Three-Level Filter Model by Political Party, Reference = No Filter

| | | Democrats | | | | | Republicans | | | |
|---|---|---|---|---|---|---|---|---|---|---|
| **Outcome** | **Contrast** | **b** | **SE** | **t** | **p** | | **b** | **SE** | **t** | **p** |
| Life Satisfaction | vs. Yes_Filter | 0.072 | 0.052 | 1.40 | .161 | | 0.056 | 0.056 | 1.00 | .318 |
| Life Satisfaction | vs. Post_Filter | -0.018 | 0.056 | -0.33 | .745 | | 0.003 | 0.052 | 0.05 | .960 |
| Affective Experience | vs. Yes_Filter | -0.118 | 0.095 | -1.24 | .214 | | 0.166 | 0.104 | 1.60 | .122 |
| Affective Experience | vs. Post_Filter | -0.260 | 0.103 | -2.54 | .011 | * | -0.178 | 0.107 | -1.66 | .143 |
| Depressive symptoms | vs. Yes_Filter | 0.008 | 0.047 | 0.16 | .873 | | -0.080 | 0.042 | -1.88 | .061 |
| Depressive symptoms | vs. Post_Filter | 0.115 | 0.051 | 2.26 | .024 | * | 0.049 | 0.039 | 1.25 | .210 |
| Anxiety symptoms | vs. Yes_Filter | -0.019 | 0.044 | -0.44 | .663 | | -0.026 | 0.038 | -0.68 | .495 |
| Anxiety symptoms | vs. Post_Filter | 0.137 | 0.047 | 2.91 | .004 | ** | 0.036 | 0.035 | 1.01 | .313 |

*Note. Study 2 (election period; October–November 2024) only. Democrats: n obs = 1,580; Republicans: n obs = 633. Political party used as a grouping variable; dropped from covariate list. Covariates: age, gender, Big Five personality, baseline well-being. Random intercepts for participant and week. Reference = No Filter (pre-treatment baseline). Filter On vs. No Filter tests the acute filter benefit; Post Filter vs. No Filter tests whether post-treatment outcomes differed from the pre-treatment baseline.* * $p < .05$, ** $p < .01$, *** $p < .001$.

‘

**Table S37.** Study 2 Mean Well-Being Outcomes by Treatment Group, Political Party, and Filter Period

| Party | Group | Period | N | LS | AWB | Dep | Anx |
| --- | --- | --- | ---: | ---: | ---: | ---: | ---: |
| Democrat | G1 — filter wk 2 (before election) | No Filter | 147 | 4.14 | 0.96 | 1.41 | 1.14 |
| Democrat | G1 — filter wk 2 (before election) | Filter On | 144 | 4.31 | 0.79 | 1.40 | 1.25 |
| Democrat | G1 — filter wk 2 (before election) | Post Filter | 291 | 3.90 | 0.53 | 1.52 | 1.38 |
| Democrat | G2 — filter wk 3 (during election) | No Filter | 169 | 4.40 | 1.36 | 1.49 | 1.42 |
| Democrat | G2 — filter wk 3 (during election) | Filter On | 83 | 4.52 | 1.13 | 1.51 | 1.40 |
| Democrat | G2 — filter wk 3 (during election) | Post Filter | 84 | 4.44 | 1.30 | 1.47 | 1.44 |
| Republican | G1 — filter wk 2 (before election) | No Filter | 36 | 4.71 | 0.85 | 1.49 | 1.44 |
| Republican | G1 — filter wk 2 (before election) | Filter On | 39 | 4.71 | 1.17 | 1.39 | 1.33 |
| Republican | G1 — filter wk 2 (before election) | Post Filter | 75 | 4.60 | 0.61 | 1.67 | 1.46 |
| Republican | G2 — filter wk 3 (during election) | No Filter | 149 | 5.16 | 1.74 | 1.40 | 1.22 |
| Republican | G2 — filter wk 3 (during election) | Filter On | 68 | 5.23 | 1.80 | 1.38 | 1.25 |
| Republican | G2 — filter wk 3 (during election) | Post Filter | 77 | 5.18 | 1.74 | 1.36 | 1.25 |

*Note. Treatment participants only (control group excluded). Study 2 recruited in two enrollment waves, one week apart. Wave 1 ($n = 70$) enrolled the week of October 21, 2024, and Wave 2 ($n = 22$) enrolled the week of October 28, 2024. Because each participant's filter period was tied to their personal week 2 or week 3 of the study, the two waves resulted in two different calendar windows for each treatment group. For Group 1 (filter in personal week 2), Wave 1 participants filtered from October 28 to November 3, completing their filter period before U.S. Election Day (November 5, 2024), and Wave 2 participants filtered from November 4 to November 10, so their filter was active during and immediately after Election Day. Because Wave 1 comprised the majority of Group 1 participants, the majority of Group 1 was already in their post-filter period when the election result arrived. For Group 2 (filter in personal week 3), the filter fell one week later than for Group 1 in each wave, so Wave 1 Group 2 participants filtered during Election Day and its immediate aftermath. Among Democrats, whose party lost the election, Group 1 showed a sharp decline in affective experience (AWB) and life satisfaction (LS) at the post-filter period (LS = 3.90 vs. 4.14 at No Filter; AWB = 0.53 vs. 0.96 at No Filter). This decline was concentrated in the majority Wave 1 Group 1 participants, whose filter had already ended before the election result was announced, leaving them exposed to the emotionally intense post-result period without the filter's protection. Group 2 Democrats, whose filter was still active during the days of the election result, showed no comparable decline (LS = 4.44 vs. 4.40 at No Filter; AWB = 1.30 vs. 1.36 at No Filter). The differing post-filter trajectories for Democrats therefore align with the temporal distance between the post-filter window and the immediate emotional aftermath of the election loss. These cell means are descriptive; per-cell sample sizes are small (Democrat N per cell = 83 to 291; Republican N per cell = 36 to 149), and the group-by-party-by-period differences should not be interpreted as inferential tests. LS = Life Satisfaction (1–7); AWB = Affective Experience (positive minus negative affect); Dep = Depressive symptoms; Anx = Anxiety symptoms; N = observations per cell.*

## S6.10 Norm Analyses (H1 and H2 in the Pre-Registrations)

H1 predicts that the affective content of the feed will be related to participants’ perceived emotional norms (descriptive and injunctive) on social media. H2 predicts that those norms will be related to daily well-being. Descriptive norms (perceptions of emotion in feed) were assessed daily in Studies 2 and 3, and injunctive norms (beliefs about what emotions others’ approve on social media) were assessed weekly in Study 2 only.

H1: Affective content in feed predicts descriptive and injunctive emotion norms.

Tables S39-S40 report the H1 results. Table S38 shows that the percentage of high-arousal negative (HAN) content in the daily feed strongly predicts higher perceived feed negativity ($b = 0.161$, $p < .001$) and lower perceived feed positivity ($b = -0.118$, $p < .001$) across Studies 2 and 3 pooled. Similar associations emerged for low-arousal negative (LAN) content: greater percentage of LAN predicts both higher perceived feed negativity ($b = 0.074$, $p = .002$) and lower perceived feed positivity ($b = -0.092$, $p < .001$). Greater low-arousal positive (LAP) content also predicts higher perceived feed positivity ($b = 0.049$, $p = .016$).

Table S39 shows that at the weekly timescale in Study 2, greater HAN content predicts greater injunctive norms for negative emotion (i.e., others approve of negative emotional posts) ($b = 0.357$, $p = .047$), while greater HAP and LAP content predicts lesser injunctive norms for negative emotion. Interestingly, no affective content was associated with injunctive norms for positive emotion (all $p > .49$).

H2: Norms predict well-being

Tables S41 and S42 report the H2 results. Table S36 shows that perceived feed negativity predicts poorer outcomes on all four well-being measures, with significant associations for life satisfaction, affective experience, depressive symptoms, and anxiety symptoms (all $p < .001$). Perceived feed positivity predicts better outcomes again on all four well-being measures (all $p < .001$).

Table S42 shows that at the weekly timescale in Study 2, the more participants believe that others approve of negative emotion on social media, the lower their affective experience ($b = -0.004$, $p < .001$) and the higher their anxiety symptoms ($b = 0.001$, $p = .008$). The more participants believe that others approve of positive emotion on social media, the less their anxiety symptoms ($b = -0.002$, $p = .003$). Life satisfaction and depressive symptoms were not significantly associated with injunctive norms.

Taken together, the four tables provide converging evidence for both H1 (feed content shapes perceived norms) and H2 (perceived norms predict well-being).

**Table S38.** Content Exposure Predicts Descriptive Norms (Perceived Emotion in Feed Based on Daily Ratings; Studies 2+3 Pooled)

| Outcome | Predictor | b | SE | t | df | p | |
| --- | --- | ---: | ---: | ---: | ---: | ---: | --- |
| Perceived Negativity | HAN% | 0.161 | 0.020 | 8.01 | 7249 | < .001 | *** |
| Perceived Negativity | HAP% | -0.003 | 0.024 | -0.14 | 7225 | .891 | |
| Perceived Negativity | LAN% | 0.074 | 0.024 | 3.10 | 7266 | .002 | ** |
| Perceived Negativity | LAP% | -0.027 | 0.022 | -1.24 | 7216 | .215 | |
| Perceived Positivity | HAN% | -0.118 | 0.019 | -6.31 | 7265 | < .001 | *** |
| Perceived Positivity | HAP% | 0.020 | 0.022 | 0.90 | 7225 | .369 | |
| Perceived Positivity | LAN% | -0.092 | 0.022 | -4.13 | 7268 | < .001 | *** |
| Perceived Positivity | LAP% | 0.049 | 0.021 | 2.40 | 7215 | .016 | * |

*Notes. Multilevel models (random intercepts for participant and week). Predictors are raw percentage of each affect type in the daily feed. Covariates: age, gender, political affiliation, Big Five personality, within-person baseline norm. Studies 2 and 3 pooled ($N = 309$). HAN = High arousal negative; HAP = High arousal positive; LAN = Low arousal negative; LAP = Low arousal positive.* * $p < .05$, ** $p < .01$, *** $p < .001$.

**Table S39.** Content Exposure Predicts Injunctive Norm (Beliefs about Others’ Approval Based in Weekly Ratings, Study 2)

| Outcome | Predictor | b | SE | t | df | p | |
|---|---|---|---|---|---|---|---|
| Others Approve Negative | HAN% | 0.357 | 0.179 | 2.00 | 295 | .047 | * |
| Others Approve Negative | HAP% | -0.986 | 0.374 | -2.63 | 292 | .009 | ** |
| Others Approve Negative | LAN% | -0.060 | 0.370 | -0.16 | 311 | .870 | |
| Others Approve Negative | LAP% | -0.916 | 0.355 | -2.58 | 290 | .010 | * |
| Others Approve Positive | HAN% | -0.055 | 0.146 | -0.38 | 286 | .705 | |
| Others Approve Positive | HAP% | 0.129 | 0.305 | 0.42 | 282 | .672 | |
| Others Approve Positive | LAN% | 0.205 | 0.303 | 0.68 | 302 | .499 | |
| Others Approve Positive | LAP% | -0.090 | 0.289 | -0.31 | 281 | .756 | |

*Notes. Multilevel models (random intercept for participant; weekly aggregates). Injunctive norm approval: extent to which Twitter/X followers would approve of posting each emotion type (negative = anger/sadness/fear/disgust composite; positive = joy/calm/pride/excitement composite). Study 2 only ($N = 92$). HAN = High arousal negative; HAP = High arousal positive; LAN = Low arousal negative; LAP = Low arousal positive.* * $p < .05$, ** $p < .01$, *** $p < .001$.

**Table S40.** Descriptive Norms (Perceived Feed Emotionality) Predicts Daily Well-Being (Studies 2+3 Pooled)

| Predictor | Outcome | b | SE | t | df | p | |
|---|---|---|---|---|---|---|---|
| Perceived Feed Negativity | Life Satisfaction | -0.002 | 0.000 | -5.20 | 7258 | < .001 | *** |
| Perceived Feed Negativity | Affective Experience | -0.008 | 0.001 | -14.69 | 7311 | < .001 | *** |
| Perceived Feed Negativity | Depressive symptoms | 0.003 | 0.000 | 11.30 | 7295 | < .001 | *** |
| Perceived Feed Negativity | Anxiety symptoms | 0.003 | 0.000 | 11.68 | 7124 | < .001 | *** |
| Perceived Feed Positivity | Life Satisfaction | 0.003 | 0.000 | 9.09 | 7181 | < .001 | *** |
| Perceived Feed Positivity | Affective Experience | 0.010 | 0.001 | 17.35 | 7297 | < .001 | *** |
| Perceived Feed Positivity | Depressive symptoms | -0.003 | 0.000 | -10.35 | 7289 | < .001 | *** |
| Perceived Feed Positivity | Anxiety symptoms | -0.003 | 0.000 | -10.37 | 7123 | < .001 | *** |

*Notes. Multilevel models (random intercepts for participant and week). Each row = a separate model predicting that well-being outcome. Covariates: age, gender, political affiliation, Big Five personality, baseline well-being. Studies 2 and 3 pooled ($N = 309$).* * $p < .05$, ** $p < .01$, *** $p < .001$.

**Table S41.** Weekly Injunctive Norm Approval Predicts Well-Being (Study 2 Only)

| Predictor | Outcome | b | SE | t | df | p | |
|---|---|---|---|---|---|---|---|
| Norm Approve Negative | Life Satisfaction | -0.001 | 0.001 | -0.98 | 284 | .327 | |
| Norm Approve Negative | Affective Experience | -0.004 | 0.001 | -3.80 | 305 | < .001 | *** |
| Norm Approve Negative | Depressive symptoms | 0.001 | 0.001 | 1.64 | 321 | .102 | |
| Norm Approve Negative | Anxiety symptoms | 0.001 | 0.001 | 2.65 | 312 | .008 | ** |
| Norm Approve Positive | Life Satisfaction | 0.000 | 0.001 | 0.44 | 293 | .657 | |
| Norm Approve Positive | Affective Experience | 0.003 | 0.001 | 1.75 | 314 | .081 | |
| Norm Approve Positive | Depressive symptoms | -0.001 | 0.001 | -1.20 | 321 | .230 | |
| Norm Approve Positive | Anxiety symptoms | -0.002 | 0.001 | -2.95 | 319 | .003 | ** |

*Notes. Multilevel models (random intercept for participant; weekly aggregates). Each row = a separate model. Covariates: age, gender, political affiliation, Big Five, baseline well-being. Study 2 only ($N = 92$).* * $p < .05$, ** $p < .01$, *** $p < .001$.

## S6.11 Assessing Differential Attrition

To assess whether the intervention’s positive effects were driven by the hypothesized reduction in HAN exposure or could instead be explained by differential attrition, we conducted two complementary sets of analyses. First, we examined whether participants who dropped out differed systematically from those who completed the study on baseline characteristics measured at intake (Tables S43 - 46). Second, we conducted formal differential attrition tests following the Green Lab Standard Operating Procedures (Lin & Green, 2016), testing whether treatment assignment predicted attrition rates and attrition patterns in Studies 2 and 3 and in the pooled samples (Table S45 A and B). We also conducted a within-Study-1 logistic regression of attrition on baseline life satisfaction and party reported in Table S45 C because Study 1 did not include control groups. The formal tests are described in detail in Section 2.2.11.

Tables S39–S41 below report the descriptive comparisons. For each study, completers and dropouts are compared on party, gender, age, socioeconomic status, baseline HAN exposure, the five Big Five personality dimensions, and baseline anxiety, depression, and life satisfaction. Continuous variables are reported as *M* (*SD*) and tested with Welch’s t-tests; categorical variables are reported as within-group percentages and tested with chi-square tests. We applied Benjamini-Hochberg false discovery rate correction across the tests within each table.

Across all three studies, completers and dropouts were largely similar on the baseline characteristics measured. In Studies 2 and 3, no variable differed between groups after BH correction (Tables S44 and S45). In Study 1, two variables differed at the uncorrected level: dropouts were more likely to identify as Republican ($p = .010$, $p_{\text{adj}} = .088$, Tables S43) and reported higher baseline life satisfaction ($p = .002$, $p_{\text{adj}} = .027$). However, only baseline life satisfaction survived correction. To address the concern that these Study 1 differences might drive the treatment effects, we note that baseline life satisfaction and political affiliation are included as covariates in every primary model reported in the main text (see SI Appendix, Section 2.1 for the model specification), so the treatment estimates are identified conditional on these variables. We additionally tested whether baseline life satisfaction or political affiliation predicted changes in well-being and mental health or moderated treatment effects; neither variable did so (Section 2.2.2). The formal Green-SOP differential attrition tests reported in Section 4 likewise found no evidence of treatment-induced differential attrition in Studies 2 and 3 or in the pooled samples.

,

**Table S42.** Differential Attrition by Participant Characteristics: Study 1

| Variable | Completers | Dropouts | Test | p | p (BH-adjusted) |
| --- | --- | --- | --- | --- | --- |
| Party | Democrats: 61.9%<br>Republicans: 38.1% | Democrats: 39.7%<br>Republicans: 58.6% | Chi-square | **.010** | .088 |
| Gender | Male: 62.9%<br>Female: 36.1% | Male: 70.7%<br>Female: 27.6% | Chi-square | .287 | .431 |
| Age | 34.56 (10.57) | 34.71 (12.91) | t-test | .940 | .940 |
| SES category | 2.67 (1.34) | 3.04 (1.10) | t-test | .069 | .207 |
| HAN baseline | 1.98 (0.69) | 2.05 (0.73) | t-test | .544 | .691 |
| Extraversion | 4.42 (0.99) | 4.71 (1.25) | t-test | .142 | .364 |
| Agreeableness | 4.22 (0.90) | 4.28 (0.75) | t-test | .614 | .691 |
| Conscientiousness | 3.96 (0.79) | 4.10 (0.76) | t-test | .261 | .427 |
| Emotional stability | 4.39 (0.73) | 4.24 (0.76) | t-test | .230 | .415 |
| Openness | 4.04 (0.88) | 4.25 (1.16) | t-test | .230 | .415 |
| Anxiety baseline | 1.31 (0.25) | 1.41 (0.29) | t-test | .038 | .171 |
| Depression baseline | 0.93 (0.65) | 0.98 (0.57) | t-test | .579 | .691 |
| Life satisfaction baseline | 3.63 (1.72) | 4.47 (1.47) | t-test | .002 | .027 |

*Notes. Continuous variables are reported as M (SD); categorical variables as percentages within group. Chi-square tests were used for categorical variables and Welch’s t-tests for continuous variables. Adjusted p-values use the Benjamini-Hochberg false discovery rate correction across the 13 tests in this table. Study 1 did not include a control condition; the comparison contrasts participants who completed the study with those who attrited, regardless of assigned treatment group. Two variables differ between completers and dropouts at the uncorrected level: party (*$p = .010$*) and baseline life satisfaction (*$p = .002$*). After BH correction, only baseline life satisfaction remains below .05 (*$p_adj = .027$*). All primary models include baseline life satisfaction and party as covariates, so the treatment estimates are identified conditional on these variables.*

**Table S43.** Differential Attrition by Participant Characteristics: Study 2

| Variable | Completers | Dropouts | Test | p | p (BH-adjusted) |
|---|---|---|---|---|---|
| Party | Democrats: 69.6%<br>Republicans: 30.4% | Democrats: 66.2%<br>Republicans: 33.8% | Chi-square | .651 | .844 |
| Gender | Male: 58.7%<br>Female: 40.2% | Male: 61.5%<br>Female: 38.5% | Chi-square | .782 | .933 |
| Age | 34.33 (11.67) | 32.20 (11.26) | t-test | .253 | .576 |
| SES category | 2.75 (1.17) | 3.11 (1.17) | t-test | .062 | .224 |
| HAN baseline | 1.90 (0.76) | 2.18 (0.71) | t-test | .017 | .076 |
| Extraversion | 4.40 (0.95) | 4.86 (1.08) | t-test | .007 | .076 |
| Agreeableness | 4.26 (0.89) | 4.13 (0.86) | t-test | .380 | .621 |
| Conscientiousness | 3.93 (0.69) | 3.95 (0.91) | t-test | .900 | .933 |
| Emotional stability | 4.38 (0.77) | 4.20 (0.83) | t-test | .183 | .549 |
| Openness | 4.07 (0.88) | 4.08 (0.84) | t-test | .933 | .933 |
| Anxiety baseline | 1.76 (0.39) | 1.97 (0.53) | t-test | .009 | .076 |
| Depression baseline | 0.82 (0.65) | 0.92 (0.56) | t-test | .280 | .576 |
| Life satisfaction baseline | 4.27 (1.59) | 4.45 (1.30) | t-test | .439 | .659 |

*Notes. Continuous variables are reported as M (SD); categorical variables as percentages within group. Chi-square tests were used for categorical variables and Welch’s t-tests for continuous variables. Adjusted p-values use the Benjamini-Hochberg false discovery rate correction across the 13 tests in this table. No variable differs between completers and dropouts after BH correction.*

**Table S44.** Differential Attrition by Participant Characteristics: Study 3

| Variable | Completers | Dropouts | Test | p | p (BH-adjusted) |
| --- | --- | --- | --- | --- | --- |
| Party | Democrats: 52.8%<br>Republicans: 46.8% | Democrats: 47.3%<br>Republicans: 50.5% | Chi-square | .276 | .451 |
| Gender | Male: 63.4%<br>Female: 36.1% | Male: 61.8%<br>Female: 37.1% | Chi-square | .769 | .769 |
| Age | 36.37 (11.63) | 38.39 (12.56) | t-test | .050 | .157 |
| SES category | 2.72 (1.16) | 2.93 (1.15) | t-test | .034 | .154 |
| HAN baseline | 1.89 (0.75) | 1.95 (0.81) | t-test | .369 | .474 |
| Negativity baseline | 2.06 (0.83) | 2.13 (0.99) | t-test | .327 | .474 |
| Extraversion | 4.65 (1.10) | 4.43 (1.08) | t-test | .019 | .115 |
| Agreeableness | 4.41 (1.02) | 4.16 (0.94) | t-test | .004 | .069 |
| Conscientiousness | 4.12 (0.86) | 4.01 (0.89) | t-test | .127 | .285 |
| Emotional stability | 4.31 (0.97) | 4.15 (0.95) | t-test | .054 | .157 |
| Openness | 4.25 (0.95) | 4.14 (0.98) | t-test | .175 | .350 |
| Anxiety baseline | 1.75 (0.39) | 1.80 (0.44) | t-test | .196 | .353 |
| Depression baseline | 0.76 (0.58) | 0.81 (0.65) | t-test | .346 | .474 |
| Life satisfaction baseline | 4.35 (1.49) | 4.59 (1.59) | t-test | .061 | .157 |

*Note. Continuous variables are reported as M (SD); categorical variables as percentages within group. Chi-square tests were used for categorical variables and Welch’s t-tests for continuous variables. Adjusted p-values use the Benjamini-Hochberg false discovery rate correction across the 14 tests in this table. No variable differs between completers and dropouts after BH correction.*

**Table S45.** Differential Attrition Tests Following Green Lab Standard Operating Procedures (Green, Coppock, & Lin, 2016)

| Test | Study 1 | Study 2 | Study 3 | Studies 2 + 3 (Pooled) | Studies 1 + 2 + 3 (Pooled) |
|---|---|---|---|---|---|
| ***Panel A. Attrition-rate test (dropout ~ treatment)*** | | | | | |
| Treatment − control difference | NA | 0.037 | 0.073 | 0.064 | 0.064 |
| HC2 robust SE | NA | 0.082 | 0.049 | 0.042 | 0.042 |
| HC2 robust p-value | NA | .651 | .143 | .135 | .134 |
| Studentized permutation t | NA | 0.454 | 1.47 | 1.50 | 1.50 |
| Studentized permutation p-value | NA | .711 | .164 | .139 | .136 |
| | | | | | |
| ***Panel B. Attrition-pattern test (dropout ~ treatment × [baseline life satisfaction + party])*** | | | | | |
| F statistic on interaction terms | NA | 0.209 | 0.205 | 0.310 | 0.146 |
| HC2 robust p-value | NA | .812 | .814 | .733 | .864 |
| Studentized permutation p-value | NA | .812 | .818 | .730 | .881 |
| | | | | | |
| ***Panel C. Within-Study-1 baseline predictors of attrition*** | | | | | |
| **Predictor** | **Odds ratio** | **95% CI** | **p-value** | | |
| Baseline life satisfaction | 1.30 | [1.05, 1.62] | **.019** | | |
| Party (Republican vs. Democrat) | 1.95 | [0.97, 3.94] | .062 | | |

*Notes. Panel A reports treatment-vs-control differences in attrition rates with heteroskedasticity-consistent (HC2) robust standard errors and studentized permutation p-values based on 10,000 reassignments. Panel B reports the joint F-test of the treatment × baseline life satisfaction and treatment × party interactions in a regression of an attrition indicator on treatment, baseline covariates, and their interactions; this test assesses whether treatment changes which participants attrit. Panel C reports logistic regression of attrition on baseline life satisfaction and party within Study 1 only, since Study 1 did not include a control condition and Panels A and B are not applicable. In all pooled models, study was included as a fixed effect. In the Studies 1 + 2 + 3 pooled column, all Study 1 participants were coded as treated, so the treatment-control contrast is contributed only by Studies 2 and 3; Study 1 enters the pooled models through the study fixed effect. Party tests are restricted to participants identifying as Democrat or Republican; 5 Study 3 Independents were excluded to maintain reliable estimation of treatment-by-party interactions. Following the Green Lab SOP, no p-value falls below conventional significance thresholds, indicating no detectable evidence of differential attrition by treatment or differential attrition patterns in Studies 2 and 3 or in the pooled analyses.*

## S6.12 Composition of Affective Categories During Filter On/Off Days

To evaluate how the HAN filter affects the feed composition on days when it is on versus off, we first present the daily absolute percentages in Table S46 before conducting statistical tests on the observed changes. This analysis involved predicting the proportion of each affective category influenced by the filter, using a random intercept per person to account for individual differences in overall composition (Table S47).

**Table S46.** Proportion of affective categories in each study for filter off and on days.

| Filter (off, on) | Study | % HAN | % HAP | % LAP | % LAN | % NEUT |
| --- | --- | --- | --- | --- | --- | --- |
| off | Study 1 | 19.5 | 17.9 | 24.4 | 19.1 | 36.4 |
| on | Study 1 | 0.9 | 17.6 | 24.1 | 24.1 | 44.2 |
| off | Study 2 | 20.6 | 17.7 | 25.1 | 17.6 | 36.6 |
| on | Study 2 | 0.0 | 16.3 | 24.2 | 21.8 | 47.0 |
| off | Study 3 | 18.7 | 16.2 | 24.3 | 17.6 | 39.0 |
| on | Study 3 | 0.0 | 15.0 | 23.3 | 21.7 | 48.9 |

**Table S47.** Changes in the proportion of affective categories in each study for filter off and on days.

| Study | % Emotion Category | b | CI 95 % lower | CI 95 % higher | t | df | p | p adjusted |
|---|---|---|---|---|---|---|---|---|
| Study 1 | HAN % | -18.61 | -19.31 | -17.91 | -51.8 | 2187 | 0.000 | 0.000 |
| Study 1 | LAN % | 4.89 | 4.12 | 5.66 | 12.44 | 2187 | 0.000 | 0.000 |
| Study 1 | NEUT % | 7.91 | 6.95 | 8.88 | 16.06 | 2170 | 0.000 | 0.000 |
| Study 1 | LAP % | -0.38 | -1.19 | 0.43 | -0.93 | 2217 | 0.353 | 0.999 |
| Study 1 | HAP % | -0.5 | -1.23 | 0.23 | -1.34 | 2174 | 0.181 | 0.999 |
| Study 2 | HAN % | -19.91 | -21.04 | -18.78 | -34.49 | 2151 | 0.000 | 0.000 |
| Study 2 | LAN % | 4.54 | 3.52 | 5.55 | 8.77 | 2168 | 0.000 | 0.000 |
| Study 2 | NEUT % | 9.71 | 8.27 | 11.16 | 13.16 | 2143 | 0.000 | 0.000 |
| Study 2 | LAP % | -1.02 | -2.24 | 0.19 | -1.65 | 2190 | 0.099 | 0.999 |
| Study 2 | HAP % | -0.94 | -2.03 | 0.15 | -1.69 | 2190 | 0.092 | 0.999 |
| Study 3 | HAN % | -18.09 | -18.76 | -17.41 | -52.46 | 5071 | 0.000 | 0.000 |
| Study 3 | LAN % | 4.53 | 3.83 | 5.23 | 12.67 | 5098 | 0.000 | 0.000 |
| Study 3 | NEUT % | 8.49 | 7.55 | 9.43 | 17.71 | 5038 | 0.000 | 0.000 |
| Study 3 | LAP % | -0.32 | -1.07 | 0.43 | -0.84 | 5122 | 0.404 | 0.999 |
| Study 3 | HAP % | -0.96 | -1.68 | -0.25 | -2.64 | 5120 | 0.008 | 0.12 |

*Notes. The coefficient indicates the change in days when the filter is on.*

## S6.13 Correlation of the Well-Being and Mental Health Outcome Variables

To assess the degree to which the well-being and mental health outcome variables were related, we computed Pearson correlations using the pooled datasets from Studies 1–3. Analyses were conducted using all available observations for each pair of variables (pairwise complete observations). As expected, the outcomes showed moderate to strong associations, indicating that they capture related but distinct aspects of well-being and mental health.

Affective experience was positively correlated with life satisfaction and negatively correlated with both depression and anxiety symptoms. Depression and anxiety symptoms were strongly positively correlated with each other and negatively correlated with indicators of well-being. All correlations were statistically significant (all $p$s $< .001$), reflecting the large sample size.

**Table S48.** Correlations among well-being and mental health outcomes (Studies 1–3 pooled)

| | Life Satisfaction | Affective Experience | Depressive Symptoms | Anxious Symptoms |
|---|---|---|---|---|
| Life Satisfaction | — | | | |
| Affective Experience | 0.49*** | — | | |
| Depression Symptoms | -0.36*** | -0.53*** | — | |
| Anxious Symptoms | -0.23*** | -0.47*** | 0.78*** | — |